%% file: main-Arxiv.tex
\documentclass[
superscriptaddress,
amsmath,amssymb,
aps,
pra,
onecolumn,
]{revtex4-2}

\usepackage{amsthm,mathtools}
\usepackage{amsmath}
\usepackage{booktabs}
\usepackage{enumitem}
\usepackage{xcolor}
\usepackage{bm}
\usepackage{bbm}
\usepackage{braket}
\usepackage[colorlinks=true,
            linkcolor=red,
            citecolor=black,
            urlcolor=blue]{hyperref}
\usepackage[capitalize]{cleveref}
\usepackage[normalem]{ulem}

\newcommand{\Tr}{\mathrm{Tr}}

\newcommand{\bomega}{\boldsymbol{\omega}}

\newcommand{\bk}{\boldsymbol{k}}

\usepackage{xspace}

\newcommand{\bx}{\boldsymbol{x}}

\newcommand{\Prb}{\mathbb P}
\newcommand{\balpha}{\boldsymbol{\alpha}}
\newcommand{\bphi}{\boldsymbol{\phi}}
\newcommand{\bPhi}{\boldsymbol{\Phi}}
\newcommand{\bpsi}{\boldsymbol{\psi}}
\newcommand{\bPsi}{\boldsymbol{\Psi}}
\newcommand{\bu}{\boldsymbol{u}}

\newcommand{\ba}{\boldsymbol{a}}

\newcommand{\poly}{\operatorname{poly}}

\newcommand{\DQS}{\ensuremath{\mathsf{DQS}}\xspace}

\Crefname{equation}{Eq.}{Eqs.}

\DeclareMathOperator*{\argmin}{arg\,min}

\theoremstyle{plain}
\newtheorem{theorem}{Theorem}

\newtheorem{lemma}{Lemma}

\newtheorem*{theorem*}{Theorem}
\newtheorem*{lemma*}{Lemma}

\theoremstyle{definition}

\theoremstyle{remark}

\crefname{figure}{Fig.}{Figs.}
\Crefname{figure}{Fig.}{Figs.}

\crefname{table}{Table}{Tables}
\Crefname{table}{Table}{Tables}

\crefname{section}{Sec.}{Secs.}
\Crefname{section}{Section}{Sections}

\crefname{equation}{Eq.}{Eqs.}
\Crefname{equation}{Eq.}{Eqs.}

\begin{document}

\title{Near-optimal learning of observable dynamics in digital quantum simulation}

\author{Yiming Lu}
\thanks{These authors contributed equally to this work.}
\affiliation{College of Computing and Data Science, Nanyang Technological University, Singapore 639798, Singapore}

\author{Xinbiao Wang}
\thanks{These authors contributed equally to this work.}
\affiliation{College of Computing and Data Science, Nanyang Technological University, Singapore 639798, Singapore}

\author{Yi-Hsin Lin}
\affiliation{John Hopcroft Center for Computer Science, Shanghai Jiao Tong University, Shanghai 200240, China}

\author{Antao Xiang}
\affiliation{John Hopcroft Center for Computer Science, Shanghai Jiao Tong University, Shanghai 200240, China}

\author{Tao Huang}
\affiliation{John Hopcroft Center for Computer Science, Shanghai Jiao Tong University, Shanghai 200240, China}

\author{Yadong Wu}
\affiliation{John Hopcroft Center for Computer Science, Shanghai Jiao Tong University, Shanghai 200240, China}

\author{Yunlong Xiao}
\affiliation{Institute of High Performance Computing (IHPC), Agency for Science, Technology and Research (A*STAR), Singapore}
\affiliation{Quantum Innovation Centre (Q.InC), Agency for Science, Technology and Research (A*STAR), Singapore}

\author{Yuxuan Du}
\email{duyuxuan123@gmail.com}
\affiliation{College of Computing and Data Science, Nanyang Technological University, Singapore 639798, Singapore}
\affiliation{School of Physical and Mathematical Sciences, Nanyang Technological University, Singapore 639798, Singapore}

\date{\today}

\begin{abstract}
    Digital quantum simulation (\DQS) harnesses the power of programmable quantum processors to probe complex quantum many-body dynamics, bringing previously inaccessible physical phenomena within experimental reach. However, systematically exploring these dynamics across broad Hamiltonian parameter spaces remains prohibitively costly for quantum experiments and classical simulations. Here, we address this challenge by developing a classical surrogate, a machine learning model capable of predicting the entire dynamical landscape of both spin and Fermionic systems with provable efficiency from limited data collected through quantum experiments or classical simulations in \DQS. In particular, we establish that the proposed surrogate achieves near-optimal sample complexity, scaling polynomially with evolution time and independently of system size for a fixed number of tunable Hamiltonian parameters. We further demonstrate its utility as a computational tool for mapping complex dynamical landscapes in a 50-qubit symmetry-protected topological (SPT) chain and a 64-qubit two-dimensional anisotropic Ising model. Experimental results demonstrate that our surrogate accurately predicts the dynamical landscapes of both systems across broader Hamiltonian parameter spaces than conventional methods can feasibly explore. In particular, these predictions reveal the rich dynamical behaviors associated with prethermal edge protection in the SPT model, an important nonequilibrium phenomenon whose systematic exploration is computationally demanding for conventional methods. These findings indicate the potential of classical learning surrogates to extend the capabilities of conventional classical simulations and quantum experiments in \DQS, broadening their scientific reach in probing complex many-body phenomena.
\end{abstract}

\maketitle

\section{Introduction}
\label{sec:introduction}

Digital quantum simulation (\DQS) provides a powerful framework for probing the complex dynamics of quantum many-body systems using programmable quantum processors, with far-reaching implications for condensed-matter physics, quantum chemistry, high-energy physics, and nuclear physics~\cite{Daley2022,Fauseweh2024,fischer2026dynamical}. 
Over the past decades, experiments across diverse quantum hardware platforms and different Hamiltonians have exhibited the feasibility of \DQS~\cite{altman2021quantum,basov2017towards,maskara2025programmable,evered2025probing,haghshenas2026digital}. Despite these progresses, it remains prohibitively costly to systematically explore many-body dynamical landscapes over broad Hamiltonian parameter spaces, whether DQS is executed on quantum processors or simulated on classical computers. On quantum processors,  each Hamiltonian parameter setting requires repeated circuit executions and measurements, incurring substantial experimental overhead~\cite{kim2023evidence,quek2024exponentially}. By contrast, classical simulators face substantial computational costs, particularly in regimes of extensive entanglement growth or operator spreading~\cite{schollwock2011density,begusic2025sparse}. Overcoming these limitations requires moving beyond repeated evaluations toward efficient prediction of quantum many-body dynamics.

Recent advances in learning-based classical surrogates offer a promising route to addressing these limitations and extending the capabilities of \DQS~\cite{du2026artificial}. By learning from limited quantum measurement outcomes, these surrogates can predict the observable expectation value at unseen parameter settings using only classical computation. Experimental and theoretical studies have demonstrated their predictive capabilities in quantum optimization and device characterization~\cite{du2025efficient,liao2026predictive}, even in regimes in which direct classical simulation is computationally intractable~\cite{wang2026learnable}. However, extending existing surrogates to \DQS presents substantial challenges. Machine-learning-based surrogates with theoretical guarantees are primarily designed for generic quantum circuits, with computational costs that can become prohibitive at the circuit depths required for many-body dynamics. Meanwhile, deep learning-based surrogates have demonstrated promising empirical performance in modelling quantum dynamics~\cite{flurin2020using,ullah2022predicting,an2025dual}, but remain largely heuristic, lacking rigorous guarantees on their learning efficiency. These limitations raise a fundamental question: \textit{Can we learn the dynamical landscapes of quantum many-body systems with provable efficiency?}

Here, we answer this question affirmatively for a broad class of parameterized many-body Hamiltonians. Specifically, we consider spin and fermionic Hamiltonian families represented on $N$ qubits, with $d$ tunable physical parameters, each controlling at most $L$ Pauli (Majorana) terms. By exploiting the repeated parameter structure of Trotterized evolution in \DQS, we develop a classical surrogate, dubbed \textit{dynamical surrogate}, based on specially designed orthonormalized trigonometric features with provable guarantees on its sample and computational efficiency. In particular, the dynamical surrogate achieves an $\epsilon$-prediction error on average using $\widetilde{\mathcal O}((LR\mathrm{T})^d/\epsilon)$ training examples, independently of the number of Trotter steps, where $\mathrm{T}$ is the evolution time and $R$ restricts the range of parameters. We further establish explicit computational complexity bounds and derive a nearly matching information-theoretic sample-complexity lower bound for arbitrary learning algorithms, demonstrating the near-optimality of our surrogate's sample efficiency. These results establish provably efficient learning of the dynamical landscapes of a broad family of many-body Hamiltonians with a constant number of tunable physical parameters, $d=\mathcal{O}(1)$, encompassing paradigmatic models such as Ising, Heisenberg, Kitaev, and Fermi–Hubbard Hamiltonians that have been central to recent \DQS experiments~\cite{kim2023evidence,evered2025probing,chowdhury2024enhancing,lee2026digital,haghshenas2026digital}.

We experimentally examine the learning efficiency of our dynamical surrogate by applying it to explore two representative quantum many-body systems. We first consider a $50$-qubit symmetry-protected topological chain exhibiting prethermal edge protection, a nonequilibrium phenomenon characterized by long-lived coherence of topological edge modes~\cite{Jin2025}. Experimental results show that our surrogate can accurately predict diverse prethermal edge dynamics beyond previously explored parameter regimes, complementing existing theoretical and experimental studies~\cite{kemp2020symmetry}. The reconstructed dynamical landscape also reveals distinct physical mechanisms governing the persistence and breakdown of edge protection, providing insights into how edge-encoded quantum information can be more robustly preserved. For a $64$-qubit two-dimensional anisotropic Ising model, our surrogate further demonstrates superior sample and computational efficiency over existing learning-based surrogates.
Collectively, these results highlight the potential of dynamical surrogates to enhance the practical utility of \DQS by extending the scope of conventional classical simulations and quantum experiments. This study opens new opportunities to probe physical phenomena that have remained inaccessible under existing simulation resource constraints.

\begin{figure*}[htbp]
    \centering
    \includegraphics[width=\textwidth]{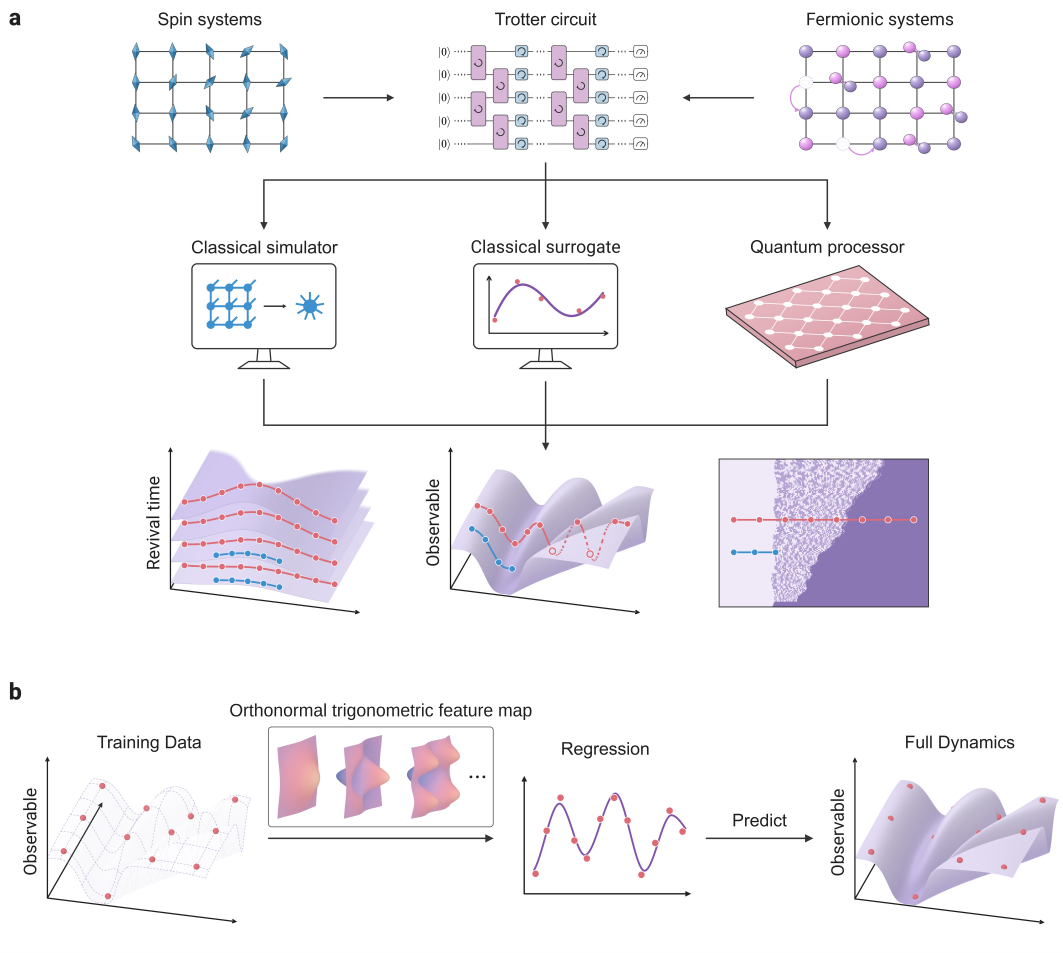}
    \caption{\textbf{Framework for constructing classical surrogates to learn the dynamical landscape of \DQS.}
    \textbf{a.} The top panel illustrates the framework of \DQS, which simulates the Hamiltonian dynamics of spin and fermionic many-body systems using Trotterized quantum circuits. The middle panel presents three approaches to predicting the resulting observable dynamics: classical simulators, quantum processors, and classical surrogates. The bottom panel compares their capabilities and limitations in exploring dynamical landscapes across broad Hamiltonian parameter spaces, with potential applications to investigating many-body phenomena such as many-body scarring, prethermalization, and quantum chaos. Classical simulators can be computationally restricted to selected parameter regimes, particularly those with limited entanglement growth (blue points). Quantum processors can probe regimes challenging for direct classical simulation, but the substantial overhead of repeated circuit executions and measurements limits the number of parameter settings that can be investigated (red points). By contrast, classical surrogates, once trained on limited simulation data, can predict observable dynamics across a much broader parameter space (purple surfaces), enabling more systematic exploration of many-body phenomena beyond directly sampled parameter settings. 
    \textbf{b.} The construction of dynamical surrogates consists of two stages. First, the learner collects training data by sampling a limited number of Hamiltonian parameter settings from a broad parameter space and estimating the corresponding observable dynamics using either classical simulations or quantum experiments. Second, the learner constructs a dynamical surrogate by fitting a linear model to the training data using orthonormalized trigonometric features designed to achieve near-optimal learning guarantees. Once trained, the surrogate can predict the dynamical landscape across previously unmeasured Hamiltonian parameter settings using only classical computation.
    }
    \label{fig:learning-overview}
\end{figure*}
\section{Main Results}
\label{sec:setup}

\subsection{Problem setup}
We consider the family of $N$-qubit Hamiltonians associated with the many-body systems
\begin{equation}
    \mathcal{H}_{d,L} = \left\{
        \mathsf{H}(\bx)= \mathsf{H}_0 + \sum_{j=1}^{d}
        \bx_j \sum_{l=1}^{L} {P_{jl}}
        \bigg| {P_{jl}}  \in \mathcal{P}_N 
    \right\},
    \label{eq:Hamiltonians}
\end{equation}
where $\mathsf{H}_0$ denotes a fixed Hamiltonian and $\mathcal{P}_N=\{\pm 1\}\times \{I,X,Y,Z\}^{\otimes N}$ denotes the set of $N$-qubit signed Pauli strings, with each tunable Hamiltonian parameter $\bx_j$ controlling at most $L$ Pauli terms. This formulation naturally covers both spin and fermionic many-body systems, with fermionic Hamiltonians mapped to the same Pauli-string representation through standard fermion-to-qubit transformations such as the Jordan--Wigner transformation~\cite{batista2001generalized}. Refer to Supplementary Information (SI)~A for details.

For a Hamiltonian $\mathsf{H}(\bx)$, \DQS aims to implement time-$\mathrm{T}$ evolution operator $e^{-\imath \mathsf{H}(\bx)\mathrm{T}}$ using elementary gates. In particular, a standard approach is the first-order Trotterization, which yields a circuit with $r$ Trotter steps
\begin{equation}
    U_{\mathsf{H}}(\bx,r) =
    \left[
        e^{-\imath \mathsf{H}_0 \mathrm{T}/r}
        \prod_{j=1}^{d} \prod_{l=1}^{L}
        e^{-\imath \bx_j {P_{jl}}\mathrm{T}/r}
    \right]^{r}.
    \label{eq:trotter-circuit}
\end{equation}

The dynamics at a given Hamiltonian parameter $\bx$ can then be probed by preparing an initial state $\rho_0$, applying the circuit $U_{\mathsf H}(\bx,r)$, and measuring an observable $O$. The resulting observable mean-values over a parameter space $\mathcal{X}$ then defines the \textit{dynamics landscape}, i.e.,
\begin{equation}
    \left\{ f_{\mathsf{H}}(\bx,r)=\mathrm{Tr} \left[
        U_{\mathsf{H}}(\bx,r)\rho_0
        U_{\mathsf{H}}^{\dagger}(\bx,r)O
    \right]:\bx\in\mathcal{X} \right\}.
    \label{eq:single-response-function}
\end{equation}
Exploring such landscapes can help reveal diverse many-body phenomena, including many-body scars~\cite{chen2022error}, prethermalization~\cite{darbha2026observation}, and different behaviors of spin transport~\cite{lee2026digital}.
However, the substantial resources required for quantum experiments and classical simulations often restrict existing investigations to selected Hamiltonian parameter settings, leaving broad regions of parameter space unexplored and potentially important physical phenomena undiscovered.

The objective of classical surrogates is to reconstruct the dynamics landscape $\{f_{\mathsf H}(\bx,r):\bx\in \mathcal{X}\}$ over a broad Hamiltonian parameter space by learning a predictive model $h(\bm{x})$ from limited simulation data, as illustrated in \Cref{fig:learning-overview}\textbf{a}.
In particular, we consider the continuous parameter space $\mathcal{X}=[-R/2,R/2]^d$ and define the associated function class as
\begin{equation}
    \mathcal{F}
    = \left\{f_{\mathsf{H}}(\bx,r)~\Big|~ \mathsf{H}(\bx) \in \mathcal{H}_{d,L}, \bx\in\mathcal{X}, r \in \mathbb{N_+} \right\}.
    \label{eq:response-function}
\end{equation}
For any unknown $\mathsf{H}(\bx)\in \mathcal{H}_{d,L}$ and fixed $r$, the surrogate $h(\bx)$ is designed to approximate the true mean-value $f_{\mathsf{H}}(\bx,r)$. Following standard practice, the quality of ${h(\bx)}$ for learning the dynamics landscape is measured by the average prediction error, under the uniform distribution ${\mathbb{D}}=\mathrm{Unif}{[-R/2,R/2]^d}$ over $\mathcal{X}$, i.e.,
\begin{equation}
    \mathsf{R}(h)
    =
    \mathbb{E}_{\bx\sim{\mathbb{D}}}
    \left|
        h(\bx)-f_{\mathsf{H}}(\bx,r)
    \right|^2.
    \label{eq:prediction-risk}
\end{equation}
Throughout this work, we suppose that the observable $O$ has bounded norm, i.e., $\|O\|_{\infty}\le B$.

\subsection{Near-optimal dynamical surrogate for \DQS}
The construction of the dynamical surrogate consists of two stages, as illustrated in \Cref{fig:learning-overview}\textbf{b}: (i) dataset collection and (ii) model construction. In stage (i), the learner collects a training dataset $\mathcal{T}=\{(\bx^{(i)},y^{(i)})\}_{i=1}^{n}$ by independently sampling $n$ Hamiltonian parameter settings $\bx^{(i)}$ from $\mathbb{D}$ and estimating the corresponding observable expectation values  $f_{\mathsf H}(\bx^{(i)},r)$. Here, the label $y^{(i)}$ can be obtained either from \DQS experiments on quantum processors or from exact classical simulations of the corresponding Trotterized circuits. We assume that these estimates are unbiased, satisfying $\mathbb E[y^{(i)}]=f_{\mathsf H}(\bx^{(i)},r)$. In stage (ii), the learner employs the training data $\mathcal{T}$ to construct the surrogate as a linear model
\begin{equation}
     h_{\mathcal{T}}(\bx)
    =\langle \widehat{\balpha}, {\bPsi}(\bx)\rangle,
    \label{eq:main-predictive-surrogate}
\end{equation}
where ${\bPsi}(\bx)$ is an orthonormalized trigonometric feature map constructed from the univariate trigonometric feature vector
\begin{equation*}
     \bphi(\bx_j) = \left[1, \left[\sqrt{2}\cos(2k\bx_j\frac{\mathrm{T}}{r}),\sqrt{2}\sin(2k\bx_j\frac{\mathrm{T}}{r})\right]_{k\in [Lr]}\right]^\top.
\end{equation*}
Here, the coefficient $\widehat{\bm{\alpha}}$ is obtained from $\bPsi(\bx)$ and $\mathcal{T}$ with an explicit form $
\widehat{\bm\alpha}=n^{-1}
\sum_{i=1}^{n}
\bm{z}_i
\min\{
1,\tau/|\bm{z}_i|_2
\}$,
with $\bm{z}_i=y^{(i)}{\boldsymbol\Psi}(\bx^{(i)})$ and $\tau=B\sqrt{nK^d/\log(2/\delta)}$.
Our technical contribution is the construction of ${\bPsi}(\bx)$, which is built on the optimality of the leading orthonormal eigenvectors of the Gram matrix for low-dimensional approximation. Refer to SI~B for details. Specifically, let $\mathsf G_{\bphi}=\mathbb E_{\bx_j}[\bphi(\bx_j)\bphi(\bx_j)^\top]$ denote the univariate Gram matrix, with eigenvalues $\lambda_1\ge\cdots\ge\lambda_{2Lr+1}>0$ and corresponding orthonormal eigenvectors $\{\bm u_k\}_{k=1}^{2Lr+1}$. We construct the orthonormalized trigonometric features as ${\bPsi}(\bx)=[\bPsi_{\bm k}(\bx)]_{\bm{k}\in [K]^d}$, where 
$\bPsi_{\bk}(\bx)=\prod_{j=1}^{d}\lambda_{\bm{k}_j}^{-1/2}\langle\bu_{\bm{k}_j},\bphi(\bx_j)\rangle$ and $K\in [2Lr+1]$  is a truncation threshold that controls the trade-off between computational cost and approximation accuracy.

The following theorem provides a provable guarantee for the learning efficiency of $h_{\mathcal T}$, where the formal statement and proof are provided in SI~C and SI~D.

\begin{theorem}[Informal]
    \label{thm:main-gram-spectrum-learning}
    Following notations in Eqs.~\eqref{eq:Hamiltonians}-\eqref{eq:main-predictive-surrogate}. When the truncation threshold $K=\mathcal{O}(LR\mathrm{T}+\log(d/\epsilon))$ and the number of training examples is
    \begin{equation}
        n=
        {\mathcal{O}}\!\left[
            \frac{B^2}{\epsilon}
            \left(
                LR{\mathrm{T}}
                +
                \log\frac{dB^2}{\epsilon}
            \right)^d \log\frac{1}{\delta}
        \right],
        \label{eq:main-uniform-upper-complexity}
    \end{equation}
    with probability at least $1-\delta$, the surrogate $h_{\mathcal{T}}(\bx)$ yields ${\mathsf R(h_{\mathcal{T}})}\leq\epsilon$. The surrogate can be constructed in $\mathcal O(n^2+(Lr)^3)$ time, with an additional $\mathcal O(n)$ time required for prediction at each parameter  $\bx$. 
\end{theorem}

\begin{figure*}[htbp]
  \centering
  \includegraphics[width=\textwidth]{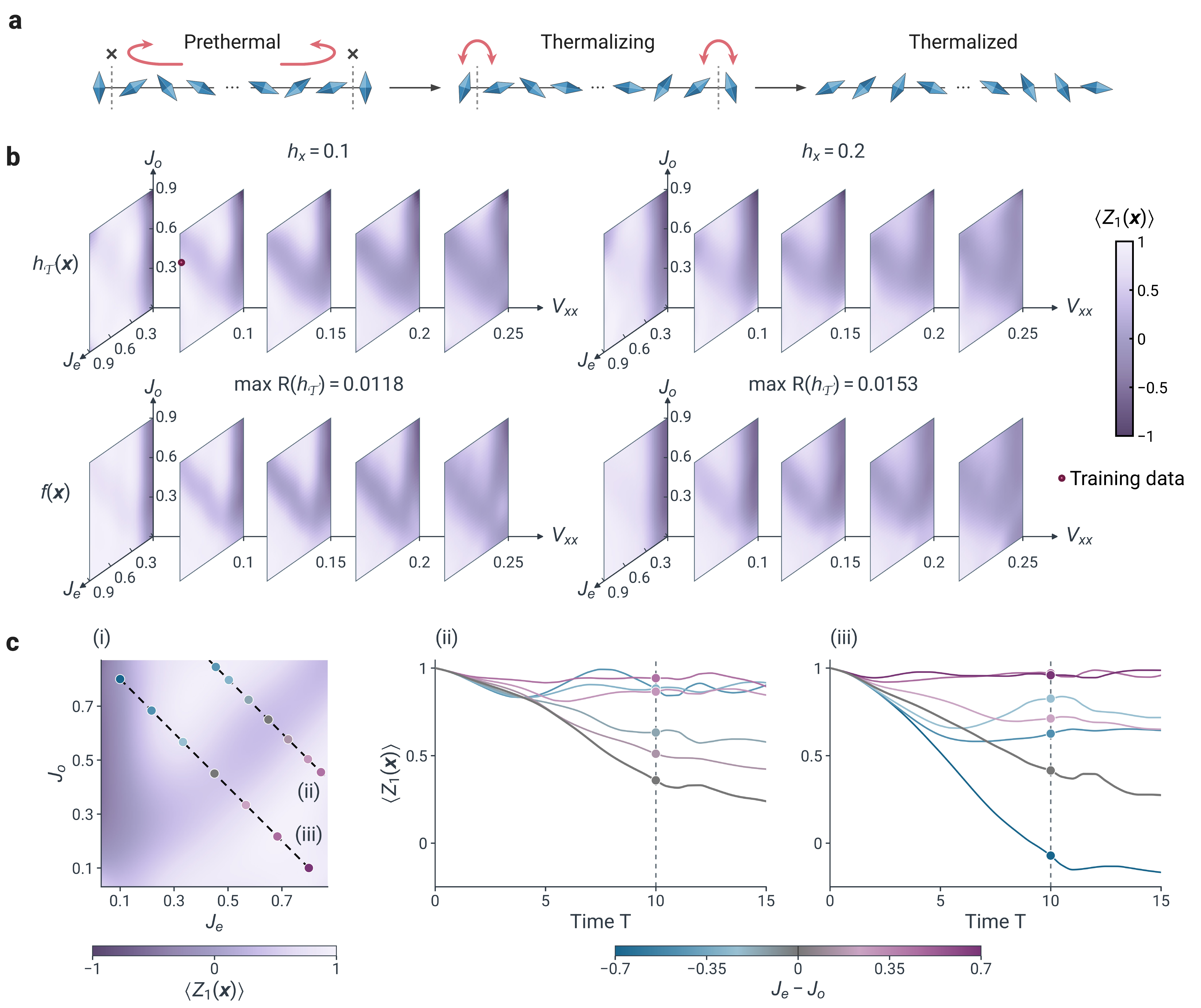}
  \caption{\textbf{Surrogate-enhanced exploration of prethermal edge dynamics in a 1D SPT chain.}
  \textbf{a.} Schematic illustration of prethermal edge protection, where edge-encoded logical information persists while the bulk thermalizes, before eventually decaying on much longer timescales.
  \textbf{b.} Comparison between dynamical surrogate predictions $h_{\mathcal{T}}(\boldsymbol{x})$ (top) and independent tensor-network simulations $f(\boldsymbol{x})$ (bottom) for $\langle Z_1(\boldsymbol{x})\rangle$ at time $\mathrm{T}=10$ across multiple parameter slices with varying $h_x$ and $V_{xx}$. The predictions closely reproduce the reference landscapes throughout the displayed $(J_e,J_o)$ parameter planes, with the maximum empirical prediction error $\mathsf{R}(h_{\mathcal{T}})$ across the five displayed slices reported for each value of \(h_x\). The magenta dot denotes a training parameter point.
  \textbf{c.} Parameter dependence of the edge logical dynamics at $h_x=V_{xx}=0.1$. (i) Surrogate-reconstructed landscape of $\langle Z_1(\boldsymbol{x})\rangle$ at time $\mathrm{T}=10$ in the $(J_e,J_o)$ plane, with dashed lines indicating two representative parameter cuts. (ii,iii) Time evolution of $\langle Z_1(\boldsymbol{x})\rangle$ predicted by the dynamical surrogate along these cuts, with colors indicating $J_e-J_o$ for each selected parameter setting $\boldsymbol{x}$. The results reveal enhanced decay near $J_e\approx J_o$ and an asymmetric response to the two stabilizer couplings. Dots at $\mathrm{T}=10$ correspond to the same parameter points marked in (i).
  }
  \label{fig:SPT-experiment}
\end{figure*}

Theorem~\ref{thm:main-gram-spectrum-learning} reveals favorable complexity scaling for learning \DQS dynamics landscapes. In particular, the sample complexity is independent of the system size $N$ and Trotter step count $r$, and scales polynomially with the number of Pauli terms $L$, parameter range $R$, and evolution time $\mathrm{T}$ for a fixed parameter dimension $d=\mathcal{O}(1)$. This setting encompasses a broad class of physically relevant many-body Hamiltonians, including local spin and fermionic models whose interaction strengths and external fields are governed by a small number of Hamiltonian parameters. In the following, we separately examine the implications of the complexity scaling with $r$, $R$, and $\mathrm{T}$ for exploring the dynamical landscapes of practical many-body Hamiltonians, highlighting the advantages of our dynamical surrogate over existing quantum and classical approaches.

We first comprehend the complexity scaling with the Trotter step count $r$.  The independence of the sample-complexity bound from $r$ implies that finer Trotterization does not increase the number of training examples required for $h_{\mathcal T}$ to achieve a prescribed prediction accuracy. This contrasts with existing learning-based classical surrogate methods~\cite{du2025efficient,liao2026predictive,lerch2026efficient,schreiber2023classical}, whose sample-complexity bound can grow with $r$, potentially leading to substantial quantum measurement overhead when learning the dynamics of deep Trotter circuits.

We next underscore the favorable complexity scaling with the evolution time $\mathrm{T}$. In particular, the polynomial dependence on $\mathrm{T}$ makes our dynamical surrogate $h_{\mathcal T}$ particularly relevant to studying long-time many-body dynamics, where direct classical simulation can become computationally prohibitive due to entanglement growth in tensor-network methods~\cite{schollwock2011density}, proliferation of Pauli terms in Pauli-propagation methods~\cite{begusic2025sparse,rudolph2026pauli}, and the dynamical sign problem in real-time quantum Monte Carlo~\cite{cohen2015taming}.

Finally, we examine the role of the Hamiltonian parameter range $R$. In many practical quantum simulation tasks, probing specific many-body phenomena often involves exploring a restricted region of the Hamiltonian parameter space, where our dynamical surrogate can achieve accurate predictions with fewer training examples. Notably, our framework can also accommodate parameter intervals centered at arbitrary values, $\bx_j\in[a_j-R/2,a_j+R/2]$, by absorbing the constant contributions $a_j\sum_{l=1}^{L}P_{jl}$ into the parameter-independent Hamiltonian $\mathsf H_0$.

These observations highlight the practical relevance of our learning guarantees for quantum simulation tasks. To further assess the optimality of the achieved learning efficiency, we establish an information-theoretic lower bound on the sample complexity of learning the class of observable dynamics $\mathcal F$. The formal statement and proof are provided in SI~E.

\begin{theorem}[Informal]
    \label{thm:sample-lower-bound}
    Following notations in Eqs.~\eqref{eq:Hamiltonians}-\eqref{eq:main-predictive-surrogate}. When $N\ge dL+(d+1)\log_2\kappa+1$ with $\kappa=2^{\lfloor\log_2(LR\mathrm T/\pi)\rfloor}$, any learning algorithm that achieves $\mathsf{R}(h)\le \epsilon$ with probability at least $2/3$, uniformly over the function class $\mathcal{F}$, requires at least $n
        \geq
        \Omega\left(
            B^2
            (LR{\mathrm{T}})^d/(m\epsilon)
        \right)$ training examples.
\end{theorem}

Theorems~\ref{thm:main-gram-spectrum-learning} and \ref{thm:sample-lower-bound} establish the near-optimal sample complexity of our dynamical surrogate. Specifically, for a single measurement snapshot per training example $m=1$ and a fixed parameter dimension $d$, the upper and lower bounds exhibit matching leading dependence on $B^2(LR\mathrm{T})^d/\epsilon $, up to logarithmic factors, when $LR\mathrm{T}$ dominates the accuracy-dependent logarithmic term.

Our theoretical guarantees provide practical guidance on when to employ learning-based classical surrogates for exploring the dynamical landscapes of many-body Hamiltonians. In particular, Hamiltonians characterized by a small number of tunable physical parameters $d$ and restricted parameter ranges $R$ offer favorable settings for surrogate learning, especially when long evolution times $\mathrm{T}$ render direct classical simulation computationally expensive. Moreover, these learning guarantees hold irrespective of the form of the parameter-independent Hamiltonian $\mathsf{H}_0$, opening the possibility of learning dynamical landscapes beyond the reach of direct classical simulation from limited quantum experimental data \cite{huang2022provably,wang2026learnable}.

Taken together, these results highlight the complementary role of classical surrogates alongside quantum experiments and classical simulations in advancing the practical utility of \DQS. While conventional quantum and classical approaches probe many-body dynamics at individual Hamiltonian parameter settings, classical surrogates leverage the resulting data to enable efficient exploration of much broader dynamical landscapes. Integrating these complementary approaches can thus substantially expand the scope of physical phenomena accessible through \DQS with limited computational resources.

\begin{figure*}[htbp]
  \centering
  \includegraphics[width=\textwidth]{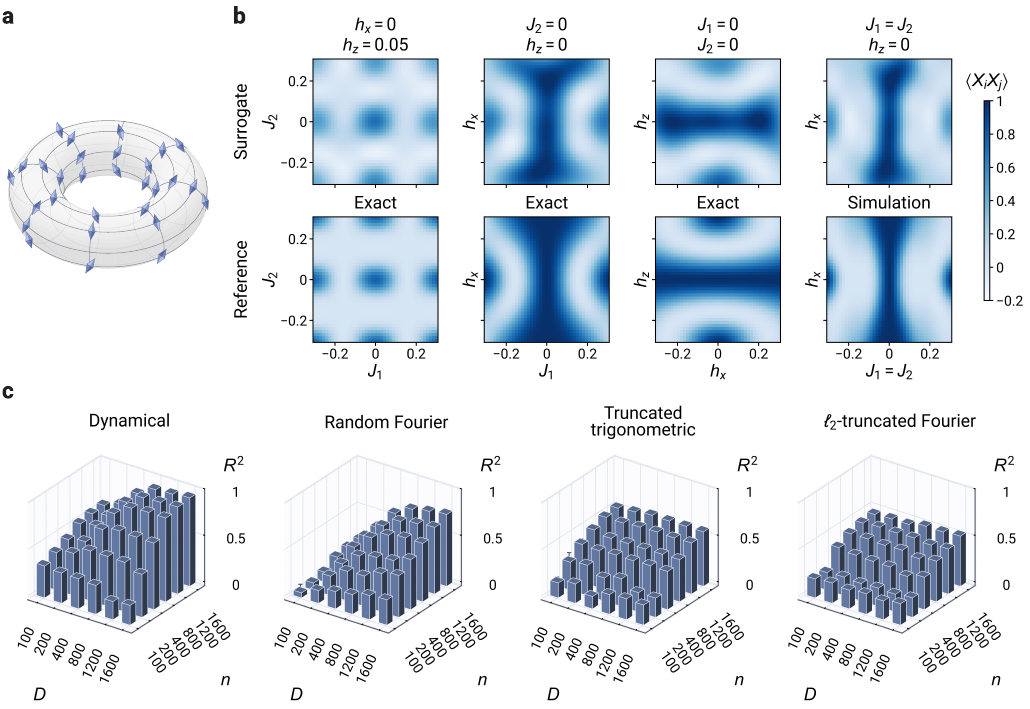}
  \caption{\textbf{Prediction performance of classical surrogates in learning dynamical landscapes of a 2D Ising model.}
  \textbf{a.} Schematic illustration of the two-dimensional spin lattice with periodic boundary conditions in both spatial directions.
  \textbf{b.} Comparison between dynamical surrogate predictions (top) and reference results (bottom) for the time-evolved nearest-neighbor correlation $\langle X_{i,j}(\bx)X_{i,j+1}(\bx)\rangle$ at time $\mathrm{T}=5$ across four representative parameter slices. The surrogate is trained on $800$ examples sampled from the four-dimensional Hamiltonian parameter space. The reference landscapes are obtained from exact solutions in the first three columns and independent tensor-network simulations in the last column.
  \textbf{c.} Predictive accuracy of the dynamical, random Fourier, truncated trigonometric, and $\ell_2$-truncated Fourier surrogates, measured by the coefficient of determination $R^2$ on an independent validation set of $400$ parameter points. For each method, the number of training examples $n$ and the number of features $D$ are varied independently. The dynamical surrogate achieves substantially higher predictive accuracy with fewer training examples, demonstrating its superior learning efficiency.
  }
  \label{fig:2dising-experiment}
\end{figure*}

\section{Numerical results}
\label{sec:experiments}
We conduct numerical simulations on many-body systems up to $64$ qubits to study the efficiency of the proposed dynamical surrogate in reconstructing dynamical landscapes and enhancing the exploration of complex many-body phenomena. See SI~F for implementation details and more numerical results.

\subsection{1D  symmetry-protected topological chain}

Our first task concerns the prethermal edge dynamics of a $50$-qubit one-dimensional SPT chain, as illustrated in \Cref{fig:SPT-experiment}\textbf{a}. The system is described by the Hamiltonian
$\mathsf{H}_{\mathsf{SPT}}= J_e\sum_{i=1}^{N/2-1}Z_{2i-1}X_{2i}Z_{2i+1} + J_o\sum_{i=1}^{N/2-1}Z_{2i}X_{2i+1}Z_{2i+2}+h_x\sum_{i}X_{i} + V_{xx}\sum_{i}X_{i}X_{i+1}$, where $J_e$ and $J_o$ denote the strengths of three-body stabilizer interactions centered on even and odd sites, respectively, while $h_x$ and $V_{xx}$ characterize the transverse field and nearest-neighbor interactions. The interplay between the four Hamiltonian parameters $\bx=(J_e,J_o,h_x,V_{xx})$ gives rise to diverse edge dynamics, ranging from rapid relaxation to long-lived prethermal protection, as characterized by the mean-value behavior $\braket{Z_1(\bx)}$ at different evolution times $\mathrm{T}$.

To explore this dynamical landscape, we construct $15$ dynamical surrogates $\{h_{\mathcal T}\}$, each corresponding to a \DQS circuit with a given $\mathrm{T}\in [15]$ and a fixed $r= \mathrm{T}/0.5$. By convention, the values of $\bx$ are generated by uniformly sampling of $\{J_e,J_o\}$ and $\{h_x,V_{xx}\}$ within the ranges $[0,0.9]$ and $[0,0.3]$, respectively.
For each $h_{\mathcal T}$, the size of $\mathcal{T}$ is set to $n=800$ and the labels $y^{(i)}$ are obtained through matrix product state (MPS) simulation, with a maximum bond dimension $512$. 

We first examine the capability of the dynamical surrogate to reconstruct the dynamical landscape. As shown in Fig.~\ref{fig:SPT-experiment}\textbf{b}, the surrogate predictions $h_{\mathcal T}(\bx)$ closely reproduce the mean-value behavior $\braket{Z_1(\bx)}$ at $\mathrm{T}=10$ across multiple $(J_e,J_o)$ parameter planes with varying $h_x$ and $V_{xx}$. The empirical mean-squared prediction error does not exceed $0.0153$ on any of the displayed planes, even for those containing no training samples. These results demonstrate the capability of the dynamical surrogate to resolve complex dynamical landscapes over broad Hamiltonian parameter spaces from limited training data.

Building on these results, we further exploit the reconstructed dynamical landscape to explore prethermal edge dynamics. At fixed $h_x=V_{xx}=0.1$, Fig.~\ref{fig:SPT-experiment}\textbf{c}(i) reveals two distinct regions in the $(J_e,J_o)$ parameter plane where the edge polarization $\braket{Z_1(\bx)}$ remains relatively large at $\mathrm{T}=10$, as indicated by the white regions. To further investigate the dynamical behavior across these regions, we examine the time evolution of $\braket{Z_1(\bx)}$ along the parameter slice $J_e+J_o=1.3$, as shown in Fig.~\ref{fig:SPT-experiment}\textbf{c}(ii). The edge dynamics are approximately symmetric about $J_e=J_o$, with $\braket{Z_1(\bx)}$ decaying most strongly at $J_e=J_o$ and reaching approximately $0.36$ at $\mathrm{T}=10$. As $|J_e-J_o|$ increases, the decay becomes weaker, with the edge polarization remaining close to $0.9$ even at $\mathrm{T}=15$ for the two outermost parameter points along this slice.

To understand this behavior, we treat the terms associated with $h_x$ and $V_{xx}$ in the Hamiltonian as perturbations. In the absence of these perturbations, the edge operator $Z_1$ is exactly conserved. For $h_x,V_{xx}\ll J_e,J_o$, an approximately conserved edge operator can be constructed by adding first-order correction terms to $Z_1$ with coefficients $h_x/J_e$, $V_{xx}J_e/(J_e^2-J_o^2)$, and $V_{xx}J_o/(J_e^2-J_o^2)$~\cite{kemp2020symmetry} (see SI F for the derivation). When these first-order corrections are small, $Z_1$ itself is close to this operator and thus changes little during the evolution. However, the correction associated with $V_{xx}$ diverges at $J_e=J_o$ and can no longer be regarded as small. This explains the strong decay of the edge polarization near $J_e=J_o$ and its improved preservation as the two coupling strengths become sufficiently different.

Interestingly, the perturbative expression further suggests that edge protection may break down even far away from the resonance when $h_x$ becomes comparable to $J_e$. To investigate this regime, we examine the edge dynamics along parameter slice $J_e+J_o=0.9$, which includes parameter settings with $J_e\sim h_x$, as shown in Fig.~\ref{fig:SPT-experiment}\textbf{c}(iii). In contrast to the approximately symmetric behavior in Fig.~\ref{fig:SPT-experiment}\textbf{c}(ii), the two parameter points with $|J_e-J_o|=0.7$ exhibit markedly different dynamics. For $J_e=0.8$, $\braket{Z_1(\bx)}$ remains close to $1$ throughout the evolution, whereas for $J_e=0.1$, it undergoes substantial decay, reaching approximately $-0.17$ at $\mathrm{T}=15$. This asymmetry is consistent with the breakdown of the perturbative condition $h_x/J_e\ll1$.

Taken together, these observations extend the physical picture of prethermal edge protection established in previous theoretical and experimental studies, providing a quantitative description of how different Hamiltonian parameters jointly govern edge dynamics across a broad parameter space. This demonstrates how our dynamical surrogate can complement existing approaches to studying many-body dynamics by enabling systematic exploration of physical phenomena across parameter regimes that are difficult to cover with conventional methods.

\subsection{2D anisotropic Ising model}
Our second task is to explore the dynamical landscape of an anisotropic Ising model on an $8\times8$ lattice, as illustrated in Fig.~\ref{fig:2dising-experiment}\textbf{a}. The Hamiltonian is given by $\mathsf H_{\mathsf{Ising}}=-J_1\sum_{(u,v)\in\mathcal E_{\mathrm h}}Z_uZ_v-J_2\sum_{(u,v)\in\mathcal E_{\mathrm v}}Z_uZ_v+h_x\sum_u X_u+h_z\sum_u Z_u$, where $\mathcal E_{\mathrm h}$ and $\mathcal E_{\mathrm v}$ denote the sets of nearest-neighbor lattice-site pairs along the horizontal and vertical directions, respectively. This model encompasses a family of Ising systems with diverse many-body dynamics, ranging from exactly solvable limits to nonintegrable regimes~\cite{pfeuty1970one,onsager1944crystal,suzuki1976relationship,guardado2018probing,schmitt2020quantum}. 

We consider the initial state $\ket{+}^{\otimes64}$ and focus on the nearest-neighbor correlation $\braket{X_{i,j}X_{i,j+1}}$ at evolution time $\mathrm{T}=5$. We collect a training dataset $\mathcal T$ of size $n=800$, with Hamiltonian parameters $\bx$ uniformly sampled from $[-0.3,0.3]^4$ and the corresponding labels $y^{(i)}$ obtained through approximate projected entangled pair operator (PEPO) simulations of the \DQS circuits with $r=20$ Trotter steps. The PEPO bond dimension is $16$, and the contraction MPS bond dimension is $128$.

The first subtask is to examine the predictive capability of the dynamical surrogate across different dynamical regimes. As shown in Fig.~\ref{fig:2dising-experiment}\textbf{b}, the surrogate $h_{\mathcal T}(\bx)$ accurately reconstructs the dynamical landscapes across four representative parameter planes, including three exactly solvable limits ($h_x=0$ and $h_z=0.05$; $J_2=h_z=0$; and $J_1=J_2=0$) and a generally nonintegrable regime ($J_1=J_2$ and $h_z=0$). Notably, although trained on data obtained from approximate tensor-network simulations, the surrogate closely reproduces the independently computed exact results in the first three parameter planes, capturing their distinct and nonmonotonic correlation patterns. These results demonstrate the capability of a single dynamical surrogate to explore diverse dynamical regimes from limited training data.

We next compare the predictive performance of our dynamical surrogate with that of three representative learning-based surrogates to underscore its advantage: random Fourier~\cite{sweke2025potential}, truncated trigonometric~\cite{liao2026predictive}, and $\ell_2$-truncated Fourier surrogates~\cite{huang2022provably}. For each method, we construct $h_{\mathcal T}$ by independently varying the training dataset size $n$ and the number of features $D$, with $n,D\in\{100,200,400,800,1200,1600\}$, and evaluate its predictive accuracy using the coefficient of determination $R^2$ on an independent validation set of $400$ parameter points. As shown in Fig.~\ref{fig:2dising-experiment}\textbf{c}, the dynamical surrogate consistently outperforms the competing methods across a broad range of $n$ and $D$. In particular, at $n=D=1600$, the dynamical surrogate achieves an $R^2$ close to $1$, whereas the random Fourier, truncated trigonometric, and $\ell_2$-truncated Fourier surrogates attain approximately $0.8$, $0.6$, and $0.55$, respectively. Moreover, at a fixed training dataset size, increasing the number of orthonormal trigonometric features generally improves predictive accuracy, whereas the two truncated surrogates exhibit marginal improvements or even performance degradation. These results substantiate the effectiveness of exploiting the repeated parameter structure of \DQS circuits in feature construction and highlight the superior learning efficiency of our dynamical surrogate.

\section{Discussion}
\label{sec:discussion}

In this work, we introduce a dynamical surrogate for learning the dynamical landscapes of quantum many-body systems from limited simulation data. Theoretically, we establish a sample-complexity upper bound with leading scaling $\widetilde{\mathcal{O}}(B^2(LR\mathrm{T})^d/\epsilon)$ in \Cref{thm:main-gram-spectrum-learning} and demonstrate its near-optimality through a nearly matching information-theoretic lower bound derived in \Cref{thm:sample-lower-bound}. Moreover, our numerical studies on prethermal edge dynamics and the two-dimensional anisotropic Ising model demonstrate the practical utility of our surrogate in probing many-body phenomena and its superior learning efficiency over existing classical surrogates. Our study highlights the potential of integrating classical learning into \DQS to accelerate the investigation of quantum many-body physics. Along this direction, several important research avenues remain to be explored.

A promising research direction is to generalize our learning framework to noisy quantum processors, motivated by recent advances in probing complex many-body dynamics on pre-fault-tolerant quantum devices~\cite{pokharel2026order,farrell2026digital}. In particular, it is intriguing to investigate whether the favorable complexity scaling established in this work can be preserved in the presence of realistic hardware noise. Progress in this direction could enable the construction of efficient dynamical surrogates that faithfully emulate the observable dynamics of actual quantum processors from limited experimental data~\cite{kraft2026bounded,xie2026predicting}, thereby enhancing the practical utility of near-term quantum processors for scientific discovery.

Beyond learning dynamical landscapes at fixed evolution times, it is natural to extend our framework to time-resolved many-body dynamics. While our current approach constructs separate surrogates at different evolution times, jointly learning observable dynamics across Hamiltonian parameters and evolution times could improve learning efficiency by exploiting the inherent temporal correlations. Progress in this direction would benefit a range of quantum simulation tasks, including characterizing the persistence of revivals in quantum many-body scarred systems~\cite{paviglianiti2025enhancing} and mapping the critical times of dynamical quantum phase transitions across different quench parameters~\cite{dborin2022simulating}.

Finally, an important research direction is to investigate whether incorporating physical properties of many-body Hamiltonians, such as locality, symmetries, and conservation laws~\cite{marvian2022restrictions,bravyi2006lieb}, into the construction of classical surrogates can further improve their learning efficiency. A promising approach is to employ advanced deep learning techniques~\cite{kufel2025approximately,sobral2025physics,mohseni2022deep,shah2026fourier} that can effectively exploit such structural information. Progress in this direction could facilitate the exploration of complex many-body phenomena, including spin transport in Heisenberg models~\cite{jepsen2020spin,rosenberg2024dynamics} and strongly correlated fermionic dynamics in Fermi--Hubbard models~\cite{hartnett2026fast}.

\bibliographystyle{unsrt}
\bibliography{refs}

\onecolumngrid
\newpage
\appendix

\tableofcontents
\clearpage

\renewcommand{\figurename}{Supplementary Fig.}
\renewcommand{\tablename}{Supplementary Table}
\renewcommand{\thefigure}{\arabic{figure}}
\renewcommand{\thetable}{\arabic{table}}
\renewcommand{\theHfigure}{supplementary.\arabic{figure}}
\renewcommand{\theHtable}{supplementary.\arabic{table}}
\setcounter{figure}{0}
\setcounter{table}{0}

\input{SI-Arxiv.tex}

\end{document}

%% file: SI-Arxiv.tex
\section{Preliminaries}
In this section, we provide the notation and background necessary for our learning-theoretic analysis of classical surrogates for digital quantum simulation (\DQS). We begin by summarizing the notation used throughout the manuscript in SI.~\ref{app:subsec:preliminary-notation}. We then review the Pauli-based representations of parameterized qubit and fermionic Hamiltonians in SI.~\ref{app:subsec:Hamiltonian_rep}. Next, we introduce the first- and second-order Trotter–Suzuki product formulas for \DQS and their associated observable dynamics in SI.~\ref{app:subsec:trotterization}. Subsequently, we present the Pauli transfer matrix representation of quantum circuits and the trigonometric expansion of DQS observable dynamics in SI.~\ref{app:preliminary-trigonometric}. Finally, we review related work on DQS, classical simulation, and learning-based classical surrogates in SI.~\ref{app:preliminary-literature}.

\subsection{Notation}
\label{app:subsec:preliminary-notation}
We summarize the notation used throughout this manuscript. We denote the parameterized Hamiltonian as $\mathsf{H}(\bx)$, where $\bx$ denotes the tunable Hamiltonian parameters. Let $N$ denote the number of qubits, $d$ the number of tunable Hamiltonian parameters $\bx$, and $L$ an upper bound on the number of Pauli terms associated with each parameter. We use $n$ for the number of training examples and $m$ for the number of independent measurements. The total evolution time of $\mathsf{H}(\bx)$ is denoted by $\mathrm{T}$. For any positive integer $m$, we write $[m]:=\{1,\ldots,m\}$. Bold lowercase letters, such as $\bx$ and $\bomega$, denote vectors, and $\bm{1}_d$ denotes the $d$-dimensional all-ones vector $[1,1,\ldots,1]$. The input $\bx\in\mathbb{R}^d$ is drawn from a probability distribution $\mathbb{D}$. Unless otherwise stated, we consider the uniform distribution $\mathbb{D}=\mathrm{Unif}([-R/2,R/2]^d)$. We use $\bomega$ to denote a frequency mode. We define
$\mathcal{P}_N:=\{\mathbb{I},X,Y,Z\}^{\otimes N}$ as the $N$-qubit Pauli basis and
$\widetilde{\mathcal{P}}_N:=\{P/\sqrt{2^N}:P\in\mathcal{P}_N\}$ as its normalized counterpart. For a finite set $\Lambda$, $|\Lambda|$ denotes its cardinality, and $\mathbbm{1}\{\cdot\}$ denotes the indicator function. For a matrix $A$, $\|A\|_{\infty}$ denotes its operator norm. For a vector $\bm{a}$, $\|\bm{a}\|_1$ denotes its $\ell_1$ norm, while $\|\bomega\|_0$ denotes the number of nonzero entries of the frequency mode $\bomega$. We use $\mathbb{E}$ and $\Pr$ to denote expectation and probability, respectively. Finally,  $\widetilde{\mathcal{O}}(\cdot)$ suppresses logarithmic factors, and $\poly(\cdot)$ denotes an unspecified polynomial. Unless otherwise stated, all logarithms are taken to base $2$.

\subsection{Pauli representation of parameterized qubit and fermionic Hamiltonians}
\label{app:subsec:Hamiltonian_rep}
In this section, we describe the Pauli-based representations of parameterized qubit and fermionic Hamiltonians. We begin with an $N$-qubit system, for which Pauli strings form a complete operator basis. Specifically, we consider a parameterized Hamiltonian of the form
\begin{equation}\label{eq:qubit_Hamiltonian}
    \mathsf{H}(\boldsymbol{x})
    =
    \mathsf{H}_{0}
    +
    \sum_{j=1}^{d}
    \bx_j
    \sum_{l=1}^{L}
    \mathsf{P}_{jl},
\end{equation}
where $\boldsymbol{x}=(\bx_1,\ldots,\bx_d)\in\mathbb{R}^d$ denotes the vector of tunable parameters, $\mathsf{P}_{ij}\in\{\pm 1\}\times\{\mathbb{I},X,Y,Z\}^{\otimes N}$ represents an $N$-qubit Pauli string with a possible overall sign, and $\mathsf{H}_0$ collects all parameter-independent terms. Here, each tunable parameter $\bx_j$ is associated with $L$ Pauli terms.

We next show that fermionic Hamiltonians admit the same representation as in Eq.~\eqref{eq:qubit_Hamiltonian} through the Jordan--Wigner transformation \textcolor{red}{[ref]}. Consider a fermionic system with $N$ modes, where $a_\ell$ and $a_\ell^\dagger$ denote the annihilation and creation operators of mode $\ell$, respectively. The corresponding $2N$ Majorana operators are defined as
\begin{equation}
    \gamma_{2\ell-1}
    =a_\ell+a_\ell^\dagger,
    \qquad
    \gamma_{2\ell}
    =-\imath(a_\ell-a_\ell^\dagger),
\end{equation}
which satisfy the anticommutation relations
$\{\gamma_p,\gamma_q\}=2\delta_{pq}$. Moreover, these Majorana monomials form a basis for the space of Hermitian operators on the fermionic Fock space. Accordingly, a parameterized fermionic Hamiltonian can be written as
\begin{equation}
    \mathsf{H}_{\mathrm F}(\boldsymbol{x})
    =
    \mathsf{H}_{\mathrm F,0}
    +
    \sum_{j=1}^{d}
    \bm{x}_j
    \sum_{l=1}^{L}
    \mathsf{M}_{jl},
\end{equation}
where each $\mathsf{M}_{jl}$ is a Hermitian Majorana monomial of the form
$    \mathsf{M}_{jl}
    =
    \imath^{q_{jl}(q_{jl}-1)/2}
    \gamma_{p_1}\gamma_{p_2}\cdots\gamma_{p_{q_{jl}}}$,
with distinct $p_1,\ldots,p_{q_{jl}}\in[2N]$. Using the Jordan--Wigner transformation, the Majorana
operators are mapped to $N$-qubit Pauli strings according to
\begin{equation}
    \gamma_{2\ell-1}\mapsto Z_1\cdots Z_{\ell-1}X_\ell,\quad \gamma_{2\ell}\mapsto Z_1\cdots Z_{\ell-1}Y_\ell.
\end{equation}
Since this transformation preserves operator products and Hermiticity, each Hermitian Majorana monomial $\mathsf{M}_{jl}$ is mapped to a signed $N$-qubit Pauli string $\mathsf{P}_{jl}$. Consequently, the encoded fermionic Hamiltonian admits the same parameterized Pauli representation as Eq.~\eqref{eq:qubit_Hamiltonian}.

\subsection{Digital quantum simulation and Trotterization}
\label{app:subsec:trotterization}

Digital quantum simulation (DQS) amounts to approximating the real-time evolution
$e^{-\imath\mathsf{H}(\bx)\mathrm{T}}$ generated by a target Hamiltonian
$\mathsf{H}(\bx)$ using a sequence of quantum gates executable on a digital quantum
processor. A standard approach is based on Trotter--Suzuki product formulas, which divide the total evolution time $\mathrm{T}$ into $r$ time steps and approximate the evolution within each step by a sequence of elementary Hamiltonian evolutions that can be efficiently implemented on digital quantum processors.
Different orders of Trotter--Suzuki formulas offer different trade-offs between approximation accuracy and circuit depth, with first-order formulas being widely used in DQS. In the following, we introduce this formula for the parameterized Hamiltonian $\mathsf{H}(\boldsymbol{x})\in\mathcal{H}_{d,L}$.

\medskip

\noindent \textbf{First-order product formula.}
For a number of Trotter time steps $r$, the first-order product formula
approximates one time step as
\begin{equation}
    S_{\mathsf{H}} (\boldsymbol{x},r)
    =
    e^{-\imath\mathsf{H}_0\mathrm{T}/r}
    \prod_{j=1}^{d}
    \prod_{l=1}^{L}
    e^{-\imath\bx_j P_{jl}\mathrm{T}/r}.
    \label{eq:preliminary-first-order-step}
\end{equation}
Repeating this step $r$ times gives the full first-order
digital evolution
\begin{equation}
    U_{\mathsf{H}} (\boldsymbol{x},r)
    =
    \left[S_{\mathsf{H}} (\boldsymbol{x},r)
    \right]^{r}.
    \label{eq:preliminary-first-order-circuit}
\end{equation}
The circuit depth scales linearly with the number of Trotter steps $r$, assuming a fixed implementation of each step. Increasing $r$ improves the approximation to the ideal evolution $e^{-\imath\mathsf{H}(\boldsymbol{x})\mathrm{T}}$, with a global approximation error of order $\mathcal{O}(\mathrm{T}^2/r)$ for a fixed Hamiltonian and bounded commutator norms.

\medskip

\noindent \textbf{Observable dynamics of \DQS.} 
\DQS enables the investigation of observable dynamics in quantum many-body systems through measurements performed after Trotterized time evolution. Specifically, for a fixed initial state. Specifically, for a fixed initial state $\rho_0=\ket{\psi_0}\bra{\psi_0}$ and a Hermitian observable $O$, the expectation value after an evolution time $\mathrm{T}$, approximated using the first order Trotter–Suzuki product formula, is given by
\begin{equation}
    f_{\mathsf{H},\rho_0,O}
    (\boldsymbol{x},r)
    =
    \operatorname{Tr}\left[
        U_{\mathsf{H}}(\boldsymbol{x},r)
        \rho_0
        (U_{\mathsf{H}}(\boldsymbol{x},r))^{\dagger} O \right],
    \label{eq:preliminary-observable-dynamics}
\end{equation}
For notational simplicity, we write $f_{\mathsf{H}}$ in place of $f_{\mathsf{H},\rho_0,O}$ whenever $\rho_0$ and $O$ are fixed and clear from the context.

By varying the Hamiltonian parameters $\bm{x}$, the observable dynamics $f_{\mathsf H}(\bm{x},r)$ characterizes how the dynamical observable expectation values depend on different Hamiltonian configurations. With suitable choices of initial states, observables, and evolution times, the resulting observable dynamics can be used to investigate various quantum many-body phenomena, including magnetization and correlation dynamics, quantum thermalization and transport, and signatures of non-equilibrium and topological phases~\cite{zhang2022digital,haghshenas2026digital,Jin2025}.

\subsection{Pauli transfer matrix and trigonometric expansion of observable dynamics of \DQS}
\label{app:preliminary-trigonometric}
In this subsection, we first review the Pauli transfer matrix (PTM) representation of quantum states, quantum circuits, and observables. Then, we describe the finite trigonometric representation of \DQS observable dynamics in Eq.~\eqref{eq:preliminary-observable-dynamics} based on the PTM representation.

\medskip

\noindent \textbf{Pauli transfer matrix.} We begin with the Pauli–Liouville representation of quantum states and observables. Let $\widetilde{\mathcal{P}}_N=\frac{1}{\sqrt{2^N}}  \{\mathbb{I},X,Y,Z\}^{\otimes N}
$ denote the normalized $N$-qubit Pauli basis,  whose elements satisfy $\Tr(\widetilde P_i\widetilde P_j)
=\delta_{ij}$ for any $P_i,P_j\in \widetilde{\mathcal{P}}_N$.
An $N$-qubit operator $O$ can be represented as a $4^N$-dimensional vector of its Pauli coefficients, namely,
\begin{equation}
    |O\rangle\rangle
    =
    \left[
        \operatorname{Tr}(O\widetilde P_1),
        \ldots,
        \operatorname{Tr}(O\widetilde P_{4^N})
    \right]^{\top}.
    \label{eq:preliminary-ptm-vector}
\end{equation}
Similarly, a density matrix $\rho$ admits the representation $|\rho\rangle\rangle =  [
    \operatorname{Tr}(\rho\widetilde P_1),
    \ldots,
    \operatorname{Tr}(\rho\widetilde P_{4^N})
]^{\top} $, satisfying $\langle\langle \rho|\rho\rangle\rangle =\Tr(\rho^2)=1$ for a pure state.

In the Heisenberg picture, a unitary $U(\bx)$ transforms an observable $O$ as $O'=U(\bx)^\dagger O U(\bx)$. 
In the Pauli–Liouville representation, this transformation can be expressed as $|O'\rangle\rangle=\mathbf U(\bx)|O\rangle\rangle$, where $\mathbf U(\bx)$ is the PTM associated with the Heisenberg evolution under $U(\bx)$, with matrix elements
\begin{equation} 
    [\mathbf{U}(\bx)]_{ij} =
     \operatorname{Tr}\left[ \widetilde P_i U(\bx)^\dagger \widetilde P_j U(\bx) \right]. 
     \label{eq:preliminary-ptm} 
\end{equation}
Specifically, a Pauli rotation
$   \mathrm{RP}(\bx_l)
    =
    e^{-\imath\bx_l P/2}$
has a PTM with trigonometric decomposition 
\begin{equation}
    \mathbf{RP}(\bx_l)
    =
    \mathbf{D}^{(P)}_0
    +
    \cos(\bx_l)\mathbf{D}^{(P)}_1
    +
    \sin(\bx_l)\mathbf{D}^{(P)}_{-1},
    \label{eq:preliminary-pauli-rotation-ptm}
\end{equation}
where $\mathbf{D}^{(P)}_0$, $\mathbf{D}^{(P)}_1$, and $\mathbf{D}^{(P)}_{-1}$ are fixed matrices determined solely by the Pauli generator $P\in \{\mathbb{I},X,Y,Z\}^{\otimes N}$. For the rotation gate $\mathrm{RZ}$, the matrices $\mathbf{D}^{(Z)}_0$, $\mathbf{D}^{(Z)}_1$, and  $\mathbf{D}^{(Z)}_{-1}$ are given by \begin{equation}\label{append:eq:ptm_basis_noiseless}
	\mathbf{D}^{(Z)}_0 = \left(\begin{matrix}
		1 & 0 & 0 & 0\\
		0 & 0 & 0 & 0\\
		0 & 0 & 0 & 0\\
		0 & 0 & 0 & 1
	\end{matrix}\right), \quad 	
        \mathbf{D}^{(Z)}_1 = \left(\begin{matrix}
		0 & 0 & 0 & 0\\
		0 & 1 & 0 & 0\\
		0 & 0 & 1 & 0\\
		0 & 0 & 0 & 0
	\end{matrix}\right), 
	\quad 	\mathbf{D}^{(Z)}_{-1} = \left(\begin{matrix}
		0 & 0 & 0 & 0\\
		0 & 0 & -1 & 0\\
		0 & 1 & 0 & 0\\
		0 & 0 & 0 & 0
	\end{matrix}\right).
\end{equation}

\medskip
\noindent \textbf{Trigonometric expansion of \DQS observable dynamics.} The above PTM decomposition allows the observable dynamics generated by Trotterized circuits in Eq.~\eqref{eq:preliminary-observable-dynamics} to be expressed as finite sums of trigonometric functions. We begin from the PTM representation of the first-order Trotter circuit $U_{\mathsf{H}} (\bx,r)$, where each parameter $\bx_l$ appears in at most $Lr$ Pauli rotations with angle $2\mathrm{T}\bx_i/r$. By composing the corresponding PTMs and applying standard trigonometric identities, the PTM of the first-order circuit admits the expansion
\begin{equation}
    \mathbf U_{\mathsf H} (\bx,r)
=
\sum_{\bomega\in\Lambda }
\Phi_{\bomega} (\bx,r)\cdot
\mathbf{U}_{\boldsymbol\omega} ,
\end{equation}
where $\Phi_{\bomega} (\bx,r)$ denotes the trigonometric basis function defined as
\begin{equation}
    \label{eq:tri_basis_function}
    \Phi_{\bomega} (\bx,r)=
    \prod_{i=1}^d \begin{cases}
        1, & \bomega_j=0,\\
        \sqrt2\cos\left(\frac{2\bomega_j \bx_j\mathrm{T}}{r} \right), & \bomega_j\in \{-Lr,\cdots,-1\},\\
        \sqrt2\sin\left(\frac{2\bomega_j \bx_j\mathrm{T}}{r} \right), & \bomega_j\in \{1,\cdots, Lr\}.
    \end{cases}
\end{equation}
Here, $\bomega\in\Lambda =\{-Lr,\ldots,Lr\}^{d}$ is a $d$-dimensional index vector specifying the trigonometric modes, and $\mathbf U_{\bomega} $ denotes the corresponding coefficient matrix, which depends on the circuit structure and evolution parameters but is independent of $\bx$. Consequently, the first-order observable dynamics admits the trigonometric expansion
\begin{equation}\label{eq:1-order-tri-exp}
    f_{\mathsf H} (\bx,r)
=
\sum_{\bomega\in\Lambda }
\bm{c}_{\bomega} 
\Phi_{\bomega} (\bx,r),
\end{equation}
where
$\bm{c}_{\bomega} =\langle\langle\rho_0|
\mathbf U_{\bomega} |O\rangle\rangle$ is a real coefficient.

\subsection{Literature review}
\label{app:preliminary-literature}

In this section, we review prior works relevant to this study, which can be broadly classified into three categories: digital quantum simulation of many-body dynamics, classical simulation of quantum dynamics, and learning-based classical surrogates for quantum dynamics. In the following, we will review research for each category above and clarify their differences from the present work.

\medskip
\noindent \textbf{Digital quantum simulation of many-body dynamics.}
\DQS serves as a powerful framework for studying quantum dynamics on gate-based quantum processors by decomposing Hamiltonian time-evolution operators into sequences of elementary quantum gates~\cite{Lloyd1996,Fauseweh2024}. Advances from early experimental demonstrations to large-scale programmable quantum processors have substantially expanded the scope of many-body dynamics accessible through \DQS, encompassing Hamiltonians motivated by scientific problems across diverse disciplines~\cite{lanyon2011universal,salathe2015digital,kim2023evidence,haghshenas2026digital}. In condensed-matter physics, \DQS has been employed to investigate nonequilibrium phenomena, including time-crystalline order, topological phases, and many-body thermalization~\cite{mi2022time,zhang2022digital,evered2025probing}. In high-energy physics, representative applications include particle production, confinement, and string-breaking dynamics~\cite{martinez2016real,nguyen2022digital,mildenberger2025confinement,cochran2025visualizing,farrell2026digital}. \DQS has also been used to investigate fundamental problems in quantum information science, such as quantum information scrambling and the protection of logical coherence~\cite{Jin2025,landsman2019verified,mcginley2022quantifying}.

A central objective of these investigations is to uncover the physical mechanisms governing many-body dynamics by varying Hamiltonian parameters and examining the resulting observable dynamics~\cite{mi2022time,zhang2022digital,cochran2025visualizing,Jin2025}. To facilitate such investigations, extensive efforts have been devoted to developing efficient Hamiltonian simulation algorithms and circuit implementations~\cite{childs2021theory,clinton2021hamiltonian,kivlichan2018quantum}, error mitigation techniques~\cite{temme2017error,van2023probabilistic,kandala2019error}, and quantum measurement protocols~\cite{brydges2019probing,huang2020predicting,elben2023randomized}, thereby improving the efficiency and reliability of \DQS experiments. 
However, existing studies often explore dynamical landscapes only within restricted parameter regions, owing to the substantial experimental overhead associated with repeated circuit executions and measurements. 

Our work addresses this limitation from a learning perspective. By constructing a dynamical surrogate with near-optimal sample complexity from limited simulation data, we enable efficient predictions across broad Hamiltonian parameter spaces, thereby extending the scope of \DQS investigations and facilitating the exploration of previously unexplored many-body phenomena.

\medskip
\noindent \textbf{Classical simulation of quantum dynamics.}
Classical simulation of quantum dynamics aims to predict the time evolution of quantum systems and their observable dynamics using exclusively classical computational resources. Representative approaches include tensor networks~\cite{vidal2003efficient,vidal2004efficient,haegeman2011time,white2004real}, neural quantum states~\cite{carleo2017solving,schmitt2020quantum,sinibaldi2023unbiasing}, and Pauli propagation~\cite{rall2019simulation,rudolph2026pauli}. Recent advances have substantially extended the capabilities of classical simulators in investigating complex many-body dynamics. For instance, belief-propagation tensor networks have been employed to simulate kicked-Ising dynamics on heavy-hexagon lattices~\cite{tindall2024efficient}, while neural quantum states combined with Taylor-root expansions have enabled the simulation of many-electron dynamics~\cite{nys2024ab}. Truncated Pauli propagation has also shown promising capabilities in simulating real-time quantum dynamics on higher-dimensional lattices~\cite{beguvsic2024fast,begusic2025sparse}. 

Despite these advances, the growth of entanglement and operator complexity during quantum evolution can render direct classical simulation computationally prohibitive. Even in regimes amenable to classical simulation, predicting complex many-body dynamics at a single Hamiltonian parameter setting can be computationally expensive, making systematic exploration across broad parameter spaces particularly challenging. In contrast, our dynamical surrogate learns the dynamical landscape over a broad Hamiltonian parameter space from a limited number of simulation results, enabling efficient predictions at previously unseen parameter settings without repeatedly simulating the underlying quantum evolution.

\medskip
\noindent \textbf{Learning-based classical surrogates for quantum dynamics.}
Learning-based classical surrogates adopt a data-driven paradigm to predict observable dynamics across different system parameters using limited data collected from quantum experiments or classical simulations. Depending on the underlying learning algorithms, these predictive surrogates can be broadly classified into deep learning-based surrogates and machine learning-based surrogates, which we review separately below. We also refer interested readers to Ref.~\cite{du2026artificial} for a comprehensive review of this research direction.

\smallskip
\noindent\textit{Deep learning-based surrogates.}
Deep learning-based surrogates employ deep neural networks to construct predictive models of quantum systems. Owing to their expressive power and architectural flexibility, these surrogates have been extensively explored for predicting quantum dynamics and physical properties. A prominent line of research focuses on predicting observable dynamics across different Hamiltonian parameters, driving protocols, and evolution times, with applications ranging from single-qubit dynamics to interacting many-body systems and dissipative quantum systems~\cite{flurin2020using,ullah2022predicting,mohseni2024deep,an2025dual,zhang2024artificial,zhang2025neural,shah2026fourier}. Related studies have extended this learning paradigm to the emulation of quantum processes and the prediction of diverse physical properties of quantum systems from limited measurement data~\cite{wu2024learning,du2026shadownet,zhao2025rethink,wang2026aide}.

Despite their promising empirical performance, deep learning-based surrogates generally lack rigorous theoretical guarantees on the sample and computational cost required to achieve a prescribed prediction accuracy. Our work addresses this limitation by developing a theoretically grounded dynamical surrogate tailored to \DQS, with near-optimal sample-complexity guarantees and provable computational efficiency.

\smallskip
\noindent\textit{Machine learning-based surrogates.}
Machine learning-based surrogates exploit the mathematical structure of parameterized quantum circuits to construct explicit linear models over structured feature maps with theoretical guarantees. Existing approaches have primarily employed Fourier features and their equivalent trigonometric representations~\cite{schreiber2023classical,landman2022classically,sweke2025potential,du2025efficient,liao2026predictive,wang2026learnable}, with various strategies including random Fourier-feature sampling~\cite{landman2022classically,sweke2025potential}, low-Hamming-weight truncation~\cite{du2025efficient,liao2026predictive},  local Taylor-expansion approximations~\cite{lerch2026efficient}, and more tailored features~\cite{duan2026foundationmodelsquantumdynamics} to reduce the computational cost of high-dimensional feature spaces. More recently, Ref.~\cite{liao2026predictive} experimentally demonstrated predictive surrogates for variational quantum optimization and dynamical phase identification on superconducting quantum processors. 

However, these methods are primarily designed for generic parameterized quantum circuits, with sample-complexity bounds that can become prohibitively large as finer Trotterization increases the depth of \DQS circuits. Unlike existing approaches, our dynamical surrogate explicitly exploits the repeated parameter structure of Trotterized Hamiltonian dynamics. This enables us to establish near-optimal sample-complexity guarantees governed by the number and structure of tunable Hamiltonian parameters, their parameter ranges, and the evolution time, independently of the Trotter step count, thereby substantially improving the efficiency of learning and exploring broad dynamical landscapes through classical surrogates.

\section{Orthonormal trigonometric feature representation of the observable dynamics}
\label{app:local-gram-spectral-structure}

In this section, we introduce an orthonormal trigonometric feature representation of the observable dynamics generated by first-order Trotter circuits and establish several technical lemmas about the properties of the orthonormal trigonometric features. This representation and the achieved results will be used for the construction of the dynamical surrogate and the theoretical analysis of its efficiency in SI.~\ref{app:gram-spectrum-upper-bound}. 

\medskip

\noindent \textbf{Optimal feature space for approximating $f_{\mathsf H} (\bx)$.}
We begin by expressing the observable dynamics in terms of a tensor-product trigonometric feature vector, which allows us to characterize the optimal low-dimensional feature spaces for approximating these functions. Recall from Eq.~\eqref{eq:1-order-tri-exp} that, for a Hamiltonian $\mathsf{H}(\bx)\in\mathcal{H}_{d,L}$ and a fixed evolution time $\mathrm{T}$, the observable dynamics generated by the first-order Trotter circuit admit the trigonometric expansion 
$$f_{\mathsf H} (\bx,r)=\sum_{\bomega\in\Lambda }
\bm{c}_{\bomega} 
\Phi_{\bomega} (\bx,r),$$ where $\bm{c}_{\bomega} $ is the structure-dependent coefficient, $\Lambda =\{-Lr,\cdots,Lr\}^d$ refers to the index set, and $\Phi_{\bomega} (\bx,r)$ is the trigonometric basis function in Eq.~\eqref{eq:tri_basis_function}. Specifically, each basis function factorizes as $\Phi_{\bomega} (\bx,r)=\prod_{j=1}^d \bphi_{\bomega_j}(\bx_j,r)$,
where the univariate trigonometric basis functions $\bphi_{\bomega_j}(\bx_j,r)$ are defined as $\bphi_{\bomega_j}(\bx_j,r)=\mathbbm{1}\{\bomega_j=0\}+\sqrt{2} \cos \left(\frac{2\bomega_j\bx_j \mathrm{T}}{r} \right) \cdot \mathbbm{1}\{\bomega_j\in[Lr]\}+\sqrt{2} \sin \left(\frac{2\bomega_j\bx_j \mathrm{T}}{r} \right) \cdot \mathbbm{1}\{-\bomega_j\in[Lr]\}$.
Collecting these univariate functions in the order $\{0,1,-1,\ldots,Lr,-Lr\}$, we define the $(2Lr+1)$-dimensional trigonometric feature vector
\begin{equation}
    \bm{\phi}(\bx_j,r)=\bigl[
    1,\sqrt{2}\cos(2\bx_j\mathrm T/r),
    \sqrt{2}\sin(2\bx_j\mathrm T/r),
    \ldots,
    \sqrt{2}\cos(2Lr\bx_j\mathrm T/r),
    \sqrt{2}\sin(2Lr\bx_j\mathrm T/r)
    \bigr]^{\top}.
    \label{eq:phi_vector}
\end{equation}
The product structure of the basis functions then allows us to construct the full trigonometric feature vector as the tensor product $\bm{\Phi}(\bm{x},r)=
\bigotimes_{j=1}^{d}\bm{\phi}(\bx_j,r)$. By construction, each component of $\bm{\Phi}(\bm{x})$, indexed by $\bm{\omega}=(\bomega_1,\cdots,\bomega_d)\in\Lambda $, corresponds to the trigonometric basis function $[\bm{\Phi}(\bm{x},r)]_{\bm{\omega}}
=\prod_{j=1}^{d}\bphi_{\bomega_j}(\bx_j) =
\Phi_{\bm{\omega}} (\bm{x},r)$.

As a result, the original trigonometric expansion can be equivalently expressed as
\begin{equation}
    f_{\mathsf H} (\bm{x},r)= \langle\bm{c} ,\bm{\Phi}(\bm{x},r)\rangle,
    \label{eq:f_inner_product_vector}
\end{equation}
where $\bm{c} =[c_{\bm{\omega}} ]_{\bm{\omega}\in\Lambda }$ is the $(2Lr+1)^d$-dimensional coefficient vector, ordered consistently with the tensor-product features. 
In the following, we fix the number of Trotter steps $r$ and write $f(\bx,r)$ simply as $f(\bx)$ for convenience.

Although this representation is exact, the feature-space dimension $(2Lr+1)^d$ grows exponentially with the number of Hamiltonian parameters $d$ and increases with the Trotter step count $r$. A natural approach to reducing the complexity of classical surrogates is to restrict the predictor to a lower-dimensional trigonometric feature space. However, such truncation can introduce approximation errors, and retaining a sufficient number of features to guarantee a prescribed accuracy may still incur substantial sample and computational costs.

This motivates us to investigate the optimal approximation capabilities of lower-dimensional feature spaces for the trigonometric function class considered here. Specifically, we characterize the minimum worst-case mean-squared approximation error achievable by a linear feature space of any prescribed dimension. The following lemma identifies the optimal approximation space in terms of the eigenspectrum of the feature Gram matrix, with its proof provided in SI.~\ref{app:optimal-gram-space}.

\begin{lemma}[Optimal approximation feature space]
    \label{lem:optimal-gram-subspace}
    Consider the $Q$-dimensional trigonometric feature vector $\bm{\Phi}(\bm{x})$ defined in Eq.~\eqref{eq:f_inner_product_vector}, where $Q=(2Lr+1)^d$. Under the input distribution
    $\mathbb D=\operatorname{Unif}([-R/2,R/2]^d)$, define the corresponding feature Gram matrix as
    \begin{equation}
        \mathsf G_{\bPhi}
        =
        \mathbb E_{\bx\sim\mathbb D}
        [\bPhi(\bx)\bPhi(\bx)^\top],
    \end{equation}
    Let $\lambda_{\bPhi}^{(1)} \ge\cdots\ge\lambda_{\bPhi}^{(Q)}>0$ denote the eigenvalues of $\mathsf G_{\bPhi}$ with corresponding orthonormal
    eigenvectors $\{\bm{u}_{\bPhi}^{(k)}\}_{k=1}^{Q}$.  For any integer $q\in [Q-1]$, we consider approximating the bounded trigonometric function class
    \begin{equation}
        \mathcal{F}_{B}=\{f(\bx)=\langle\bm{c},\bPhi(\bx)\rangle~|~\|\bm{c}\|_2\le B\}
    \end{equation}
    using a $q$-dimensional linear function space $\mathcal V\subseteq L^2(\mathbb D)$ spanned by $q$ linearly independent functions, namely, $\mathcal V=\operatorname{span}\{g_1,\cdots,g_q\}$, where $g_1,\cdots,g_q\in L^2(\mathbb D)$. Then, the minimum worst-case mean-squared approximation error over all such spaces is given by
    \begin{equation}
        \inf_{\dim\mathcal V=q}
        \sup_{\|\bm{c}\|_2\le B}
        \inf_{g\in\mathcal V}
        \mathbb E_{\bx\sim\mathbb D}
        \left|
            \langle\bm{c},\bPhi(\bx)\rangle-g(\bx)
        \right|^2
        =B^2\lambda_{\bPhi}^{(q+1)}.
        \label{eq:optimal-gram-subspace}
    \end{equation}
    Moreover, the minimum is attained by the feature space
    $\mathcal V^\star=
    \operatorname{span}\{
    \langle\bm{u}_{\bPhi}^{(1)} ,\bPhi(\bx)\rangle,\ldots,
    \langle\bm{u}_{\bPhi}^{(q)}, \bPhi(\bx)\rangle\}$.
\end{lemma}

Lemma~\ref{lem:optimal-gram-subspace} establishes that the leading eigenvectors of the feature Gram matrix $\mathsf{G}_{\bPhi}$ determine an optimal approximation space for the bounded trigonometric function class $\mathcal{F}_{B}$. For first-order Trotter circuits, the observable bound $\|O\|_\infty\leq B$, together with the orthonormality of the trigonometric basis over a complete period, implies $\|\bm{c} \|_2\leq B$, and hence $f_{\mathsf H} \in\mathcal{F}_B$. Motivated by this result, we construct the corresponding orthonormal trigonometric feature basis to represent these observable dynamics $f_{\mathsf H} $ and investigate their approximation properties when given a restricted feature dimension.

\medskip

\noindent \textbf{Orthonormal trigonometric feature representation of $f_{\mathsf H} (\bx)$.}
To construct the orthonormal trigonometric feature representation,
we exploit the tensor-product structure of the trigonometric features $\bPhi(\bx)=\otimes_{j=1}^d \bphi(\bx_j)$ in Eq.~\eqref{eq:phi_vector} and the input distribution $\mathbb{D}$.
In particular, the full Gram matrix factorizes as
$\mathsf G_{\bPhi}=\mathsf G_{\bphi}^{\otimes d}$, where the univariate Gram matrix admits the eigendecomposition
\begin{equation}
    \mathsf G_{\bphi}
    =\mathbb E_{\bx_j\sim\operatorname{Unif}([-R/2,R/2])}
    [\bphi(\bx_j)\bphi(\bx_j)^\top]
    =\sum_{k=1}^{2Lr+1}
    \lambda_{\bphi}^{(k)}\ket{\bu_{\bphi}^{(k)}}\bra{\bu_{\bphi}^{(k)}},
    \label{eq:upper-feature-amplitude}
\end{equation}
where $\lambda_{\bphi}^{(1)} \ge\cdots\ge\lambda_{\bphi}^{(2Lr+1)}>0$ and $\{\bu_{\bphi}^{(k)}\}$ are the corresponding orthonormal eigenvectors. Based on this eigendecomposition, we define the univariate orthonormal trigonometric features as
\begin{equation}
    \bpsi_k(\bx_j)=\bigl(\lambda_{\bphi}^{(k)}\bigr)^{-1/2} \braket{\bm{u}_{\bphi}^{(k)},\bphi(\bx_j)},\quad \mbox{with~} k\in [2Lr+1].
\end{equation}
By construction, these functions are orthonormal under the uniform distribution over $[-R/2,R/2]$, satisfying $\mathbb{E}_{\bx_j\sim\operatorname{Unif}([-R/2,R/2])} \bpsi_k(\bx_j) \bpsi_{k'}(\bx_j)=\delta_{k,k'}$. Extending this univariate representation to the $d$-dimensional parameter space, we define the tensor-product orthonormal trigonometric feature vector as $\bPsi(\bx)=\bigotimes_{j=1}^d\bpsi(\bx_j)$, where $\bm\psi(\bx_j)=[\bpsi_1(\bx_j),\ldots,\bpsi_{2Lr+1}(\bx_j)]^\top$. Each component, indexed by $\bm k=(\bm{k}_1,\cdots,\bm{k}_d)\in[2Lr+1]^d$, is given by $\bPsi_{\bm k}(\bx)=\prod_{j=1}^d \bpsi_{\bm{k}_j}(\bx_j)$.

Since the input distribution \(\mathbb D\) factorizes across the \(d\) coordinates, these tensor-product features remain orthonormal under \(\mathbb D\). As a result, the observable dynamics function $f_{\mathsf H} (\bx)$ admits the exact orthonormal trigonometric feature expansion
\begin{equation}
    f_{\mathsf H} (\bm{x})= \sum_{\bm{k}\in[2Lr+1]^d}\bm{\alpha}_{\bm{k}}\bPsi_{\bm k}(\bm{x}),
\end{equation}
where $\bm{\alpha}_{\bm k}
=\mathbb E_{\bm x\sim\mathbb D}
[f(\bm x)\bPsi_{\bm k}(\bm x)]$ denotes the corresponding expansion coefficient. This representation provides an orthonormal feature basis adapted to the parameter domain, enabling the construction of reduced-dimensional classical surrogates by retaining only a selected subset of orthonormal trigonometric features. Specifically, for an index set $\Lambda'\subseteq[2Lr+1]^d$, the truncated orthonormal trigonometric feature representation is given by
$
\sum_{\bm k\in\Lambda'}
\bm{\alpha}_{\bm k}\bPsi_{\bm k}(\bm x)$. By orthonormality, the resulting mean-squared approximation error is exactly $
\sum_{\bm{k}\notin\Lambda'}
|\bm{\alpha}_{\bm{k}}|^2$.

\medskip

\noindent \textbf{Spectral properties of orthonormal trigonometric features.} To analyze the approximation error introduced by truncating the orthonormal trigonometric features, we introduce a second-order differential operator $\mathcal{L}_{\mathsf G}$ associated with the univariate orthonormal trigonometric features, motivated by Slepian's discrete prolate spectral theory~\cite{slepian1978discrete}. For $0<R\mathrm{T}/r\leq1$, we define $\mathcal{L}_{\mathsf G}$ through its action on a sufficiently smooth univariate function $f(x)$ as follows, 
\begin{equation}
    \mathcal{L}_{\mathsf G}[f](x)
    =-\frac{r^2}{2\mathrm T^2}\frac{\mathrm{d}}{\mathrm{d}x}
    \left[
    \left(
    \cos\left( \frac{2x\mathrm T}{r}\right)-\cos\left( \frac{R\mathrm T}{r}\right)
    \right)f'(x)
    \right]
    +2Lr(Lr+1)\left(1-\cos\left( \frac{2x\mathrm T}{r}\right)\right)f(x).
    \label{eq:local-gram-operator-x}
\end{equation}

The following two lemmas establish complementary properties of this operator that underpin our truncation analysis in SI.~\ref{app:gram-spectrum-upper-bound}. First, the univariate orthonormal trigonometric features are eigenfunctions of $\mathcal{L}_{\mathsf G}$, with corresponding differential eigenvalues that grow at least quadratically with the feature index. Second, repeated applications of $\mathcal{L}_{\mathsf G}$ to \DQS observable dynamics functions satisfy explicit norm bounds. Together, these results enable us to control the coefficients associated with discarded orthonormal trigonometric features and establish approximation-error bounds for the truncated orthonormal trigonometric feature representation.

\begin{lemma}[Spectral properties of orthonormal trigonometric features]
    \label{lem:upper-local-gram-properties}
    Following the notation in Lemma~\ref{lem:optimal-gram-subspace}. Suppose $0<R\mathrm T/r\le1$. Let $\lambda_{\bphi}^{(1)}>\cdots>\lambda_{\bphi}^{(2Lr+1)}$ be the eigenvalues of the univariate Gram matrix $\mathsf{G}_{\bphi}$ defined in Eq.~\eqref{eq:upper-feature-amplitude}.
    The orthonormal trigonometric features $\{\bpsi_k\}_{k=1}^{2Lr+1}$
    are eigenfunctions of $\mathcal{L}_{\mathsf G}$ in Eq.~\eqref{eq:local-gram-operator-x}, satisfying
    $\mathcal{L}_{\mathsf G}[\bpsi_k]=\mu^{(k)}\bpsi_k$.
    Their corresponding eigenvalues obey
    \begin{equation}
        \mu^{(1)}<\cdots<\mu^{(2Lr+1)},
    \end{equation}
    and for any $k\in [2Lr+1]$, we have
    \begin{equation}
        \mu^{(k)}\ge\frac4{\pi^2}(k-1)k.
    \end{equation}
\end{lemma}

\begin{lemma}[Differential bound for observable dynamics functions]
    \label{lem:upper-repeated-differential-bound}
    Let $f_{\mathsf H} $ be an observable dynamics function generated
    by a first-order Trotter circuit, as defined in Eq.~\eqref{eq:f_inner_product_vector}, with a bounded observable $\|O\|_\infty\le B$.
    Suppose $0<R\mathrm T/r\le1$, and let
    $\mathcal L_{\mathsf{G},j}$ denote $\mathcal L_{\mathsf{G}}$ acting on
    the $j$-th parameter $\bx_j$.
    Then, for any integer $z\ge1$ and $j\in[d]$,
    \begin{equation}
        \mathbb E_{\bx\sim\mathbb D}
        \left[
        \left|\mathcal{L}_{\mathsf{G},j}^z [f_{\mathsf H} 
        ](\bx)\right|^2
        \right]
        \le
        B^2\left[8(LR\mathrm T+z)^2\right]^{2z},
    \end{equation}
    where $\mathcal L_{\mathsf{G},j}^z $ denotes the $z$-fold composition of $\mathcal L_{\mathsf{G},j}$ with itself.
\end{lemma}

\subsection{Optimal approximation feature subspace --
proof of \Cref{lem:optimal-gram-subspace}}
\label{app:optimal-gram-space}

\begin{proof}[Proof of \Cref{lem:optimal-gram-subspace}]
Let $Q=(2Lr+1)^d$, and consider the eigendecomposition
of the feature Gram matrix
\begin{equation}
    \mathsf G_{\bPhi}
    =
    \sum_{k=1}^{Q}
    \lambda_{\bPhi}^{(k)} \ket{\bm{u}_{\bPhi}^{(k)}}\bra{
    \bm{u}_{\bPhi}^{(k)}},
\end{equation}
where $\lambda_{\bPhi}^{(1)}\ge\cdots\ge\lambda_{\bPhi}^{(Q)} >0$ and
$\{\bm{u}_{\bPhi}^{(k)} \}_{k=1}^{Q}$ are the corresponding
orthonormal eigenvectors.

We first show that the $q$-dimensional feature space $\mathcal V^\star =\operatorname{span}\left\{\langle\bm{u}_{\bPhi}^{(k)} ,\bPhi(\bx)\rangle: k\in[q] \right\}$
achieves a worst-case mean-squared approximation error of $B^2\lambda_{\bPhi}^{(q+1)}$. For any coefficient vector $\bm{c}$ satisfying
$\|\bm{c}\|_2\le B$, consider an arbitrary
function $g\in\mathcal V^\star$ of the form
\begin{equation}
    g(\bx) = \sum_{k=1}^{q} \bm{a}_k\cdot \langle\bm{u}_{\bPhi}^{(k)},\bPhi(\bx)\rangle,
    \qquad
    \bm{a}\in\mathbb R^q.
\end{equation}
Using the Gram eigendecomposition and the
orthonormality of its eigenvectors, the
mean-squared approximation error can be expressed as
\begin{align}
    \mathbb E_{\bx\sim\mathbb D}
    \left[ \left(
    \langle\bm{c},\bPhi(\bx)\rangle
    -g(\bx) \right)^2\right]
    = \sum_{k=1}^{q}
    \lambda_{\bPhi}^{(k)} 
    \left(
    \langle\bm{u}_{\bPhi}^{(k)} ,\bm{c}\rangle-\bm{a}_k
    \right)^2+
    \sum_{k=q+1}^{Q}
    \lambda_{\bPhi}^{(k)} 
    \langle\bm{u}_{\bPhi}^{(k)} ,\bm{c}\rangle^2.
\end{align}
The first term is minimized by choosing
$\bm{a}_k=\langle\bm{u}_{\bPhi}^{(k)} ,\bm{c}\rangle$
for all $k\in[q]$. As a result, we have
\begin{align}
    \inf_{g\in\mathcal V^\star}
    \mathbb E_{\bx\sim\mathbb D}
    \left[
    \left(
    \langle\bm{c},\bPhi(\bx)\rangle
    -g(\bx)
    \right)^2
    \right]
    =
    \sum_{k=q+1}^{Q}
    \lambda_{\bPhi}^{(k)} 
    \langle\bm{u}_{\bPhi}^{(k)} ,\bm{c}\rangle^2  \le
    \lambda_{\bPhi}^{(q+1)} \|\bm{c}\|_2^2
    \le B^2\lambda_{\bPhi}^{(q+1)} .
\end{align}
where the first inequality follows from the nonincreasing ordering of the Gram eigenvalues and the orthonormality of their eigenvectors, while the second follows from $\|\bm{c}\|_2\le B$. Since equality is attained by
$\bm{c}=B\bm{u}_{\bPhi}^{(q+1)} $, we obtain
\begin{align}
    \sup_{\|\bm{c}\|_2\le B}
    \inf_{g\in\mathcal V^\star}
    \mathbb E_{\bx\sim\mathbb D}
    \left[
    \left(
    \langle\bm{c},\bPhi(\bx)\rangle
    -g(\bx)
    \right)^2
    \right]=B^2\lambda_{\bPhi}^{(q+1)} .
\end{align}
It remains to show that no other $q$-dimensional
linear feature space can achieve a smaller
worst-case approximation error. To this end, consider an arbitrary
$q$-dimensional linear subspace
$\mathcal V\subseteq L^2(\mathbb D)$.
Since the functions $\langle\bm{u}_{\bPhi}^{(k)},\bPhi(\bx)\rangle$ with $k\in[q+1]$ are
linearly independent, there exists a nonzero
coefficient vector
\begin{equation}
    \bm{c}\in
    \operatorname{span}
    \left\{
    \bm{u}_{\bPhi}^{(1)},\ldots,\bm{u}_{\bPhi}^{(q+1)}
    \right\}
\end{equation}
such that the corresponding function $\langle\bm{c},\bPhi(\bx)\rangle$ is orthogonal to every function in $\mathcal V$ under $\mathbb D$. Indeed, orthogonality to the $q$-dimensional
space $\mathcal V$ imposes at most $q$
homogeneous linear constraints on the $q+1$ coefficients. Without loss of generality, we normalize $\bm{c}$ such that $\|\bm{c}\|_2=B$.

By orthogonality, the mean-squared approximation error is minimized at $g=0$, yielding
\begin{equation}
    \inf_{g\in\mathcal V}
    \mathbb E_{\bx\sim\mathbb D}
    \left[
    \left(
    \langle\bm{c},\bPhi(\bx)\rangle
    -g(\bx)
    \right)^2
    \right]=
    \bm{c}^\top
    \mathsf G_{\bPhi}\bm{c}=
    \sum_{k=1}^{q+1}
    \lambda_{\bPhi}^{(k)}
    \langle\bm{u}_{\bPhi}^{(k)},\bm{c}\rangle^2\ge
    \lambda_{\bPhi}^{(q+1)}\|\bm{c}\|_2^2
    =B^2\lambda_{\bPhi}^{(q+1)},
\end{equation}
where the inequality follows from
$\lambda_{\bPhi}^{(k)}\ge\lambda_{\bPhi}^{(q+1)}$
for all $k\in[q+1]$. Thus, no $q$-dimensional space can achieve a smaller worst-case approximation error than $\mathcal V^\star$, proving its optimality.
\end{proof}

\subsection{Spectral properties of orthonormal trigonometric features -- proof of \Cref{lem:upper-local-gram-properties}}
\label{app:gram-common-basis-proof}

The proof of \Cref{lem:upper-local-gram-properties}
will use the following result from
\cite{slepian1978discrete}.

\begin{lemma}[Discrete prolate spectral ordering]
    \label{lem:slepian-spectral-ordering}
    Let $0<\alpha<\pi$.
    Consider the real symmetric matrices
    $\mathsf C,\mathsf J\in
    \mathbb R^{(2Lr+1)\times(2Lr+1)}$,
    indexed by $p,q=-Lr,\ldots,Lr$, with entries
    \begin{equation}
    \begin{aligned}
        \mathsf C_{p,q}
        &=\frac{\alpha}{\pi}
        \operatorname{sinc}((p-q)\alpha),\\
        \mathsf J_{p,p}
        &=p^2\cos\alpha,\\
        \mathsf J_{p,p+1}=\mathsf J_{p+1,p}
        &=\frac{(Lr-p)(Lr+p+1)}{2},
    \end{aligned}
    \label{eq:slepian-prolate-matrices}
    \end{equation}
    where $\operatorname{sinc}(z)=\sin(z)/z$,
    with $\operatorname{sinc}(0)=1$,
    and the last identity holds for $-Lr\le p<Lr$.
    All other entries of $\mathsf J$ vanish.
    Then $\mathsf C$ and $\mathsf J$ share a real
    orthonormal eigenbasis, with their corresponding eigenvalues $\{\gamma_i\}, \{\chi_i\}$ satisfying
    \begin{equation}
        \gamma_1>\cdots>\gamma_{2Lr+1}, \quad
        \chi_1>\cdots>\chi_{2Lr+1}.
    \label{eq:slepian-spectral-ordering}
    \end{equation}
\end{lemma}

We are now ready to prove \Cref{lem:upper-local-gram-properties}.

\begin{proof}[Proof of \Cref{lem:upper-local-gram-properties}]
The proof proceeds in three steps. First, we show that the orthonormal trigonometric features are also eigenfunctions of $\mathcal L_{\mathsf{G}}$.
Second, we establish the reverse ordering between
the Gram and differential eigenvalues. Finally, we prove that the differential eigenvalues grow at least quadratically with the feature index.
    
\smallskip

\noindent\underline{\textit{Common eigenfunctions.}}
Since the functions $\{\bpsi_{k}\}$ are the
linear combinations of $\bphi$, 
we first compute the action of $\mathcal L_{\mathsf{G}}$  on the
components of $\bphi$.
Let $v_0(x)=1$ and, for $j\in [Lr]$, define
$v_j^{(c)}(x)=\sqrt2\cos(2jx\mathrm T/r)$ and
$v_j^{(s)}(x)=\sqrt2\sin(2jx\mathrm T/r)$.
For $2\le j\le Lr$, direct computation gives
\begin{equation}
    \mathcal L_{\mathsf{G}} v_j^{(\sigma)}
    =2\bigl[Lr(Lr+1)-j^2\cos(R\mathrm T/r)\bigr]
      v_j^{(\sigma)}
    -(Lr-j)(Lr+j+1)v_{j+1}^{(\sigma)}
    -(Lr+j)(Lr-j+1)v_{j-1}^{(\sigma)},
\label{eq:local-trigonometric-action}
\end{equation}
where $\sigma\in\{c,s\}$. It is clear that the coefficient of $v_{Lr+1}^{(\sigma)}$ vanishes at $j=Lr$.

The remaining cases are $j\in\{0, 1\}$, which gives
\begin{equation}
    \begin{aligned}
        \mathcal L_{\mathsf{G}} v_0
        &=2Lr(Lr+1)v_0
          -\sqrt2Lr(Lr+1)v_1^{(c)},\\
        \mathcal L_{\mathsf{G}} v_1^{(c)}
        &=2[Lr(Lr+1)-\cos(R\mathrm T/r)]v_1^{(c)}-(Lr-1)(Lr+2)v_2^{(c)}
          -\sqrt2Lr(Lr+1)v_0,\\
        \mathcal L_{\mathsf{G}} v_1^{(s)}
        &=2[Lr(Lr+1)-\cos(R\mathrm T/r)]v_1^{(s)}
        -(Lr-1)(Lr+2)v_2^{(s)}.
    \end{aligned}
\end{equation}

These expressions show that $\mathcal L_{\mathsf{G}}$ preserves the span of $\bphi$. Therefore, we can characterize its action by defining the action matrix $\mathsf M$ satisfying $\mathcal L_{\mathsf{G}}\bphi=\mathsf M\bphi$.
For convenience, we index the matrix by $0,(1,c),(1,s),\ldots,(Lr,c),(Lr,s)$,
with nonzero entries
\begin{equation}
\begin{aligned}
\mathsf M_{0,0}
    &=2Lr(Lr+1),\\
\mathsf M_{(j,\sigma),(j,\sigma)}
    &=2[Lr(Lr+1)-j^2\cos(R\mathrm T/r)],\\
\mathsf M_{0,(1,c)}
    &=\mathsf M_{(1,c),0}
      =-\sqrt2Lr(Lr+1),\\
\mathsf M_{(j,\sigma),(j+1,\sigma)}
    &=\mathsf M_{(j+1,\sigma),(j,\sigma)}=-(Lr-j)(Lr+j+1),
\end{aligned}
\label{eq:local-trigonometric-matrix}
\end{equation}
where $\sigma\in\{c,s\}$, the diagonal entries
apply for $1\le j\le Lr$, and the adjacent-mode
couplings for $1\le j<Lr$. All remaining entries vanish, so $\mathsf M$ is symmetric.

We now consider the action of $\mathcal L_{\mathsf{G}}$ on the orthonormal trigonometric features. By their definition and
$\mathcal L_{\mathsf{G}}\bphi=\mathsf M\bphi$, we have
\begin{equation}    
    \mathcal L_{\mathsf{G}}\bpsi_k
    =\lambda_k^{-1/2}\langle\bu^{(k)}_{\bphi}, \mathcal{L}_{\mathsf{G}}\bphi\rangle
    =\lambda_k^{-1/2}\langle\mathsf M\bu^{(k)}_{\bphi},\bphi\rangle.
\end{equation}
Since the components of $\bphi$ are linearly
independent, $\bpsi_k$ is an eigenfunction of
$\mathcal L_{\mathsf{G}}$ if and only if $\bu^{(k)}_{\bphi}$ is an
eigenvector of $\mathsf M$.
As $\mathsf{G}_{\bphi}$ and $\mathsf M$ are both real
symmetric, they admit a common orthonormal
eigenbasis if they commute.
We therefore move on to prove that
$\mathsf{G}_{\bphi}\mathsf M=\mathsf M \mathsf{G}_{\bphi}$.

To establish this commutation, let
$g=\langle\bm b,\bphi\rangle$ and
$h=\langle\ba,\bphi\rangle$ for arbitrary
$\ba,\bm b\in\mathbb R^{2Lr+1}$.
Using $\mathcal L_{\mathsf{G}}\bphi=\mathsf M\bphi$
and $\mathsf M=\mathsf M^\top$, we have
\begin{equation}    
\begin{aligned}
\bm b^\top \mathsf{G}_{\bphi}\mathsf M\ba
&=\mathbb E_{x\sim \operatorname{Unif}([-R/2,R/2])}[g(\mathcal L_{\mathsf{G}}h)],\\
\bm b^\top\mathsf M \mathsf{G}_{\bphi}\ba
&=\mathbb E_{x\sim \operatorname{Unif}([-R/2,R/2])}[(\mathcal L_{\mathsf{G}}g)h].
\label{eq:GM-A-symmetry}
\end{aligned}
\end{equation}
Thus, it suffices to show that $\mathcal L_{\mathsf{G}}$ is
symmetric under the inner product induced by
$\mathbb E_{x\sim \operatorname{Unif}([-R/2,R/2])}$.
Since $\cos(2x\mathrm T/r)-\cos(R\mathrm T/r)$
vanishes at both endpoints of the interval,
integration by parts gives
\begin{equation}
\begin{aligned}
\mathbb E_{x\sim \operatorname{Unif}([-R/2,R/2])}[g(\mathcal L_{\mathsf{G}}h)]
&=\frac{r^2}{2\mathrm T^2}
  \mathbb E_{x\sim \operatorname{Unif}([-R/2,R/2])}\Big[
  \bigl(\cos(2x\mathrm T/r)-\cos(R\mathrm T/r)\bigr)
  g'h'\Big]\\
&\quad+2Lr(Lr+1)\mathbb E_{x\sim \operatorname{Unif}([-R/2,R/2])}\Big[
  \bigl(1-\cos(2x\mathrm T/r)\bigr)gh\Big]\\
&=\mathbb E_{x\sim \operatorname{Unif}([-R/2,R/2])}[(\mathcal L_{\mathsf{G}}g)h].
\end{aligned}
\label{eq:local-A-symmetry}
\end{equation}

Combining \Cref{eq:local-A-symmetry,eq:GM-A-symmetry},
we conclude that
$\mathsf{G}_{\bphi}\mathsf M=\mathsf M \mathsf{G}_{\bphi}$ since $\ba$ and $\bm b$ are arbitrary. 
Therefore, they admit a common orthonormal eigenbasis
$\{\bu^{(k)}_{\bphi}\}_{k=1}^{2Lr+1}$ satisfying
\begin{equation}    
    \mathsf{G}_{\bphi}\bu^{(k)}_{\bphi}=\lambda^{(k)}_{\bphi}\bu^{(k)}_{\bphi},
    \qquad
    \mathsf M\bu^{(k)}_{\bphi}=\mu^{(k)}\bu^{(k)}_{\bphi}.
\end{equation}
Consequently, the orthonormal trigonometric features satisfy
$\mathcal L_{\mathsf{G}}\bpsi_k=\mu^{(k)}\bpsi_k$.

\smallskip
\noindent\underline{\textit{Reverse spectral ordering.}}
The commutation establishes a common eigenbasis, but does not determine the ordering of the corresponding eigenvalues. To establish this ordering, we apply \Cref{lem:slepian-spectral-ordering} with $\alpha=R\mathrm T/r$ by connecting $\mathsf{M}, \mathsf{G}_{\bphi}$ to 
the matrices $\mathsf{C}, \mathsf{J}$ via an orthogonal matrix $\mathsf{S}$. The orthogonal matrix $\mathsf{S}$ is defined with rows indexed by $-Lr,\ldots,Lr$ and columns indexed by $0,(1,c),(1,s),\ldots,(Lr,c),(Lr,s)$, whose entries are
\begin{equation}
\begin{aligned}
    \mathsf{S}_{p,0}&=\delta_{p,0},\\
    \mathsf{S}_{p,(j,c)}
    &=\frac{\delta_{p,j}+\delta_{p,-j}}{\sqrt2},\\
    \mathsf{S}_{p,(j,s)}
    &=\frac{\delta_{p,j}-\delta_{p,-j}}{\sqrt2},
\end{aligned}
\end{equation}
where $\delta$ denotes the Kronecker delta. Direct substitution into the matrix definitions gives
\begin{equation}
\begin{aligned}
    S^\top\mathsf C S
    &=\frac{\alpha}{\pi}\mathsf{G}_{\bphi},\\
    S^\top\mathsf J S
    &=Lr(Lr+1)I-\frac12\mathsf M.
\end{aligned}
\end{equation}

Since $S$ is orthogonal, these identities preserve the correspondence between the eigenvalues of the two matrices. By \Cref{lem:slepian-spectral-ordering},
\begin{equation}
    \lambda^{(k)}_{\bphi}=\frac{\pi}{\alpha}\gamma_k,
    \qquad
    \mu^{(k)}=2[Lr(Lr+1)-\chi_k].
\end{equation}
The strict ordering in \Cref{eq:slepian-spectral-ordering} therefore implies
\begin{equation}
    \lambda^{(k)}_{\bphi}>\cdots>\lambda^{(2Lr+1)}_{\bphi},
    \quad
    \mu^{(1)}<\cdots<\mu^{(2Lr+1)}.
\end{equation}
Thus, the Gram eigenvalues are simple,
and their eigenvectors are uniquely determined
up to sign and simultaneously diagonalize
$\mathsf M$ with the reverse spectral ordering.

\smallskip

\noindent\underline{\textit{Quadratic growth of the differential eigenvalues.}}
To establish a quadratic lower bound on the eigenvalues $\{\mu^{(k)}\}$, we first compare the quadratic forms associated with $\mathcal L_{\mathsf G}$ and the Legendre operator $\mathcal L_R$ and show that the former is lower-bounded by the latter. We then apply the min-max principle~\cite{horn2012matrix} to derive the desired eigenvalue bound from the known quadratic growth of the Legendre eigenvalues. For convenience, all expectations below are taken over $x\sim\operatorname{Unif}([-R/2,R/2])$.

The Legendre operator $\mathcal{L}_{R}$ can be written as
\begin{equation}
    \mathcal L_R
    =-\frac{d}{dx}\left[
        \left(\frac{R^2}{4}-x^2\right)
        \frac{d}{dx}
    \right].
    \label{eq:local-legendre-operator}
\end{equation}
For any real-valued $h$ in the span of $\bphi$, integration by parts yields the following quadratic forms
\begin{equation}
\begin{aligned}
\mathbb E_x[h(x)\cdot \mathcal{L}_{\mathsf{G}}[h](x)]
&=\mathbb E_x\left[
    \frac{\cos(2x\mathrm T/r)-\cos(R\mathrm T/r)}
         {2(\mathrm T/r)^2}|h'(x)|^2
\right]+2Lr(Lr+1)\mathbb E_x\left[
    \bigl(1-\cos(2x\mathrm T/r)\bigr)|h(x)|^2
\right],\\
\mathbb E_x[h(x)\cdot \mathcal{L}_R[h](x)]
&=\mathbb E_x\left[
    \left(\frac{R^2}{4}-x^2\right)|h'(x)|^2
\right].
\end{aligned}
\label{eq:local-A-energy}
\end{equation}
Here, the boundary terms vanish because both $\cos(2x\mathrm T/r)-\cos(R\mathrm T/r)$ and $R^2/4-x^2$ vanish at the endpoints.

The second term in $\mathbb E_x[h(x)(\mathcal L_{\mathsf{G}}h)(x)]$ is nonnegative, since $1-\cos(2x\mathrm T/r)\ge0$. It therefore suffices to compare the coefficients of the derivative terms. For the first term, we transform its coefficients into the product of sine terms as 
\begin{equation}
    \frac{\cos(2x\mathrm T/r)-\cos(R\mathrm T/r)}
          {2(\mathrm T/r)^2}
    =
    \frac{\sin((R/2+x)\mathrm T/r)
          \sin((R/2-x)\mathrm T/r)}
         {(\mathrm T/r)^2}.
         \label{eq:local-coefficient-equality}
\end{equation}
Since $0\le(R/2\pm x)\mathrm T/r\le R\mathrm T/r\le1$ for all $x\in [-R/2, R/2]$, we can further lowerbound
this coefficient with $\sin t\ge 2t/\pi$ for $0\le t\le1$ as
\begin{equation}
    \frac{\sin((R/2+x)\mathrm T/r)
    \sin((R/2-x)\mathrm T/r)}
   {(\mathrm T/r)^2}
    \ge
    \frac4{\pi^2}\left(\frac{R^2}{4}-x^2\right).
\label{eq:local-coefficient-bound}
\end{equation}
Substituting \Cref{eq:local-coefficient-bound,eq:local-coefficient-equality} into \Cref{eq:local-A-energy}, we establish the desired quadratic-form comparison,
\begin{equation}
    \mathbb E_x \big[ h(x) \cdot \mathcal L_{\mathsf{G}}[h](x) \big]
    \ge\frac4{\pi^2}\mathbb E_x \big[h(x) \cdot \mathcal{L}_R[h](x) \big].
    \label{eq:local-form-comparison}
\end{equation}

The eigenfunctions of $\mathcal L_R$ are normalized Legendre polynomials $\widehat P_j(x)=\sqrt{2j+1}P_j(2x/R)$ with eigenvalues $j(j+1)$.
These eigenfunctions further form a complete orthonormal basis under the uniform distribution on $[-R/2,R/2]$~\cite{nistDLMFLegendre}.
By orthonormality, completeness, and integration
by parts, the quadratic form admits the expansion
\begin{equation}
    \mathbb E_x[h(x)\cdot \mathcal{L}_R[h](x)]
    =\sum_{j=0}^{\infty}
        j(j+1)\left|\mathbb E_x[h(x)\widehat P_j(x)]\right|^2.
    \label{eq:local-legendre-energy-expansion}
\end{equation}

The quadratic growth of these eigenvalues implies
that functions orthogonal to the first $k-1$
Legendre polynomials have energy at least $(k-1)k$
times their squared norm.
To exploit this property, consider the
$k$-dimensional space
$\operatorname{span}\{\bpsi_1,\ldots,\bpsi_k\}$.
We seek a nonzero function
$h=\sum_{\ell=1}^k\zeta_\ell\bpsi_\ell$
that is orthogonal to
$\widehat P_0,\ldots,\widehat P_{k-2}$.
These orthogonality conditions require
\begin{equation}
    \sum_{\ell=1}^k
    \zeta_\ell\cdot \mathbb E_x[\bpsi_\ell(x)\widehat P_j(x)]
    =0,
    \qquad j=0,\ldots,k-2.
\end{equation}
Since these are $k-1$ homogeneous linear
constraints on $k$ coefficients, a nonzero
solution always exists.
We normalize the resulting function so that
$\mathbb E_x[|h(x)|^2]=1$.
For $k=1$, no constraints are imposed.

By construction, the first $k-1$ Legendre
coefficients of $h$ vanish.
Therefore, \Cref{eq:local-legendre-energy-expansion}
implies
\begin{equation}
\begin{aligned}
    \mathbb E_x[h(x)\cdot \mathcal{L}_R[h](x)]
    &=\sum_{j=k-1}^{\infty}
        j(j+1)\left|\mathbb E_x[h(x)\widehat P_j(x)]\right|^2\\
    &\ge (k-1)k
        \sum_{j=k-1}^{\infty}
        \left|\mathbb E_x[h(x)\widehat P_j(x)]\right|^2\\
    &=(k-1)k.
\end{aligned}
\end{equation}

On the other hand, since $h\in \operatorname{span}\{\bpsi_1,\ldots,\bpsi_k\}$ and the
orthonormal trigonometric features are orthonormal eigenfunctions
of $\mathcal L_{\mathsf{G}}$, we have
\begin{equation}
    \mathbb E_x[h(x)\cdot \mathcal{L}_{\mathsf{G}}[h](x)]
    =\sum_{\ell=1}^k\mu^{(\ell)}|\zeta_\ell|^2
    \le\mu^{(k)}.
\end{equation}
Combining this inequality with
\Cref{eq:local-form-comparison}
and the Legendre energy bound yields
\begin{equation}
    \mu^{(k)}
    \ge\mathbb E_x[h(x)\cdot \mathcal{L}_{\mathsf{G}}[h] (x)]
    \ge\frac4{\pi^2}\mathbb E_x[h(x)\cdot \mathcal{L}_{R}[h](x)]
    \ge\frac4{\pi^2}(k-1)k,
\end{equation}
which completes the proof.
\end{proof}

\subsection{Differential bound for observable dynamics functions --
proof of \Cref{lem:upper-repeated-differential-bound}}
\label{app:upper-repeated-differential-bound}

To prove \Cref{lem:upper-repeated-differential-bound}, we first prove the following lemma.

\begin{lemma}[Generating-function bound for differential operators]
    \label{lem:upper-generating-function-bound}
    Suppose $Lr\ge1$ and $0<R\mathrm T/r\le1$.
    For a fixed coordinate $j\in[d]$ and a smooth
    function $h$, define
    \begin{equation}
        \mathcal G_j[h](s)
        =\sum_{\nu=0}^{\infty}
        \frac{s^\nu}{\nu!}
        \left(\frac R2\right)^\nu
        \sup_{\bx\in[-R/2,R/2]^d}
        |\partial_j^\nu h(\bx)|.
        \label{eq:upper-derivative-generating-function}
    \end{equation}
    Let $\preceq$ denote coefficientwise domination
    of formal power series, meaning that each coefficient
    on the left is bounded above by the corresponding
    coefficient on the right.

    If $\mathcal G_j[h](s)\preceq M e^{\omega s}$
    for some $M,\omega\ge0$, then, for every integer $z\ge1$,
    \begin{equation}
        \mathcal G_j[\mathcal L_{\mathsf{G},j}^z h](s)
        \preceq{}
        M e^{(\omega+z)s}
        \times\prod_{t=0}^{z-1}
        \left[
            2(\omega+t)^2+2(\omega+t)
            +4(LR\mathrm T)^2
        \right].
        \label{eq:upper-generating-function-iteration}
    \end{equation}
\end{lemma}

\begin{proof}[Proof of \Cref{lem:upper-generating-function-bound}]

By Leibniz's rule, the generating functions satisfy the product rule and differential rule as
\begin{equation}
    \mathcal G_j[h_1h_2](s)
    \preceq\mathcal G_j[h_1](s)\mathcal G_j[h_2](s),
    \qquad
    \mathcal G_j[\partial_j^m h](s)
    =\left(\frac2R\right)^m
    \partial_s^m\mathcal G_j[h](s).
\end{equation}
The differential operator acting on the $j$-th coordinate can be written as
$\mathcal L_{\mathsf{G},j}=-p(\bx_j)\partial_j^2
-p'(\bx_j)\partial_j+q(\bx_j)$, where
\begin{equation}
    p(\bx_j)=
    \frac{\cos(2\bx_j\mathrm T/r)-\cos(R\mathrm T/r)}
         {2(\mathrm T/r)^2},
    \qquad
    q(\bx_j)=2Lr(Lr+1)(1-\cos(2\bx_j\mathrm T/r)).
\end{equation}
Under $0<R\mathrm T/r\le1$, their derivatives satisfy
\begin{equation}
\begin{aligned}
    \left(\frac R2\right)^\nu
    \sup_{\bx_j\in[-R/2,R/2]}|p^{(\nu)}(\bx_j)|
    &\le2\left(\frac R2\right)^2,\\
    \left(\frac R2\right)^\nu
    \sup_{\bx_j\in[-R/2,R/2]}|q^{(\nu)}(\bx_j)|
    &\le4(LR\mathrm T)^2,
\end{aligned}
\label{eq:upper-x-operator-coefficients}
\end{equation}
for every integer $\nu\ge0$.
These bounds follow from
$1-\cos s\le s^2/2$, $|\sin s|\le|s|$,
$Lr(Lr+1)\le2(Lr)^2$, and $R\mathrm T/r\le1$.
Substituting \Cref{eq:upper-x-operator-coefficients} into the definition
of the generating function, it is easy to control their coefficients by
\begin{equation}
\begin{aligned}
    \mathcal G_j[p](s)
    &\preceq2\left(\frac R2\right)^2e^s,\\
    \mathcal G_j[p'](s)
    &\preceq2\left(\frac R2\right)e^s,\\
    \mathcal G_j[q](s)
    &\preceq4(LR\mathrm T)^2e^s.
\end{aligned}
\end{equation}
Combining these relations yields
\begin{equation}
\begin{aligned}
    \mathcal G_j[\mathcal L_{\mathsf{G},j} h](s)
    &\preceq
    \mathcal G_j[p](s)\mathcal G_j[\partial_j^2h](s)
    +\mathcal G_j[p'](s)\mathcal G_j[\partial_jh](s)
    +\mathcal G_j[q](s)\mathcal G_j[h](s)\\
    &\preceq
    2e^s\partial_s^2\mathcal G_j[h](s)
    +2e^s\partial_s\mathcal G_j[h](s)
    +4(LR\mathrm T)^2e^s\mathcal G_j[h](s)\\
    &=e^s
    \left(
        2\partial_s^2+2\partial_s
        +4(LR\mathrm T)^2
    \right)\mathcal G_j[h](s).
\end{aligned}
\label{eq:upper-generating-operator-bound}
\end{equation}

Since the operator on the right preserves
coefficientwise domination, the assumption
$\mathcal G_j[h](s)\preceq M e^{\omega s}$
implies
\begin{equation}
    \mathcal G_j[\mathcal L_{\mathsf{G},j} h](s)
    \preceq M e^s
    \left(
        2\partial_s^2+2\partial_s
        +4(LR\mathrm T)^2
    \right)e^{\omega s} =M\left[
        2\omega^2+2\omega+4(LR\mathrm T)^2
    \right]e^{(\omega+1)s}.
\end{equation}
Repeated application of this bound, with
$\omega$ increasing by one at each step,
gives \Cref{eq:upper-generating-function-iteration}.
\end{proof}

We are now ready to prove \Cref{lem:upper-repeated-differential-bound}.

\begin{proof}[Proof of \Cref{lem:upper-repeated-differential-bound}]
    Fix a coordinate $j\in[d]$. Since the observable dynamics function $f_{\mathsf{H}} (\bx)$ is globally bounded by $B$ with trigonometric degree at most $Lr$ in $\bx_j$,
    employing Bernstein's inequality for any $z\ge 0$ gives
    \begin{equation}
        \left(\frac R2\right)^z
        \sup_{\bx\in[-R/2,R/2]^d}
        |\partial_j^z f_{\mathsf{H}} (\bx)|
        \le B(LR\mathrm T)^z,
    \end{equation}
    Consequently, its generating function satisfies
    $\mathcal G_j[f_{\mathsf{H}} ](s)\preceq B e^{LR\mathrm T s}$.
    Applying \Cref{lem:upper-generating-function-bound} with $M=B$ and $\omega=LR\mathrm T$, we obtain
    \begin{equation}
        \mathcal G_j[\mathcal L_{\mathsf{G},j}^z f_{\mathsf{H}} ](s)
        \preceq
        B e^{(LR\mathrm T+z)s}
        \prod_{t=0}^{z-1}
        \left[
            2(LR\mathrm T+t)^2
            +2(LR\mathrm T+t)
            +4(LR\mathrm T)^2
        \right].
    \end{equation}
    Evaluating at $s=0$ and bounding each factor by $8(LR\mathrm T+z)^2$ yields
    \begin{equation}
    \begin{aligned}
        \sup_{\bx\in[-R/2,R/2]^d}
        |\mathcal L_{\mathsf{G},j}^z [f_{\mathsf{H}}](\bx)|
        &=\mathcal G_j[\mathcal L_{\mathsf{G},j}^z f_{\mathsf{H}} ](0)\\
        &\le B\prod_{t=0}^{z-1}
        \left[
            2(LR\mathrm T+t)^2
            +2(LR\mathrm T+t)
            +4(LR\mathrm T)^2
        \right]\\
        &\le B[8(LR\mathrm T+z)^2]^z.
    \end{aligned}
    \end{equation}
    Taking the squared expectation under $\mathbb D$
    therefore gives
    \begin{equation}
        \mathbb E_{\bx\sim\mathbb D}
        \left|\mathcal L_{\mathsf{G},j}^z [f_{\mathsf{H}}](\bx)\right|^2
        \le B^2[8(LR\mathrm T+z)^2]^{2z},
        \label{eq:upper-sharp-operator-moment-x}
    \end{equation}
    which completes the proof.
\end{proof}

\section{Provably efficient dynamical surrogate for first-order Trotter circuits}
\label{app:gram-spectrum-upper-bound}
In this section, we construct the dynamical surrogate for the observable dynamics generated by first-order Trotter circuits and establish theoretical guarantees on its learning efficiency. We begin by specifying the class of observable dynamics functions considered in our analysis. For a fixed initial state $\rho_0$, a bounded observable $O$ with $\|O\|_{\infty}\le B$, let $\mathcal F $ denote the class of observable dynamics functions generated by first-order \DQS tasks
\begin{equation}
    \mathcal{F} 
    =
    \left\{
    f_{\mathsf H} (\bx,r)=\Tr\left[ U_{\mathsf H} (\bx,r)\rho_0 (U_{\mathsf H} (\bx,r))^{\dagger} O \right]
    ~\middle|~
    \mathsf H\in\mathcal H_{d,L},~
    r\in\mathbb N_+
    \right\},
    \label{eq:upper-response-class}
\end{equation}
where $\mathsf{H}(\bx)$ is a parameterized Hamiltonian in $\mathcal H_{d,L}$, $U_{\mathsf H} (\bx,r)$ refers to the first-order Trotterized quantum circuit for implementing the Hamiltonian simulation $e^{-\imath \mathsf{H}(\bx) \mathrm{T}}$ over a fixed evolution time $\mathrm{T}$, $r$ is the Trotter step count.
Throughout this section, we consider a fixed target DQS task and suppress the dependence on $\rho_0$, $O$, and $r$, writing $f_{\mathsf H} (\bm x)$ for notational simplicity.

For any target observable dynamics function $f_{\mathsf H} (\bx)\in\mathcal F $ with known Trotter step count $r$, the learner seeks to
construct an accurate dynamical surrogate $h_{\mathcal T}(\bx)$ from a finite
training dataset
$\mathcal T=\{(\bx^{(i)},y^{(i)})\}_{i=1}^{n}$,
where the inputs $\bm x^{(i)}$ are sampled independently from $\mathbb D=\operatorname{Unif}([-R/2,R/2]^d)$. Each label $y^{(i)}$ is obtained by averaging $m$ measurement outcomes of the observable $O$ and provides an unbiased estimate of the target observable dynamics, $\mathbb E[y^{(i)}\!~|~\!\bx^{(i)}]=f_{\mathsf{H}} (\bx^{(i)})$. Moreover, the observable norm bound implies $|y^{(i)}|\le B$ when the labels are formed from direct measurements of $O$.

\medskip

\noindent \textbf{Construction of the dynamical surrogate.} Recall from SI.~\ref{app:local-gram-spectral-structure} that the observable dynamics function $f_{\mathsf H} (\bx)$ admits an exact expansion in the orthonormal trigonometric feature basis
\begin{equation}
    f_{\mathsf H} (\bm x) =
    \sum_{\bm k\in[2Lr+1]^d}
    \bm{\alpha}_{\bm k}\bPsi_{\bm k}(\bm x),
\end{equation}
where each orthonormal trigonometric feature is given by $\bPsi_{\bk}(\bm x)=\prod_{j=1}^{d}\bm\psi_{\bk_j}(\bx_j)$. The univariate orthonormal trigonometric features $\bpsi_{\bm k}$ are ordered according to decreasing eigenvalues of the corresponding univariate Gram matrix.

Although this representation is exact, its dimension $(2Lr+1)^d$ can be prohibitively large. To reduce the feature dimension, we retain only the leading $K$ univariate orthonormal trigonometric features along each parameter coordinate, where $1\le K\le 2Lr+1$. This yields the truncated orthonormal trigonometric feature vector $
{\bm\Psi}(\bm x)
=
\left[
\bPsi_{\bm k}(\bm x)
\right]_{\bm k\in[K]^d}
\in\mathbb R^{K^d}$. Following the construction in the main text, we define the dynamical surrogate as
\begin{equation}\label{eq:upper-predictive-surrogate}
     h_{\mathcal T}(\bm x) = \langle \widehat{\bm{\alpha}}, {\bm\Psi}(\bm x) \rangle,
\end{equation}
where $\widehat{\bm{\alpha}}$ are estimated from the training data using a clipped empirical mean $\widehat{\bm{\alpha}}=\frac1n\sum_{i=1}^{n}
\operatorname{clip}_{\tau}
\left(
y^{(i)}
{\bm\Psi}(\bm x^{(i)})
\right)$. Here $
\operatorname{clip}_{\tau}(\bm v) =
\bm v
\min\left\{
1,\frac{\tau}{\|\bm v\|_2}
\right\}$ with $\operatorname{clip}_{\tau}(\bm 0)=\bm 0$, and $\tau=B\sqrt{\frac{nK^d}{\log(2/\delta)}}$. The clipping operation limits the contribution of individual training samples to the coefficient estimator, enabling high-probability estimation bounds.

We now establish a learning guarantee for this dynamical surrogate, showing that a suitable truncation threshold $K$ and training sample size $n$ suffice to achieve a prescribed prediction accuracy.

\begin{theorem*}[Restatement of \Cref{thm:main-gram-spectrum-learning}]
    \label{thm:gram-spectrum-upper}
    Consider any observable dynamics function $f_{\mathsf H} (\bx)\in \mathcal{F} $ and the training set $\mathcal{T}=\{(\bx^{(i)}, y^{(i)})\}_{i=1}^{n}$,
    where $\bx^{(i)}$ is sampled independently from the distribution $\mathbb{D} = \operatorname{Unif}[-R/2, R/2]^{d}$
    and $y^{(i)}$ is the unbiased estimated value from $m$ snapshots for the observable dynamics function $f_{\mathsf H} (\bx^{(i)})$.
    When the truncation threshold $K$ and the training set size $n$ satisfy
    \begin{equation}
        K=\left\lceil2\pi\left(LR{{\mathrm{T}}}+
        \left\lceil\log_4\frac{4dB^2}{\epsilon}\right\rceil
        \right)\right\rceil, \quad n = \left\lceil\frac{24B^2{K}^d}{\epsilon}\log\frac{1}{\delta}\right\rceil,
        \label{eqs:chosen-truncated-level-number-of-samples}
    \end{equation}
    with probability at least $1-\delta$, 
    the surrogate ${h}_{\mathcal T}$ defined above by
    \Cref{eq:upper-predictive-surrogate}
    satisfies 
    \begin{equation}
        \mathbb E_{\bx\sim\mathbb{D}}
        | h_{\mathcal T}(\bx)-f_{\mathsf H} (\bx)|^2\le\epsilon.
        \label{eq:upper-high-confidence-risk}
    \end{equation}
\end{theorem*}

To prove Theorem~\ref{thm:main-gram-spectrum-learning}, we exploit the orthonormality of the retained features to decompose the prediction error into approximation and estimation errors. In particular, let
${f}_{K}$ denote the orthogonal
projection of ${f}_{\mathsf H} $ onto the linear span of the retained feature vector ${{\bPsi}}$, i.e., ${f}_{K}(\bx)=\sum_{\bm k\in[K]^d}\bm{\alpha}_{\bm k}\bPsi_{\bm k}(\bm x)$. Since both $f_K$ and the learned surrogate $ h_{\mathcal T}$ belong to the retained feature space, whereas $f_{\mathsf H} -f_K$ is orthogonal to this space under $\mathbb D$, the mean-squared prediction error have the exact decomposition
\begin{equation}
    \mathbb{E}_{\bx\sim\mathbb{D}}
    \left|
         h_{\mathcal T}(\bx)-f_{\mathsf H} (\bx)
    \right|^2
    ={}
    \mathbb{E}_{\bx\sim\mathbb{D}}
    \left|
        f_{\mathsf H} (\bx)-{f}_{K}(\bx)
    \right|^2
    +
    \mathbb{E}_{\bx\sim\mathbb{D}}
    \left|
        {f}_{K}(\bx)- h_{\mathcal T}(\bx)
    \right|^2,
\label{eq:upper-error-decomposition}
\end{equation}
where the cross term vanishes by orthogonality, i.e.,
\begin{equation}
    \mathbb{E}_{\bx\sim\mathbb{D}}
    \left[
        \bigl(f_{\mathsf H} (\bx)-{f}_{K}(\bx)\bigr)
        \bigl({f}_{K}(\bx)- h_{\mathcal T}(\bx)\bigr)
    \right]
    =0.
\end{equation}
The first term in Eq.~\eqref{eq:upper-error-decomposition} represents the approximation error arising from discarding orthonormal trigonometric features outside the retained index set $[K]^d$, while the second term captures the estimation error resulting from learning the coefficients $[\bm{\alpha}_{\bm{k}}]_{\bm{k}\in [K]^d}$ of the retained features using finite training data.

The following two lemmas establish upper bounds on the approximation and estimation errors, respectively.

\begin{lemma}[Approximation error]
    \label{lem:upper-product-local-approximation}
    Following the notation in Theorem~\ref{thm:main-gram-spectrum-learning}. For $0<\epsilon\le B^2$, choose the truncation threshold $K$ as in
    Eq.~\eqref{eqs:chosen-truncated-level-number-of-samples}.
    The orthogonal projection ${f}_{K}(\bx)$ onto the retained
    feature space satisfies
    \begin{equation}
        \mathbb{E}_{\bx\sim\mathbb{D}}
        \left|
            {f}_{\mathsf H} (\bx)-{f}_{K}(\bx)
        \right|^2\le\frac{\epsilon}{4}.
    \end{equation}
\end{lemma}

\begin{lemma}[Estimation error]
    \label{lem:upper-retained-basis-estimation}
    Following the notation in Theorem~\ref{thm:main-gram-spectrum-learning}. Let ${f}_{K}$ be the
    projection onto the retained feature space and let $h_{\mathcal T}$
    be the trained dynamical surrogate defined by \Cref{eq:upper-predictive-surrogate}. Then
    \begin{equation}
        \Prb_{\mathcal T}\left(
        \mathbb E_{\bx\sim\mathbb{D}}
        | h_{\mathcal T}(\bx)-{f}_{K}(\bx)|^2
        \le\frac{3\epsilon}{4}\right)\ge1-\delta.
        \label{eq:upper-coefficient-estimation-guarantee}
    \end{equation}
\end{lemma}

We are now ready to prove \Cref{thm:main-gram-spectrum-learning}.
\begin{proof}[Proof of \Cref{thm:main-gram-spectrum-learning}]
By \Cref{lem:upper-product-local-approximation}, the approximation
error is at most $\epsilon/4$ deterministically.
By \Cref{lem:upper-retained-basis-estimation}, the estimation error
is at most $3\epsilon/4$ with probability at least $1-\delta$
over $\mathcal T$. On this event, the orthogonal decomposition
in \Cref{eq:upper-error-decomposition} gives
\begin{equation}
    \mathbb E_{\bx\sim\mathbb{D}}
        |h_{\mathcal T}(\bx)-f_{\mathsf H} (\bx)|^2
    =\mathbb E_{\bx\sim\mathbb{D}}
        |{f}_{\mathsf H} (\bx)-{f}_{K}(\bx)|^2
      +\mathbb E_{\bx\sim\mathbb{D}}
        |{f}_{K}(\bx)- h_{\mathcal T}(\bx)|^2 \le\frac\epsilon4+\frac{3\epsilon}{4}=\epsilon.
    \label{eq:upper-projection-and-estimation-risk}
\end{equation}
This completes the proof.
\end{proof}

\subsection{Approximation error bound for the dynamical surrogate ${h}_{\mathcal T}$ -- proof of \Cref{lem:upper-product-local-approximation}}

\begin{proof}[Proof of \Cref{lem:upper-product-local-approximation}]
    Write the orthonormal trigonometric feature expansion of $f_{\mathsf H} $ as $f_{\mathsf H} (\bx) = \sum_{\bk \in [2Lr+1]^{d}} \bm{\alpha}_{\bk} \bPsi_{\bk}(\bx)$,
    the orthogonal projection $f_{K}$ onto
    the retained feature space ${\bPsi}(\bx)$ satisfies
    \begin{equation}
    \begin{aligned}
        \mathbb E_{\bx\sim\mathbb D}
        |f(\bx)-f_{K}(\bx)|^2 = \sum_{\bk\notin[K]^d}\bm{\alpha}_{\bk}^2 \le  \sum_{j=1}^d
        \sum_{\bk:\bk_j>d}\bm{\alpha}_{\bk}^2.
    \end{aligned}
    \label{eq:approximate-error-upper-bound}
    \end{equation}
    If $K=2Lr+1$, the approximation error vanishes. Otherwise, fix a coordinate $j\in[d]$ and let $z\ge1$ be an integer.
    
    Recall that the spectral properties established in Lemma~\ref{lem:upper-local-gram-properties} show that the univariate orthonormal trigonometric features are eigenfunctions of the differential operator $\mathcal L_{\mathsf G}$, i.e., $\mathcal L_{\mathsf G}\bpsi_k=\mu^{(k)}\bpsi_k$ with $\mu^{(1)}<\cdots<\mu^{(2Lr+1)}$ being the eigenvalues satisfying
    \begin{equation}
        \mu^{(k)}\ge\frac4{\pi^2}(k-1)k,
    \end{equation}
    In this regard, every discarded orthonormal trigonometric feature has a differential eigenvalue at least $\mu^{(K+1)}\ge 4K(K+1)/\pi^2$.
    Meanwhile, Lemma~\ref{lem:upper-repeated-differential-bound} establishes that the repeated action of this operator on the observable dynamics function satisfies
    \begin{equation}
        \mathbb E_{\bx\sim\mathbb D}
        |(\mathcal L_{\mathsf{G}, j}^z f)(\bx)|^2
        \le B^2[8(LR\mathrm T+z)^2]^{2z},
    \end{equation}
    where $\mathcal L_{\mathsf{G},j}$ acts on the $j$-th coordinate $\bx_j$.
    Combining these two properties with the orthonormality of the tensor-product features gives
    \begin{align}
        \sum_{\bk:\bk_j>K}\bm{\alpha}_{\bk}^2~
        &~\le
        (\mu^{(K+1)})^{-2z}
        \sum_{\bk\in[2Lr+1]^d}
        (\mu^{(\bk_j)})^{2z}\bm{\alpha}_{\bk}^2
        \nonumber \\
        &~=
        (\mu^{(K+1)})^{-2z}
        \mathbb E_{\bx\sim\mathbb D}
        |(\mathcal L_{\mathsf{G}, j}^z f)(\bx)|^2
        \nonumber \\
        &~\le
        B^2\left[
        \frac{2\pi^2(LR\mathrm T+z)^2}
        {K(K+1)}
        \right]^{2z}.
    \label{eq:upper-coordinate-tail-x}
    \end{align}
    
    It remains to choose $z$ and the truncation threshold $K$ to make this bound sufficiently small. Taking $z=\lceil\log_4(4dB^2/\epsilon)\rceil$
    and $K=\lceil2\pi(LR\mathrm T+z)\rceil$, the expression inside the brackets is at most $1/2$. Summing over all coordinates therefore yields
    \begin{equation}
        \mathbb E_{\bx\sim\mathbb D}
        |f(\bx)-f_{K}(\bx)|^2
        \le dB^2 4^{-z}
        \le\frac{\epsilon}{4},
    \label{eq:upper-product-approximation-completed-x}
    \end{equation}
    which completes the proof.
\end{proof}

\subsection{Estimation error bound for the dynamical surrogate ${h}_{\mathcal T}$ -- proof of \Cref{lem:upper-retained-basis-estimation}}

\begin{proof}[Proof of \Cref{lem:upper-retained-basis-estimation}]
    The projection function $f_K(\bx)$ takes the form $f_K(\bx) = \sum_{\bk \in [K]^d}\bm{\alpha}_{\bk}\bPsi_{\bk}(\bx)$.
    By the orthonormality of the retained features, the estimation error reduces to
    \begin{equation}
        \mathbb E_{\bx\sim\mathbb D}
        | h_{\mathcal T}(\bx)-f_K(\bx)|^2
        =
        \sum_{\bk, \bk'\in [K]^d} (\hat{\bm{\alpha}}_{\bk} - \bm{\alpha}_{\bk}) \left[\mathbb E_{\bx\sim \mathbb D}(\bPsi_{\bk}^\top \bPsi_{\bk'})\right](\hat{\bm{\alpha}}_{\bk'} - \bm{\alpha}_{\bk'})
        =
        \sum_{\bk \in [K]^d} (\widehat{\bm{\alpha}}_{\bk}-\bm{\alpha}_{\bk})^2
    \end{equation}
    The coefficients can be unbiased estimated directly from the sample vectors
$y^{(i)}{\bPsi}(\bx^{(i)})$.
By the unbiasedness and boundedness of the labels,
together with the orthonormality of the retained features, we have
\begin{equation}
        \mathbb E_{\bx,y}
        [y\bPsi_{\bk}(\bx)]
        =\mathbb E_{\bx\sim\mathbb D}
        [f_{\mathsf H} (\bx)\bPsi_{\bk}(\bx)]
        =\balpha_{\bk},\quad \mbox{and} \quad 
        \mathbb E_{\bx,y}
        \|y{\bPsi}(\bx)\|_2^2
        \le B^2K^d.
\end{equation}
Although these estimators are unbiased,
there exist sample vectors that deviate substantially from their expectation, which will lead to large statistical fluctuations. To mitigate this issue, we clip the norm of each sample vector at a threshold $\tau$.
This introduces a controllable bias but suppresses extreme fluctuations, enabling high-confidence estimation with fewer training samples.

We first bound the bias introduced by clipping. Using the unbiasedness of the original estimates, we have
\begin{align}
    \left\|
    \mathbb E_{\bx,y}
    \left[
        y{\bPsi}(\bx)
        \min\left\{
            1,\frac{\tau}
            {\|y{\bPsi}(\bx)\|_2}
        \right\}
    \right]-\bm{\alpha}
    \right\|_2
    &\le
    \mathbb E_{\bx,y}
    \left[
        \|y{\bPsi}(\bx)\|_2
        \mathbf{1}_{\{
            \|y{\bPsi}(\bx)\|_2>\tau
        \}}
    \right]
    \nonumber \\
    &\le
    \frac{
        \mathbb E_{\bx,y}
        \|y{\bPsi}(\bx)\|_2^2
    }{\tau}
    \nonumber \\
    &\le\frac{B^2K^d}{\tau}.
\end{align}

We next bound the statistical fluctuations of the
clipped coefficient estimates.
The total variance of the clipped estimates,
given by the sum of the variances of their
individual coefficients, is bounded by
\begin{equation}
        \sum_{\bk\in[K]^d}
        \operatorname{Var}_{\bx,y}
        \left[
            y\bPsi_{\bk}(\bx)
            \min\left\{
                1,\frac{\tau}
                {\|y{\bPsi}(\bx)\|_2}
            \right\}
        \right]
        \le
        \mathbb E_{\bx,y}
        \|y{\bPsi}(\bx)\|_2^2
        \le B^2K^d.
\end{equation}
Moreover, since each clipped sample has norm at
most $\tau$, its deviation from its expectation
is bounded by $2\tau$.
These variance and maximum-deviation bounds
allow us to apply the vector Bernstein inequality~\cite{pinelis1994optimum}
to the $m$ independent clipped samples.
Thus, with probability at least $1-\delta$,
\begin{equation}
        \|\widehat{\bm{\alpha}}-\bm{\alpha}\|_2
        \le
        \frac{B^2K^d}{\tau}
        +\sqrt{
            \frac{2B^2K^d\log(2/\delta)}{n}
        }
        +\frac{4\tau\log(2/\delta)}{3n} \le
        4B\sqrt{
            \frac{K^d\log(2/\delta)}{n}
        },
\end{equation}
where the last inequality follows from
$\tau=B\sqrt{nK^d/\log(2/\delta)}$.
As a result, we obtain
\begin{equation}
    \mathbb E_{\bx\sim\mathbb D}
    |h_{\mathcal T}(\bx)-f_K(\bx)|^2
    =\|\widehat{\bm{\alpha}}-\bm{\alpha}\|_2^2 \le
    \frac{16B^2 K^d \log(2/\delta)}{n} \le\frac{3\epsilon}{4},
\end{equation}
where the last inequality holds for
$n\ge24B^2K^d\log(2/\delta)/\epsilon$.
This completes the proof.
\end{proof}

\section{Computational time of surrogate construction and prediction}
\label{app:computational-complexity}

In this section, we analyze the computational cost of constructing our proposed dynamical surrogate. For clarity, we analyze the computational time of the training and prediction stages separately.

\medskip
\noindent\textbf{Computational cost in the training stage.} Recall from Eq.~\eqref{eq:upper-predictive-surrogate} that the dynamical surrogate admits the explicit representation
\begin{equation}\label{eq:time_hx}
    h_{\mathcal T}(\bx)=
    \langle\widehat{\balpha},\bPsi(\bx)\rangle
    =\sum_{\bk\in[K]^d}
    \widehat{\balpha}_{\bk}\bPsi_{\bk}(\bx),
\end{equation}
where $\bPsi(\bx)$ is the $K^d$-dimensional truncated orthonormal trigonometric feature map, and $\widehat{\bm{\alpha}}$ is an explicit coefficient obtained from $\bPsi(\bx)$ and $\mathcal{T}$ using the clipped empirical mean $
\widehat{\bm\alpha}=\frac1n
\sum_{i=1}^{n}
\boldsymbol z_i
\min\{
1,\frac{\tau}{|\boldsymbol z_i|_2}
\}$,
with $\boldsymbol z_i=y^{(i)}{\boldsymbol\Psi}(\boldsymbol x^{(i)})$ and $\tau=B\sqrt{nK^d/\log(2/\delta)}$. In this regard, the training cost consists of constructing the orthonormal trigonometric feature map $\bPsi(\bx)$ and estimating the coefficient vector $\widehat{\bm \alpha}$.

We first consider the construction of the orthonormal trigonometric features. Recall that these features are derived from the eigendecomposition of the univariate Gram matrix $\mathsf G_{\bphi}=\mathbb{E}_{\bx_j\sim\operatorname{Unif}([-R/2,R/2])} [\bm{\phi}(\bx_j)\bm{\phi}(\bx_j)^{\top}]$ defined in Eq.~\eqref{eq:upper-feature-amplitude}, which has dimension $(2Lr+1)\times(2Lr+1)$. A standard dense eigendecomposition requires $\mathcal{O}((2Lr+1)^3)$ arithmetic operations. Since the Hamiltonian parameters $\{\bx_j\}_{j=1}^d$ share the same uniform input distribution and univariate feature map, the Gram matrix is identical for all $d$ coordinates, and hence the eigendecomposition needs to be performed only once.
Given the leading $K$ eigenpairs, evaluating the $K$ univariate orthonormal trigonometric features for each parameter requires $\mathcal{O}(K(2Lr+1))$ arithmetic operations using their explicit trigonometric representations. As a result, computing the univariate features across all $d$ parameters and forming their tensor products requires $\mathcal{O}(dK(2Lr+1)+K^d)$ operations for each training input $\bx^{(i)}$.

We next consider coefficient estimation of $\widehat{\bm \alpha}$, which amounts to calculating $y^{(i)}\bPsi(\bx^{(i)})$ for each training example $(\bx^{(i)},y^{(i)})$ for $i\in [n]$ and their summation, leading to a computational cost of $\mathcal{O}(n(dK(2Lr+1)+K^d))$. Combining these facts and the results of Theorem~\ref{thm:main-gram-spectrum-learning} with setting $K=\mathcal{O}\left(LR\mathrm T+\log \frac{dB^2}{\epsilon}\right)$ and $n=\mathcal{O}\left(\frac{B^2}{\epsilon}(LR\mathrm T+\log \frac{dB^2}{\epsilon})^{d}\right)$, the total computational cost during training yields

\begin{equation}
    \mathcal{O}\left((2Lr+1)^3+d(2Lr+1)\frac{B^2}{\epsilon}\left(LR\mathrm T+\log \frac{dB^2}{\epsilon}\right)^{d+1}+\frac{B^2}{\epsilon}\left(LR\mathrm T+\log \frac{dB^2}{\epsilon}\right)^{2d}\right).
\end{equation}

\medskip
\noindent\textbf{Computational cost in the prediction stage.}
Given a new Hamiltonian parameter setting $\bx$, the prediction time amounts to estimating $h_{\mathcal T}(\bx)$ in Eq.~\eqref{eq:time_hx}, which involves evaluating the $K^d$-dimensional feature map $\bPsi(\bx)$ and its inner product with $\bm{\alpha}$. As a result, the prediction time is given by
\begin{equation}
    \mathcal{O}\left(d(2Lr+1)\left(LR\mathrm T+\log \frac{dB^2}{\epsilon}\right) + \left(LR\mathrm T+\log \frac{dB^2}{\epsilon}\right)^d\right).
\end{equation}

\section{Information-theoretic lower bound for learning first-order Trotter circuits---Proof of \Cref{thm:sample-lower-bound} }
\label{app:gram-spectrum-lower-bound}
In this section, we establish a sample-complexity lower bound for learning observable dynamics in digital quantum simulation (\DQS) from Hamiltonian parameter inputs and finite-shot measurement outcomes, without access to the underlying Hamiltonian structure. Specifically, we consider the class of observable dynamics functions induced by the first-order Trotter circuit $U_{\mathsf{H}} (\bx,r)$ in Eq.~\eqref{eq:preliminary-first-order-circuit}, i.e.,
\begin{equation}
    \mathcal{F} 
    = \left\{f_{\mathsf{H}} (\bx,r)=\Tr\left[OU_{\mathsf{H}} (\bx,r)\rho_0 (U_{\mathsf{H}} (\bx,r))^{\dagger}\right]~\Big|~ \mathsf{H}(\bx) \in \mathcal{H}_{d,L}, r \in \mathbb{N_+} \right\},
    \label{eq:first-order-response-function}
\end{equation}
Here, $U_{\mathsf{H}} (\bx,r)$ approximates the ideal evolution $e^{-\imath \mathsf{H}(\bx) \mathrm{T}}$ over a fixed evolution time $\mathrm{T}$. The initial state $\rho_0$, the observable $O$, and the Trotter step count $r$ are assumed to be known to the classical learner, whereas the Hamiltonian structure is not provided. The following theorem establishes a lower bound on the number of training examples required to learn this function class, expressed in terms of the dimension of the Hamiltonian parameter $d$, the parameter range $R$, the number of Pauli terms controlled by each parameter $L$, and the evolution time $\mathrm{T}$.

\begin{theorem*}[Formal statement of \Cref{thm:sample-lower-bound}]
\label{thm:first-order-lower}
Following the notation in Eqs.~\eqref{eq:Hamiltonians}--\eqref{eq:prediction-risk}, and consider the target function class $\mathcal{F} $ generated by the first-order Trotterization in Eq.~\eqref{eq:first-order-response-function}. Let $\mathcal{T}=\{(\bx^{(i)}, y^{(i)})\}_{i=1}^{n}$ be the training dataset containing
$n$ training examples, where $\bx^{(i)}$ is sampled from the uniform distribution over $\mathbb{D} = \operatorname{Unif} [-R/2, R/2]^{d}$
and $y^{(i)}$ is the statistical estimation of the corresponding observable expectation value $f_{\mathsf{H}} (\bx^{(i)},r)$ from $m$ independent measurements, satisfying $\mathbb{E}[y^{(i)}]=f_{\mathsf{H}} (\bx^{(i)},r)$. Consider a bounded observable $O$ with $\|O\|_{\infty}\le B$ and let $0< \epsilon \leq B^2/(32\cdot 4^d)$. When $N\ge dL+(d+1)\log_2\kappa+1$ with $\kappa=2^{\lfloor\log_2(LR\mathrm T/\pi)\rfloor}$, if there exists a learning algorithm that, for every target $f_{\mathsf{H}} (\bx,r)\in\mathcal{F} $, uses $\mathcal{T}$ to output a classical surrogate
$h$ satisfying
$\mathsf{R}(h)=\mathbb E_{\bx\sim\mathbb D}|h(\bx)-f_{\mathsf{H}} (\bx,r)|^2\le\epsilon$
with probability at least $2/3$,
the size of the training dataset must satisfy
\begin{equation}
    n\ge \Omega\left(\frac{B^2}{m\epsilon}
       \left(\frac{LR\mathrm{T}}{8\pi}\right)^d\right),
    \label{eq:first-order-lower-bound}
\end{equation}
where the notation $\Omega$ omits the constant factor.
\end{theorem*}

To prove \Cref{thm:sample-lower-bound}, we construct a subclass $\mathcal{F}'\subset \mathcal{F} $ whose observable dynamics functions are realized by explicit digital quantum simulation circuits for a subclass of Hamiltonians $\mathcal{H}'\subset \mathcal{H}_{d,L}$. We then establish a sample-complexity lower bound for learning this subclass, which immediately yields a lower bound for the full family $\mathcal{F} $. The construction is formalized in the following lemma, whose proof is deferred to \Cref{app:lower-realization-summary}.

\begin{lemma}
    [Construction of a hard function subclass]\label{append:lem:hard_function_class}
    Following the notation in Theorem~\ref{thm:sample-lower-bound}. Let $\kappa=2^{\lfloor\log_2(LR\mathrm T/\pi)\rfloor}$, $N'=dL+(d+1)\log_2\kappa+1$. For any number of qubits $N\ge N'$, there exists a fixed $N$-qubit initial state $\rho_0=\ket{\psi_0}\bra{\psi_0}$, a Hermitian observable $O=BX_{N'}$
    and a subclass of Hamiltonians $\mathcal{H}':=\{\mathsf{H}_{\bm{s}}(\bx)\in \mathcal{H}_{d,L}\mid \bm{s}\in \{-1,1\}^{\kappa^d}\}$, where each Hamiltonian $\mathsf{H}_{\bm{s}}(\bx)$ is indexed by a $\kappa^d$-dimensional sign vector $\bm{s}\in \{-1,1\}^{\kappa^d}$ and a specific time step $r'\in \mathbb{N}_+$ such that the corresponding target function subclass yields 
    \begin{equation}\label{eq:subclass}
        \mathcal{F}'=\left\{f_{\mathsf{H}_{\bm{s}}}(\bx,r')
    =\sqrt{8\cdot4^d\epsilon}
       \sum_{\bm{l}\in\mathcal I}\bm{s}_{\bm{l}}\cdot g_{\bm{l}}(\bx)~|~\bm{s}\in\{-1,+1\}^{\kappa^d}\right\}
    \end{equation}
    where $\mathcal I=\{0,\cdots,\kappa-1\}^d$ indexes the entries
$\bm{s}_{\bm{l}}$ of $\bm{s}$, and
    $g_{\bm{l}}(\bx)=\prod_{j=1}^d\frac{1}{\kappa^2}\left|
       \sum_{\ell=0}^{\kappa-1}
       e^{\imath\ell(2L\mathrm{T} \bx_j/\kappa-2\pi \bm{l}_j/\kappa)}\right|^2$. Here, $X_{N'}$ denotes the Pauli-$X$ operator acting on the $N'$-th qubit. The Trotter step count is fixed as $r'=\kappa$. 
\end{lemma}

We next establish a sample-complexity lower bound for learning the constructed subclass $\mathcal{F}'\subset\mathcal{F}$, thereby proving Theorem~\ref{thm:sample-lower-bound}. 
Our proof follows a standard information-theoretic approach based on Fano's inequality.
The key idea is to construct a sufficiently large collection of well-separated target functions within $\mathcal{F}'$, allowing us to reduce the learning problem to a multiple-hypothesis testing problem. Below, we elaborate on this reduction and show how Fano's inequality can be used to establish the desired sample-complexity lower bound. Since the Trotter step count $r'$ is fixed throughout the construction, we write $f_{\mathsf H_{\bm{s}}}(\bm{x})$ in place of $f_{\mathsf H_{\bm{s}}}(\bm{x},r')$ for notational simplicity.
 
To construct such a well-separated subset of $\mathcal{F}'$, we employ a standard packing-based approach. Specifically, we construct a  $2\sqrt{\epsilon}$-packing $\{f_{\mathsf H_{\bm{s}^{(j)}}}\}_{j\in [M]}\subseteq\mathcal{F}'$, where $M$ denotes the packing cardinality. By construction, any two distinct functions in this packing satisfy
$\varrho(f_{\mathsf{H}_{\bm{s}^{(i)}}},f_{\mathsf{H}_{\bm{s}^{(j)}}})\ge 2\sqrt{\epsilon}$ with respect to the distance metric $\varrho$, 
\begin{equation}
\varrho(f,f')
=\left(\mathbb E_{\bx\sim\mathbb D}
|f(\bx)-f'(\bx)|^2\right)^{1/2}.
\end{equation}
This separation allows us to relate accurate prediction to the identification of the target function within the packing. To see this, suppose that the true target function is $f_{\mathsf{H}_{\bm{s}}}$ and that a learned model $h$ achieves prediction risk $\mathsf{R}(h)\le\epsilon$. For any other packing element $f_{\mathsf H_{\bm{s}'}}$, the triangle inequality yields
\begin{equation}\label{append:eq:h_b_prime_lb}
        \mathbb{E}_{\bx}  \left| h(\bx)-f_{\mathsf{H}_{\bm{s}'}}(\bx)\right|^2 \ge \left(\sqrt{\mathbb{E}_{\bx} \left| f_{\mathsf{H}_{\bm{s}'}}(\bx)-f_{\mathsf{H}_{\bm{s}}}(\bx)\right|^2} - \sqrt{\mathbb{E}_{\bx} \left| h(\bx)-f_{\mathsf{H}_{\bm{s}}}(\bx)\right|^2}\right)^2  \ge \left(2\sqrt{\epsilon}-\sqrt{\epsilon}\right)^2 \ge \epsilon.
    \end{equation}
    Thus, a learned model achieving prediction risk at most $\epsilon$ is no farther from the true target function than from any other packing element. In particular, when the inequalities are strict, the target function $f_{\mathsf{H}_{\bm{s}}}$, and hence its associated sign vector $\bm{s}$, can be uniquely identified by nearest-neighbor decoding. This observation establishes the connection between accurate prediction and hypothesis identification.

    We next formalize this connection by reducing the problem of learning $\mathcal{F}'$ to a multiple-hypothesis testing problem over the constructed  $2\sqrt{\epsilon}$-packing $\{f_{\mathsf H_{\bm{s}^{(j)}}}\}_{j\in [M]}$. The reduction proceeds as follows:
    \begin{itemize}
        \item[(1).] Alice samples a sign vector $\bm{s}^*$ uniformly at random from $ \{\bm{s}^{(j)}\}_{j\in [M]} \subseteq \{-1,1\}^{\kappa^d}$ and selects $f_{\mathsf{H}_{\bm{s}^*}}$ as the target function;
        \item[(2).] Alice implements the digital Hamiltonian simulation circuit associated with $\mathsf{H}_{\bm{s}^*}$ to generate the training dataset $\mathcal{T}=\{(\bx^{(i)}, y^{(i)})\}_{i=1}^n$ of size $n$. Here, each input $\bx^{(i)}$ is   sampled independently from $\mathbb{D}=\mathrm{Unif}([-R/2,R/2]^d)$, and $y^{(i)}$ is estimated from $m$ independent measurement shots, satisfying $\mathbb{E}( y^{(i)})=f_{\mathsf{H}_{\bm{s}^*}}(\bx^{(i)})$;
        \item[(3).] Bob uses the training dataset $\mathcal{T}$ to construct the classical surrogate by conducting empirical risk minimization, i.e.,
        \begin{equation}
            h_{\mathcal{T}} = \mathop{\arg\min}\limits_{h\in  
             \mathcal{F}'} \frac{1}{n} \sum_{i=1}^n \left( h(\bx^{(i)})-y^{(i)}\right)^2;
        \end{equation}
        \item[(4).] Bob conducts hypothesis testing over $\bm{s}\in\{\bm{s}^{(j)}\}_{j\in [M]}$ to identify the randomly chosen $\bm{s}^*$, i.e.,
        \begin{equation}
            \bar{\bm{s}} = \mathop{\arg\min}\limits_{ \bm{s}\in\{\bm{s}^{(j)}\}_{j\in [M]}} \mathbb{E}_{\bx\in [-R/2,R/2]^d} \left|h_{\mathcal{T}}(\bx)-f_{\mathsf{H}_{\bm{s}}}(\bx) \right|^2,
        \end{equation}
        and the corresponding error probability is denoted by $\mathbb{P}(\bar{\bm{s}}\ne \bm{s}^*)$.
    \end{itemize}
    By  Eq.~\eqref{append:eq:h_b_prime_lb}, Bob determines $\bar{\bm{s}}=\bm{s}^*$ whenever
    $\mathbb{E}_{\bx \sim [-R/2,R/2]^d}|h_{\mathcal{T}}(\bx)-f_{\mathsf{H}_{\bm{s}^*}}(\bx)|^2 \le \epsilon$. Hence,
    \begin{equation}
        \mathbb{P}\left(\bar{\bm{s}}\ne\bm{s}^* \right) \le 1-\mathbb{P}\left(\mathbb{E}_{\bx \sim [-R/2,R/2]^d}|h_{\mathcal{T}}(\bx)-f_{\mathsf{H}_{\bm{s}^*}}(\bx)|^2 \le \epsilon \right).
    \end{equation}

     With this reduction, we apply Fano's inequality to establish an information-theoretic lower bound on the probability of misidentifying the target hypothesis, i.e., $\mathbb{P}(\bar{\bm{s}}\ne\bm{s}^*)$.

    \begin{lemma}
        [Fano's inequality, Ref.~\cite{scarlett2019fano}]
        \label{append:lem:fano_inequality}
        Let $\bm{s}^*$ be uniformly distributed over the $M$ distinct sign vectors $\{\bm{s}^{(j)}\}_{j\in[M]}$, and let $\bar{\bm{s}}$ be an estimator of $\bm{s}^*$ constructed from the training dataset $\mathcal{T}$. Then we have
        \begin{equation}
        \mathbb{P}(\bar{\bm{s}}\ne \bm{s}^*) \ge 1 - \frac{I(\bar{\bm{s}};\bm{s}^*)+\ln(2)}{\log(M)},
        \end{equation}
        where $I(\bar{\bm{s}};\bm{s}^*)$ denotes the mutual information between the target sign vector $\bm{s}^*$ and the estimated $\bar{\bm{s}}$, and $M$ refers to the cardinality of the $2\sqrt{\epsilon}$-packing net $\{f_{\mathsf{H}_{\bm{s}^{(j)}}}\}_{j\in [M]}$.
    \end{lemma}

   By Fano's inequality, establishing a lower bound on the sample complexity reduces to obtaining a lower bound on the packing cardinality $M$ and an upper bound on the mutual information $I(\bm{s}^*;\bar{\bm{s}})$. We establish these two bounds in the following lemmas.

   \begin{lemma}
       [Lower bound of $2\sqrt{\epsilon}$-packing cardinality $M$]
       \label{append:lem:cardinality_lb}
       Let $\{f_{\mathsf{H}_{\bm{s}}}:\bm{s}\in \{-1,1\}^{\kappa^d}\}$ be the class of target functions with $f_{\mathsf{H}_{\bm{s}}}$ defined in Eq.~\eqref{eq:subclass}, and $\varrho(f_{\mathsf{H}_{\bm{s}}},f_{\mathsf{H}_{\bm{s}'}})=\sqrt{\mathbb{E}_{\bx\sim \mathbb{D}}|f_{\mathsf{H}_{\bm{s}}}(\bx)-f_{\mathsf{H}_{\bm{s}'}}(\bx)|^2}$ be the distance measure. Then there exists a $2\sqrt{\epsilon}$-packing $\{f_{\mathsf{H}_{\bm{s}^{(j)}}}\}_{j\in [M]}$ in the $\varrho$-metric such that the $2\sqrt{\epsilon}$-packing number yields
       \begin{equation}
           \log M
            \ge\left(\frac78\log7-\log4\right)
            \left(\frac{LR\mathrm T}{2\pi}\right)^d.
       \end{equation}
   \end{lemma}

    \begin{lemma}
        [Upper bound of the mutual information $I(\bar{\bm{s}};\bm{s}^*)$]
        \label{append:lem:mutual_information_up}
        Following the notations in Lemma~\ref{append:lem:fano_inequality} and Lemma~\ref{append:lem:cardinality_lb}, the mutual information between the random variables $\bar{\bm{s}}$ and $\bm{s}^*$ yields
    \begin{equation}
        I(\bar{\bm{s}};\bm{s}^*)
        \le \frac{16\cdot4^d\epsilon}{3B^2}nm.
        \label{eq:lower-estimator-information}
        \end{equation}
    \end{lemma}

   We are now ready to present the proof of Theorem~\ref{thm:sample-lower-bound}.

\begin{proof}[Proof of \Cref{thm:sample-lower-bound}]
By the reduction above, the learner's success guarantee implies
$\mathbb P(\bar{\bm{s}}\ne\bm{s}^*)\le1/3$. Applying the entropy form of Fano's inequality $
H(\bm{s}^*\mid\bar{\bm{s}})
\leq
\mathrm{h}_2[\mathbb P(\bar{\bm{s}}\ne\bm{s}^*)]+\mathbb P(\bar{\bm{s}}\ne\bm{s}^*)\ln(M-1)
$, we obtain, for $M\ge 2$,
\begin{equation}\label{eq:mi_lower_bound}
I(\bm{s}^*;\bar{\bm{s}})
=\ln M-H(\bm{s}^*\mid\bar{\bm{s}})\geq\ln M-\mathrm{h}_2(1/3)-\frac{1}{3}\ln(M-1)\geq \left(1-\frac{\mathrm{h}_2(1/3)}{\ln 2} \right)\ln M\geq c_1 \ln M,
\end{equation}
where $H(\bm{s}^*\mid\bar{\bm{s}})$ denotes the conditional Shannon entropy, $\mathrm{h}_2(p)=-p\ln p-(1-p)\ln(1-p)$ is the binary entropy function, and $c_1=1-\frac{\mathrm{h}_2(1/3)}{\ln 2}>0$ is a constant. The last inequality holds for all $M\ge2$. When $M=1$, the hypothesis testing problem becomes trivial, as there is only a single candidate hypothesis. We therefore focus on the nontrivial case $M\ge2$.
Combining Eq.~\eqref{eq:mi_lower_bound}
with the mutual information bound in
\Cref{append:lem:mutual_information_up} gives
\begin{equation}
    c_1 \ln M
    \le I(\bar{\bm{s}};\bm{s}^*)
    \le\frac{16\cdot4^d\epsilon}{3B^2} nm.
\end{equation}
Rearranging and applying the cardinality bound in
\Cref{append:lem:cardinality_lb}, we obtain
\begin{equation}
\begin{aligned}
    n
    \ge\frac{3B^2}{16\cdot4^d\epsilon m}
       \cdot c_1 \ln M \ge\frac{3B^2}{16\cdot4^d\epsilon m}
       \left[c_1\cdot \left(\frac78\log7-\log4\right)
       \left(\frac{LR\mathrm T}{2\pi}\right)^d
       \right] 
      =c \cdot \frac{B^2}{\epsilon m}
       \left(\frac{LR\mathrm T}{8\pi}\right)^d.
\end{aligned}
\end{equation}
where $c=\frac{3c_1}{16}\cdot \left(\frac78\log7-\log4\right)>0$ refers to a constant. This completes the proof.
\end{proof}

\subsection{Construction of a Hamiltonian class with hard observable dynamics---Proof of \Cref{append:lem:hard_function_class}}
\label{app:lower-realization-summary}
\begin{proof}[Proof of \Cref{append:lem:hard_function_class}]
We prove \Cref{append:lem:hard_function_class} by by first constructing an $N'$-qubit Hamiltonian subclass $\mathcal{H}'=\{\mathsf{H}_{\bm{s}}\}_{\bm{s}\in \{-1,1\}^{\kappa^d}}\subset \mathcal{H}_{d,L}$ whose first-order Trotterized observable dynamics realize the function subclass

\begin{equation}
    \mathcal{F}'=\left\{f_{\mathsf H_{\bm{s}}}(\bx)
    =\sqrt{8\cdot4^d\epsilon}
       \sum_{\bm{l}\in\mathcal I}\bm{s}_{\bm{l}} \cdot g_{\bm{l}}(\bx) ~
       \middle|~\bm{s}\in \{-1,1\}^{\kappa^d} \right\} \subset \mathcal{F} ,
\end{equation}
where
$\kappa=2^{\lfloor\log_2(LR\mathrm T/\pi)\rfloor}$, $\mathcal{I}=\{0,\cdots,\kappa-1\}^d$, and
$g_{\bm{l}}(\bx)=\prod_{j=1}^d g_{\bm{l}_j}(\bx_j) = \prod_{j=1}^{d}\frac{1}{\kappa^2}\left|\sum_{\ell=0}^{\kappa-1} e^{2\imath L\mathrm T \bx_j \ell/\kappa}e^{-2\pi\imath \bm{l}_j\ell/\kappa}\right|^2$. This construction can be directly extended to the case of arbitrary $N\geq N'$ by introducing additional idle qubits.

The construction proceeds in three steps. First, we introduce a general quantum circuit that realizes each target function as the expectation value of a scaled Pauli-$X$ observable. We then show how this circuit can be embedded into the \DQS framework through a first-order Trotter evolution generated by a Hamiltonian in $\mathcal H_{d,L}$. Finally, we verify that the resulting Trotter circuit reproduces the target functions while satisfying the required Hamiltonian and \DQS circuit constraints.

\begin{figure}[htbp]
    \includegraphics[width=\linewidth]{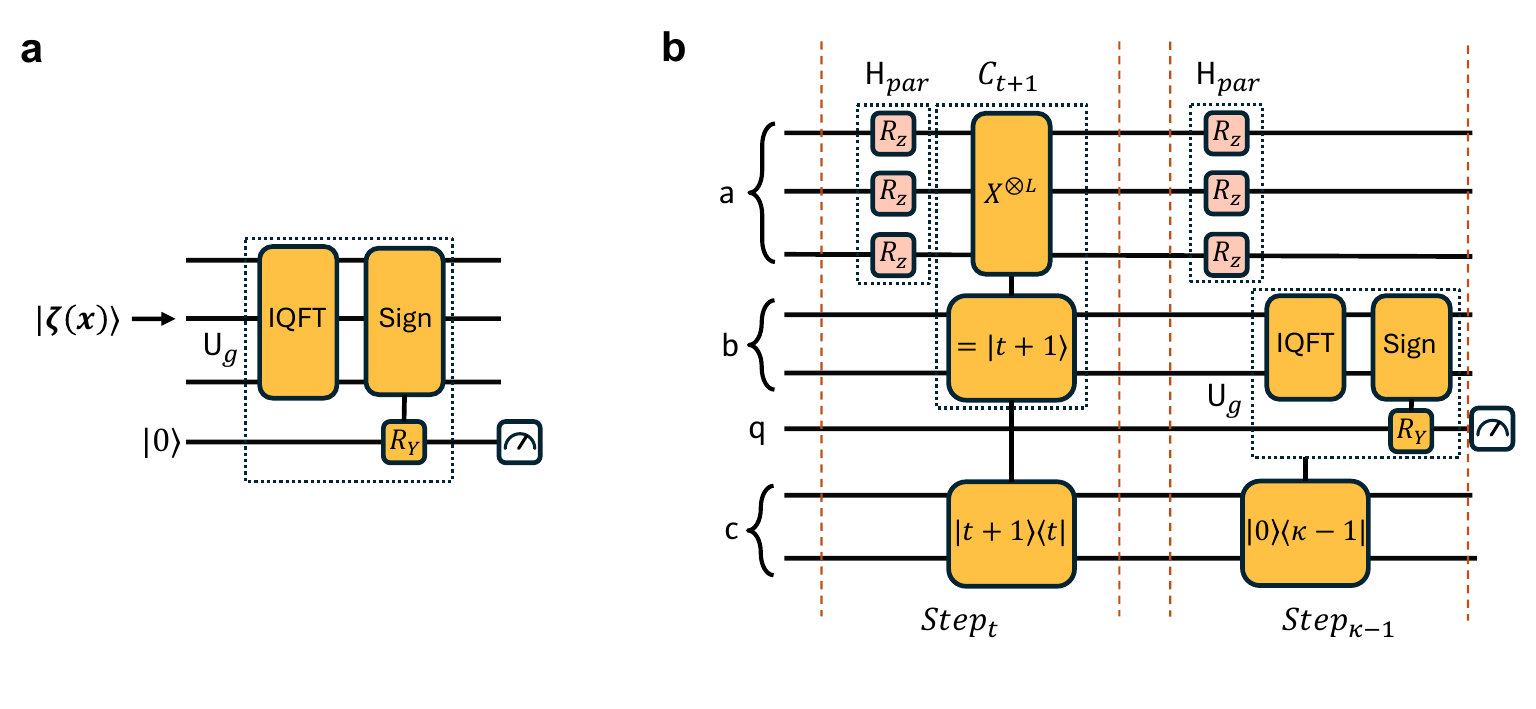}
    \caption{\textbf{Quantum circuit realization of the hard function.}
    \textbf{a}. General quantum circuit $\mathsf{U}_g$ that applies inverse quantum Fourier transforms (IQFTs) to the phase-encoded input state $|\bm{\zeta}(\bx)\rangle$, followed by label-controlled rotations encoding the sign vector $\bm{s}$ into the output qubit.
    \textbf{b}. Corresponding \DQS circuit realization, illustrating a generic Trotter step $0\le t<\kappa-1$ (left) and the final step $t=\kappa-1$ (right). Each step begins with the same parameter-dependent phase-rotation layer generated by $\mathsf H_{\mathrm{par}}(\bx)$. The subsequent clock-controlled operations perform label-dependent flips $C_{t+1}$ with clock transition $|t\rangle\to|t+1\rangle$ for $t<\kappa-1$, or the final IQFT and sign-encoding operation $\mathsf{U}_g$ with clock transition $|\kappa-1\rangle\to|0\rangle$. }
    \label{fig:lower-circuit}
\end{figure}

\smallskip

\noindent\underline{\textit{Step I: General circuit realization of the function $f_{\mathsf H_{\bm{s}}}(\bx)$.}}
We first consider a general quantum circuit $\mathsf U_{g}(\bm{s})$ acting on $d$ label registers of $\log(\kappa)$-qubit and an output register $\mathsf{q}$ of one qubit. For a given parameter input $\bm{x}$, the circuit is initialized in the state $\ket{\bm{\zeta}(\bx)}\otimes\ket{0}_{\mathsf q}$, where $\ket{\bm{\zeta}(\bx)}=\bigotimes_{j=1}^d\ket{\bm{\zeta}_j(\bx_j)}$ with $\ket{\bm{\zeta}_j(\bx_j)}=\kappa^{-1/2}\sum_{\ell=0}^{\kappa-1}e^{2\imath L\mathrm T \bx_j\ell/\kappa}|\ell\rangle$. Each label register consists of $\log_2\kappa$ qubits, with computational basis states $\{\ket{\bm{l}}\}_{\ell=0}^{\kappa-1}$. 

As illustrated in Fig.~\ref{fig:lower-circuit}\textbf{a}, the circuit $U_g(\bm{s})$ consists of inverse quantum Fourier transforms (IQFTs) followed by label-controlled rotations, with the output obtained by measuring the observable $BX_{\mathsf q}$. Specifically, we define
\begin{equation}
    \mathsf{U}_g = U_\mathrm{RY}(\bm{s}) \cdot U_{\mathrm{QFT}}= \left(\sum_{\bm{l}\in \mathcal{I}}\ket{\bm{l}}\bra{\bm{l}} \otimes \mathrm{RY}(\bm{s}_{\bm{l}}\beta) \right)\cdot \left((\mathsf{F}_{\kappa}^{-1})^{\otimes d}\otimes \mathbb{I}_{\mathsf{q}}\right),
\end{equation}
where $U_\mathrm{RY}(\bm{s})=\sum_{\bm{l}\in \mathcal{I}}\ket{\bm{l}}\bra{\bm{l}} \otimes \mathrm{RY}(\bm{s}_{\bm{l}}\beta) $ denotes the label-controlled rotation, with $\beta=\arcsin(\sqrt{8\cdot4^d\epsilon}/B)$. Here, $\ket{\bm{l}}=\bigotimes_{j=1}^d\ket{\bm{l}_j}$ denotes a computational basis state of the $d$ label registers, and the sign $s_{\bm l}\in\{-1,1\}$ determines the rotation angle associated with each label. The operator $U_{\mathrm{QFT}}$ is given by $U_{\mathrm{QFT}}=(\mathsf{F}_{\kappa}^{-1})^{\otimes d}\otimes \mathbb{I}_{\mathsf{q}}$ where $\mathsf F_\kappa^{-1}=\kappa^{-1/2}\sum_{k,\ell=0}^{\kappa-1}e^{-2\pi\imath k\ell/\kappa}\ket{k}\bra{\ell}$ denotes the $\kappa$-dimensional inverse quantum Fourier transform. 

Applying $U_{\mathrm{QFT}}$ to the input state $\ket{\bm{\zeta}(\bm{x})}$ yields the label probabilities
\begin{equation}
    \left((\mathsf F_\kappa^{-1})^{\otimes d}\otimes I\right)
    \left(|\bm{\zeta}(\bx)\rangle\otimes|0\rangle\right)=
    \frac{1}{\kappa^d}
    \sum_{\bm{l}\in\mathcal I}
    \left[
    \prod_{j=1}^d
    \sum_{\ell=0}^{\kappa-1}
    e^{-2\pi\imath\bm{l}_j\ell/\kappa}
    e^{2\imath L\mathrm T \bx_j\ell/\kappa}
    \right]
    |\bm{l}\rangle\otimes|0\rangle.
\end{equation}
The subsequent operation $U_{\mathrm{RY}}(\bm{s})$ applies a $Y$-rotation to the output qubit $\mathsf{q}$ conditioned on each label $\bm{l}$, yielding the final state
\begin{equation}
    \mathsf U_g(\bm{s})
    \left(|\bm{\zeta}(\bx)\rangle\otimes|0\rangle\right)
    =
    \frac{1}{\kappa^d}
    \sum_{\bm{l}\in\mathcal I}
    \left[
    \prod_{j=1}^d
    \sum_{\ell=0}^{\kappa-1}
    e^{-2\pi\imath\bm{l}_j\ell/\kappa}
    e^{2\imath L\mathrm T x_j\ell/\kappa}
    \right]
    |\bm{l}\rangle
    \otimes
    \left(
    \cos\frac{\beta}{2}|0\rangle
    +\bm{s}_{\bm{l}}\sin\frac{\beta}{2}|1\rangle
    \right).
\end{equation}
As a result, the observable expectation value of this resulting state is
    \begin{align}
    \langle BX_{\mathsf q}\rangle
    &=\langle\bm\zeta(\bm x),0|
    \mathsf U_{g}(\bm{s})^\dagger
    BX_{\mathsf q}
    \mathsf U_{g}(\bm{s})
    |\bm\zeta(\bm x),0\rangle\\
    &=\frac{B\sin\beta}{\kappa^{2d}}
    \sum_{\bm{l}\in\mathcal I}\bm{s}_{\bm{l}}
    \prod_{j=1}^d
    \left|
    \sum_{\ell=0}^{\kappa-1}
    e^{-2\pi\imath\bm{l}_j\ell/\kappa}
    e^{2\imath L\mathrm T x_j\ell/\kappa}
    \right|^2\\
    &=
    \sqrt{8\cdot4^d\epsilon}
    \sum_{\bm{l}\in\mathcal I}
    \bm{s}_{\bm{l}}g_{\bm{l}}(\bx)\\
    &=
    f_{\mathsf H_{\bm{s}}}(\bx).
    \end{align}
Thus, the general circuit $\mathsf U_{g}(\bm{s})$ realizes the desired target function $f_{\mathsf H_{\bm{s}}}(\bx)$. In the next step, we show how to generate the parameter-dependent input state $|\bm{\zeta}(\bx)\rangle$ through Hamiltonian evolution, thereby embedding this construction into the first-order Trotter framework.

\smallskip
\noindent\underline{\textit{Step II: \DQS circuit construction.}} We now construct a first-order Trotter circuit that reproduces the general circuit in \textit{Step I} while keeping the initial state independent of the Hamiltonian parameters $\bm x$. Specifically, we construct a fixed initial state $|\psi_0\rangle$ and a parameterized Hamiltonian $\mathsf H_{\bm s}(\bm x)$ such that the resulting DQS evolution generates the phase-encoded state $|\bm\zeta(\bm x)\rangle$ and subsequently applies the general circuit $U_g(\bm s)$, as depicted in Fig.~\ref{fig:lower-circuit}\textbf{b}.

\smallskip
\noindent \textbf{Register structure and fixed initial state.} In addition to the $d$ label registers $\{\bm{\mathsf B}_j\}_{j=1}^d$ and output qubit introduced in \textit{Step I}, we introduce $d$ phase registers $\bm{\mathsf A}_1,\cdots,\bm{\mathsf A}_d$, each containing $L$ qubits, and a $\log_2\kappa$-qubit clock register $\bm{\mathsf C}$. Then the resulting circuit acts on $N'=dL+(d+1)\log_2\kappa+1$ qubits, with the output qubit $\mathsf{q}$ occupying the $N'$-th position. We prepare the fixed initial state
\begin{align}
    |\psi_0\rangle
    =
    \bigotimes_{j=1}^{d}
    \left[
    \frac1{\sqrt\kappa}
    \sum_{\bm{l}_j=0}^{\kappa-1}
    |\bm{a}(\bm{l}_j)\rangle_{\bm{\mathsf A}_j}
    |\bm{l}\rangle_{\bm{\mathsf B}_j}
    \right] \otimes|0\rangle_{\bm{\mathsf C}}
    \otimes|0\rangle_{\mathsf q},
    \label{eq:initial_state}
\end{align}
where $|\bm{a}(\bm{l}_j)\rangle_{\mathsf A_j}
=
|0\rangle^{\otimes L} \cdot \mathbbm{1}\{\bm{l}_j=0\} +
|1\rangle^{\otimes L}\cdot \mathbbm{1}\{\bm{l}_j>0\}$ for each label $\bm{l}_j\in\{0,\cdots,\kappa-1\}$.

\smallskip

\noindent \textbf{Parameterized Hamiltonian and Trotter evolution.} We choose the number of Trotter steps to be $r'=\kappa$, with step size $\delta_t=\mathrm{T}/\kappa$, and construct a Hamiltonian of the form
\begin{equation}
    \mathsf H_{\bm s}(\bm x)=\mathsf H_{0,\bm s} + \mathsf H_{\mathrm{par}}(\bm x),
\end{equation}
where the parameter-dependent component is $\mathsf H_{\mathrm{par}}(\bm x)=\sum_{j=1}^{d}
\bx_j\sum_{k=1}^{L}Z_{\bm{\mathsf A}_j,k}$, and  $Z_{\bm{\mathsf A}_j,k}$ is the Pauli-Z operator acting on the $k$-th qubit of the $j$-th phase register. Here, $\mathsf H_{0,\bm s}$ denotes a parameter-independent Hamiltonian to be constructed below.

Given the Hamiltonian $\mathsf{H}_{\bm{s}}(\bx)$, the desired first-order Trotter step is
\begin{align}
    S_{\mathsf H_{\bm s}} (\bm x,\kappa) = V_{\bm s}D(\bm x),
\end{align}
where $D(\bx)$ refers to the parameter-dependent evolution over one Trotter step defined as
$D(\bm x) = e^{-\imath \mathsf H_{\mathrm{par}}(\bm x)\mathrm{T}/\kappa} =
\prod_{j=1}^{d}
\prod_{k=1}^{L}
\mathrm{RZ}_{\bm{\mathsf A}_j,k}
\left(\frac{2\bx_j \mathrm{T}}{\kappa}\right)$. Here $V_{\bm s}=e^{-\imath\mathsf H_{0,\bm s}\mathrm{T}/\kappa}$ is a fixed, parameter-independent unitary to be specified below. Accordingly, the complete DQS evolution takes the form
\begin{equation}\label{eq:construct_1_order_circuit}
    U_{\mathsf H_{\bm s}} 
    (\bm x,\kappa)
    =
    \left[V_{\bm s}D(\bm x)\right]^\kappa.
\end{equation}

In the following of this part, we will elaborate how the repeated Trotter circuit $\left[V_{\bm s}D(\bm x)\right]^\kappa$ acting on the initial state $\ket{\psi_0}$ in Eq.~\eqref{eq:initial_state} corresponds to the output state $U_g \ket{\bm{\zeta}(\bx)}\otimes \ket{0}_{\mathsf{q}}$ in \textit{Step I}.

\smallskip
\noindent \textbf{Generation of the phase-encoded state $|\bm\zeta(\bm x)\rangle$.} Recall that the phase-encoded state introduced in \textit{Step I}. is $\ket{\bm{\zeta}(\bx)}=\bigotimes_{j=1}^d\ket{\bm{\zeta}_j(\bx_j)}$, where   $\ket{\bm{\zeta}_j(\bx_j)}=\kappa^{-1/2}\sum_{\bm{l}_j=0}^{\kappa-1}e^{2\imath L\mathrm T \bx_j\bm{l}_j/\kappa}|\bm{l}_j\rangle$. To generate the required label-dependent phases through Hamiltonian evolution, we exploit the opposite phases accumulated by the two phase-register states $|0\rangle^{\otimes L}$ and $|1\rangle^{\otimes L}$. Specifically, these states are eigenstates of $\sum_{k=1}^{L}Z_{\bm{\mathsf A}_j,k}$ with eigenvalues $+L$ and $-L$, respectively. 
As a result, the parameter-dependent evolution over one Trotter step, $
D_j(\bx_j)
=
e^{-\imath\bx_j(\mathrm{T}/\kappa)\sum_{k=1}^{L}Z_{\bm{\mathsf A}_j,k}}$, acts on these states as
\begin{equation}
    D_j(\bx_j)|0^L\rangle = e^{-\imath L\mathrm{T}\bx_j/\kappa}|0^L\rangle,~\mbox{and}~D_j(\bx_j)|1^L\rangle = e^{\imath L\mathrm{T}\bx_j/\kappa}|1^L\rangle.
\end{equation}

By controlling the number of Trotter steps that each phase register $\bm{\mathsf A}_j$ spends in these two eigenstates, we can generate the desired phase $e^{2\imath L\mathrm{T}\bx_j\bm{l}_j/\kappa}$ for each label $\bm{l}_j$. Specifically, for a branch labeled by $\bm{l}_j>0$, the phase register $\bm{\mathsf A}_j$ starts in $|1^L\rangle$ and is flipped to $|0^L\rangle$ immediately after the $\bm{l}_j$-th parameter-dependent evolution. For $\bm{l}_j=0$, the register remains in $|0^L\rangle$ throughout all $\kappa$ Trotter steps. These label-controlled flips are implemented by
\begin{equation}
    C_{\ell}=\prod_{j=1}^d\left[
    |\ell\rangle\langle \ell|_{\bm{\mathsf B}_j}
    \otimes X_{\bm{\mathsf A}_j}^{\otimes L}
    +(\mathbb I-|\ell\rangle\langle \ell|)_{\bm{\mathsf B}_j}
    \otimes\mathbb I_{\bm{\mathsf A}_j}
    \right],
    \label{eq:lower-controlled-flips}
\end{equation}
for $\ell=1,\cdots,\kappa-1$, where identity operators on the remaining registers are implicit.

For a branch labeled by $\bm{l}_j$, the first $\bm{l}_j$ parameter-dependent evolutions therefore contribute the phase $e^{+\imath L\mathrm{T}\bx_j\bm{l}_j/\kappa}$, while the remaining $\kappa-\bm{l}_j$ evolutions contribute $e^{-\imath L\mathrm{T}\bx_j(\kappa-\bm{l}_j)/\kappa}$. The accumulated phase is therefore
\begin{align}
e^{+\imath L\mathrm{T}\bx_j\bm{l}_j/\kappa}
e^{-\imath L\mathrm{T}\bx_j(\kappa-\bm{l}_j)/\kappa}=
e^{-\imath L\mathrm{T}\bx_j}
e^{2\imath L\mathrm{T}\bx_j\bm{l}_j/\kappa}.
\end{align}
The first factor is independent of the label $\bm{l}_j$, while the second reproduces the relative phase required for $|\bm{\zeta}_j(\bx_j)\rangle$.

To describe the resulting state explicitly, let $|\psi_0^{\mathsf{AB}}\rangle$ denote the phase- and label-register component of the fixed initial state $\ket{\psi_0}$ in Eq.~\eqref{eq:initial_state}. Applying $\kappa$ parameter-dependent evolutions $D(\bm{x})$, interleaved with the $\kappa-1$ controlled flips $C_1,\ldots,C_{\kappa-1}$, yields
\begin{align}
|\psi_{\mathrm{phase}}(\bm{x})\rangle
&=
D(\bm{x})C_{\kappa-1}D(\bm{x})
\cdots C_1D(\bm{x})
|\psi_0^{\mathsf{AB}}\rangle\\
&=
e^{-\imath L\mathrm{T}\sum_{j=1}^{d}x_j}
\bigotimes_{j=1}^{d}
\left[
|0^L\rangle_{\mathsf A_j}
\otimes
\frac{1}{\sqrt{\kappa}}
\sum_{\ell_j=0}^{\kappa-1}
e^{2\imath L\mathrm{T}\bx_j\ell_j/\kappa}
|\ell_j\rangle_{\mathsf B_j}
\right]\\
&=
e^{-\imath L\mathrm{T} \sum_{j=1}^{d}\bx_j}
\left(
\bigotimes_{j=1}^{d}|0^L\rangle_{\mathsf A_j}
\right)
\otimes
|\bm{\zeta}(\bm{x})\rangle_{\mathsf B},
\end{align}
where $D(\bm{x})=\bigotimes_{j=1}^{d}D_j(\bx_j)$. Thus, the phase-encoded state required in \textit{Step I} is generated within the label registers through Hamiltonian evolution, starting from a parameter-independent initial state. Meanwhile, all auxiliary phase registers return to their all-zero states and become disentangled from the label registers, allowing the subsequent application of the general circuit $\mathsf U_g(\bm{s})$.

\smallskip

\noindent \textbf{Clock-controlled implementation of the fixed Trotter step.} The phase-generation procedure described above requires the sequence of controlled operations $C_1,\ldots,C_{\kappa-1}$, followed by the general circuit $U_g(\bm s)$ introduced in \textit{Step I}. Since the first-order Trotter formula requires the same parameter-independent evolution at every step, we introduce the clock register $\bm{\mathsf C}$ to encode this sequence into a single fixed unitary. Specifically, we define
\begin{align}
V_{\bm s}=\sum_{t=0}^{\kappa-2}
|t+1\rangle\langle t|_{\mathsf C}
\otimes C_{t+1}+
|0\rangle\langle\kappa-1|_{\mathsf C}
\otimes U_g(\bm s),
\end{align}
where $C_t$ and $\mathsf U_g(\bm s)$ act as the identity on registers outside their specified supports.
For $0\leq t<\kappa-1$, this unitary $V_{\bm{s}}$ applies $C_{t+1}$ and advances the clock from $|t\rangle$ to $|t+1\rangle$. At the final step, it applies $U_g(\bm s)$ and resets the clock to $|0\rangle$. Thus, the clock register determines which operation is executed at each Trotter step, while $V_{\bm s}$ remains unchanged throughout the evolution. Moreover, $V_{\bm s}$ is unitary because the clock transitions permute distinct computational basis states and all conditional operations are unitary.

Since $V_{\bm s}$ is unitary, there exists a Hermitian Hamiltonian $\mathsf H_{0,\bm s}$ satisfying
$e^{-\imath \mathsf H_{0,\bm s}\mathrm{T}/\kappa}
=
V_{\bm s}$. Specifically, given the spectral decomposition
$V_{\bm s}
=
\sum_a e^{-\imath \varphi_a}
|v_a\rangle\langle v_a|$ with real eigenphases $\varphi_a$, we may choose
\begin{equation}
    \mathsf H_{0,\bm s}
    =
    \frac{\kappa}{\mathrm T}
    \sum_a\varphi_a|v_a\rangle\langle v_a|,
\end{equation}
which is Hermitian and independent of $\bm x$.
Consequently, the constructed circuit $U_{\mathsf H_{\bm s}} (\bm x,\kappa)$ in Eq.~\eqref{eq:construct_1_order_circuit} takes the form
\begin{align}
 U_{\mathsf H_{\bm s}} 
(\bm x,\kappa)= \left[V_{\bm s}D(\bm x)\right]^\kappa=\left[
e^{-\imath\mathsf H_{0,\bm s}\mathrm{T}/\kappa}
e^{-\imath \mathsf H_{\mathrm{par}}(\bm x)\mathrm{T}/\kappa}
\right]^\kappa.
\end{align}

This establishes that the constructed circuit is a first-order Trotter evolution generated by the parameterized Hamiltonian $\mathsf H_{\bm s}(\bm x)=\mathsf H_{0,\bm s}+\mathsf H_{\mathrm{par}}(\bm x)$, with a fixed step count $r'=\kappa$.

\smallskip
\noindent\underline{\textit{Step III: Verification of the construction.}}
We finally verify that the constructed first-order Trotter circuit $U_{\mathsf H_{\bm s}} 
(\bm x,\kappa)$ and initial state $\ket{\psi_0}$ in \textit{Step II} reproduces the target function $f_{\mathsf H_{\bm s}}(\bm x)$ introduced in \textit{Step I}.

Starting from the fixed initial state $|\psi_0\rangle$ in Eq. $\eqref{eq:initial_state}$, the repeated parameter-dependent evolutions and clock-controlled operations generate the phase-encoded state $|\bm\zeta(\bm x)\rangle$, as established in \textit{Step II}. Specifically, immediately before the final application of $V_{\bm s}$, the joint state is
\begin{align}
    D(\bm x)[V_{\bm s}D(\bm x)]^{\kappa-1}
    |\psi_0\rangle =
    e^{-\imath L\mathrm{T}\sum_{j=1}^d \bx_j}
    \left(\bigotimes_{j=1}^d|0^L\rangle_{\bm{\mathsf A}_j}\right)
    \otimes|\bm\zeta(\bm x)\rangle_{\bm{\mathsf B}}
    \otimes|\kappa-1\rangle_{\bm{\mathsf C}}
    \otimes|0\rangle_{\mathsf q}.
\end{align}
The final application of $V_{\bm s}$ performs the general circuit $\mathsf U_g(\bm s)$ and resets the clock to $|0\rangle$. Consequently, the complete DQS evolution yields
\begin{align}
    U_{\mathsf H_{\bm s}} 
    (\bm x,\kappa)|\psi_0\rangle = e^{-\imath L \mathrm{T}\sum_j\bx_j}
    \left(\bigotimes_{j=1}^d|0^L\rangle_{\bm{\mathsf A}_j}\right)
    \otimes
    \left[
    \mathsf U_g(\bm s)
    \bigl(
    |\bm\zeta(\bm x)\rangle_{\bm{\mathsf B}}
    \otimes|0\rangle_{\mathsf q}
    \bigr)
    \right]
    \otimes|0\rangle_{\bm{\mathsf C}}.
\end{align}
Thus, the constructed DQS circuit reproduces the output of the general circuit in \textit{Step I}, up to a global phase and auxiliary registers in fixed states. Measuring $O=BX_{\mathsf q}$ therefore gives
\begin{align}
\langle\psi_0|
U_{\mathsf H_{\bm s}}^{(1)\dagger}
BX_{\mathsf q}
U_{\mathsf H_{\bm s}} 
|\psi_0\rangle =
\sqrt{8\cdot4^d\epsilon}
\sum_{\bm{l}\in\mathcal I}
s_{\bm{l}}g_{\bm{l}}(\bm x)
=f_{\mathsf H_{\bm s}}(\bm x).
\end{align}
Finally, the constructed Hamiltonian belongs to $\mathcal H_{d,L}$, as each parameter controls exactly $L$ Pauli terms and $\mathsf H_{0,\bm s}$ is independent of $\bm x$. Moreover, all sign vectors share the same initial state, observable, and Trotter step count $r'=\kappa$. Hence, $\mathcal F'\subseteq\mathcal F $. This completes the proof.
\end{proof}

\subsection{Lower bound on the \texorpdfstring{$2\sqrt{\epsilon}$-packing cardinality $M$}{2 sqrt-epsilon packing cardinality M}---proof of \Cref{append:lem:cardinality_lb}}
\label{app:lower-hard-family-definition-properties}


The proof of \Cref{append:lem:cardinality_lb} utilizes the following lemma, whose proof is deferred to \Cref{app:lower-response-separation-proof}

\begin{lemma}[Hamming-distance-based separation of target functions]
\label{lem:lower-separated-responses}
For any sign vectors $\bm{s},\bm{s}'\in\{-1,+1\}^{\kappa^d}$, the target
functions defined in \Cref{eq:subclass} satisfy
\begin{equation}
    \varrho \left(f_{\mathsf H_{\bm{s}}},f_{\mathsf H_{\bm{s}'}}\right)^2
    \ge\frac{32\epsilon}{\kappa^d} \cdot \mathrm {d}_{\mathrm H}(\bm{s},\bm{s}').
\label{eq:lower-response-separation}
\end{equation}
Here, $\mathrm{d}_{\mathrm H}(\bm{s},\bm{s}')$ denotes the number of coordinates at which
$\bm{s}$ and $\bm{s}'$ differ.
\end{lemma}

\begin{proof}[Proof of \Cref{append:lem:cardinality_lb}]

By employing \Cref{lem:lower-separated-responses}, the distance between two distinct functions $\varrho \left(f_{\mathsf H_{\bm{s}}},f_{\mathsf H_{\bm{s}'}}\right)$ can be bounded by the Hamming distance between their corresponding sign vectors $\mathrm {d}_{\mathrm H}(\bm{s},\bm{s}')$. Thus, constructing a large $2\sqrt{\epsilon}$-packing of $\mathcal{F}'=\{f_{\mathsf H_{\bm{s}}}\}_{\bm{s}\in\{-1,+1\}^{\kappa^d}}$ reduces to finding a subset of sign vectors with pairwise Hamming distance greater than $\kappa^d/8$ such that $\varrho \left(f_{\mathsf H_{\bm{s}}},f_{\mathsf H_{\bm{s}'}}\right)^2
    \ge 32\epsilon/\kappa^d \cdot \kappa^d/8=4\epsilon$.

To construct such a subset, we employ a standard greedy packing procedure over $\{-1,1\}^{\kappa^d}$. Starting with the full set of sign vectors, we select an arbitrary vector $\bm{s}^{(1)}$ and remove it together with all remaining elements whose Hamming distance from $\bm{s}^{(1)}$ is at most $\kappa^d/8$. We repeat this procedure until no elements remain, and denote the selected subset by $\{\bm{s}^{(j)}\}_{j\in[M]}$. By construction, any two distinct elements in $\{\bm{s}^{(j)}\}_{j\in[M]}$ have Hamming distance greater than $\kappa^d/8$, so their corresponding target functions $\{f_{\mathsf{H}_{\bm{s}^{(j)}}}\}_{j\in[M]}$ form a valid $2\sqrt{\epsilon}$-packing of $\mathcal F'$.

We next lower-bound the packing cardinality $M$. At each iteration, we note that the greedy procedure removes at most
$\sum_{j=0}^{\kappa^d/8}\binom{\kappa^d}{j}$ elements from the set $\{-1,+1\}^{\kappa^d}$, and all $2^{\kappa^d}$ elements have been removed when the procedure terminates. Consequently, we have
\begin{equation}
    M\ge
    \frac{2^{\kappa^d}}{\sum_{j=0}^{\kappa^d/8}\binom{\kappa^d}{j}}.
\end{equation}
To bound the denominator, let $t=1/7$ and use
$t^j\ge t^{\kappa^d/8}$ for $j\le \kappa^d/8$, the binomial theorem then gives
\begin{equation}
\begin{aligned}
    \sum_{j=0}^{\kappa^d/8}\binom{\kappa^d}{j}
    \le t^{-\kappa^d/8}\sum_{j=0}^{\kappa^d/8}\binom{\kappa^d}{j}t^j
      \le t^{-\kappa^d/8}(1+t)^{\kappa^d}=\exp\left[\kappa^d\left(\log8-\frac78\log7\right)\right].
\end{aligned}
\end{equation}
By the definition of $\kappa=2^{\lfloor\log_2(LR\mathrm T/\pi)\rfloor}$, we have $\kappa>LR\mathrm T/(2\pi)$. Since $\frac78\log7-\log4>0$, it follows that 
\begin{equation}
    \log M
    \ge \kappa^d\left(\frac78\log7-\log4\right)
    \ge\left(\frac78\log7-\log4\right)
       \left(\frac{LR\mathrm T}{2\pi}\right)^d.
\label{eq:lower-sign-subset-cardinality}
\end{equation}
This completes the proof.
\end{proof}

\subsection{\texorpdfstring{Upper bound on the mutual information---proof of \Cref{append:lem:mutual_information_up}}{Upper bound on the mutual information}}
\label{app:lower-information-proof}
The proof of \Cref{append:lem:mutual_information_up} employs the following lemma.

\begin{lemma}[Deviation of measurement probabilities from uniformity]
    \label{prop:lower-hard-boundedness}
    Following the notation in Lemma~\ref{append:lem:hard_function_class} and Lemma~\ref{append:lem:mutual_information_up}. Let $\bm{s}^*$ be the target sign vectors and $y^{(i,j)}\in \{-B,B\}$ be the $j$-th measurement outcome of $f_{\mathsf{H}_{\bm{s}^*}}(\bx^{(i)})$.
    For any $\bm{s}^*\in\{-1,+1\}^{\kappa^d}$ and input $\bx^{(i)}\in[-R/2,R/2]^d$, the probabilities of the two measurement
    outcomes satisfy
    \begin{equation}
        \left|\Prb\left[y^{(i,j)}=\pm B\mid\bm{s}^*\right]
        -\frac12\right|
        =\frac{|f_{\mathsf H_{\bm{s}}}(\bx^{(i)})|}{2B}
        \le\frac{\sqrt{8\cdot4^d\epsilon}}{2B} \le \frac{1}{2}.
    \label{eq:lower-response-boundedness}
    \end{equation}
\end{lemma}
    
\begin{proof}[Proof of Lemma~\ref{prop:lower-hard-boundedness}]
    We first show the first equality in Eq.~\eqref{eq:lower-response-boundedness}. In particular, since the observable $O=BX_{\mathsf q}$ has eigenvalues $\pm B$, the probabilities of the two measurement outcomes are therefore given by
    \begin{equation}
        \Prb\left[y^{(i,j)}=\pm B\mid\bm{s}^*\right]
        =\frac12\left(1 \pm \frac{f_{\mathsf H_{\bm{s}}}(\bx)}{B}\right).
        \label{eq:proof_y_bound_f}
    \end{equation}
    It remains to bound the magnitude of the target function $f_{\mathsf H_{\bm{s}^*}}$.
    Recall from Eq.~\eqref{eq:subclass} that $f_{\mathsf H_{\bm{s}^*}}(\bx)=\sqrt{8\cdot4^d\epsilon}\sum_{\bm{l}\in \mathcal{I}} \bm{s}_{\bm{l}}^* g_{\bm{l}}(\bx)$ where $\mathcal{I}=\{0,\cdots,\kappa-1\}$ and  $g_{\bm{l}}(\bx)=\prod_{j=1}^d g_{\bm{l}_j}(\bx_j)$. By definition, each  $g_{\bm{l}_j}(\bx_j)$ is nonnegative. Moreover, expanding its squared magnitude and summing over $\bm{l}_j$, we obtain
    \begin{align}
        \sum_{\bm{l}_j=0}^{\kappa-1}g_{\bm{l}_j}(\bx_j)
        =\frac{1}{\kappa^2}\sum_{\ell,\ell'=0}^{\kappa-1}
           e^{2\imath L\mathrm T \bx_j(\ell-\ell')/\kappa}
           \sum_{l=0}^{\kappa-1}e^{-2\pi \imath \bm{l}_j(\ell-\ell')/\kappa}
        =\frac{1}{\kappa^2}\sum_{\ell=0}^{\kappa-1}\kappa=1,
        \label{eq:sum_g_j_x}
    \end{align}
    where the second equality follows from the discrete Fourier orthogonality relation $\sum_{\bm{l}_j=0}^{\kappa-1}e^{-2\pi\imath \bm{l}_j(\ell-\ell')/\kappa} =\kappa\delta_{\ell,\ell'}$. Using the product structure of $g_{\bm\ell}(\bm{x})$, we have
    \begin{align}
        \sum_{\bm{l}\in \mathcal{I}}g_{\bm{l}}(\bx)=\sum_{\bm{l}\in \mathcal{I}} \left(\prod_{j=1}^d g_{\bm{l}_j}(\bx_j) \right) = \prod_{j=1}^d \left( \sum_{\bm{l}_j=0}^{\kappa-1} g_{\bm{l}_j}(\bx_j) \right) =1
    \end{align}
    where the second equality follows from the factorization of the summation over the Cartesian product $\mathcal{I}=\{0,\cdots,\kappa-1\}^d$, the final equality follows from Eq.~\eqref{eq:sum_g_j_x}. Then, combining this normalization and $|\bm{s}_{\bm{l}}^*|=1$, we have
    \begin{equation}    
        |f_{\mathsf H_{\bm{s}^*}}(\bx)|
        \le\sqrt{8\cdot4^d\epsilon}
           \sum_{\bm{l}\in\mathcal I}|\bm{s}_{\bm{l}}|\cdot g_{\bm{l}}(\bx)
        =\sqrt{8\cdot4^d\epsilon}\le B,
        \label{eq:bound_f_s}
    \end{equation}
    where the last inequality follows from the assumption $\epsilon\leq B^2/(32\cdot4^d)$, which in particular ensures that the amplitude of the target function does not exceed the observable bound $B$.
    Finally, in conjunction with Eq.~\eqref{eq:proof_y_bound_f} and Eq.~\eqref{eq:bound_f_s},
    we can be immediately obtained Eq.~\eqref{eq:lower-response-boundedness}.
\end{proof}

We are now ready to give the proof of Lemma~\Cref{append:lem:mutual_information_up}.

\begin{proof}[Proof of \Cref{append:lem:mutual_information_up}]
The estimator $\bar{\bm{s}}$ obtains information about the target $\bm{s}^*$ only through the training data $\mathcal T$. We therefore begin with the measurement record from which these data
are formed. Since the measurement is performed on a single qubit using a scaled Pauli operator, we can write $y^{(i,j)}\in\{-B,+B\}$ for the outcome of the $j$-th measurement at input $\bx^{(i)}$. The full record and the labels in $\mathcal T$ are
\begin{equation}
    \mathcal Z
    =\{(\bx^{(i)},y^{(i,1)},\cdots,y^{(i,m)})\}_{i=1}^n,
    \quad \mbox{with~~}
    y^{(i)}=\frac{1}{m}\sum_{j=1}^m y^{(i,j)}.
\label{eq:lower-full-transcript}
\end{equation}
Since $\mathcal T$ is obtained by averaging the outcomes and
$\bar{\bm{s}}$ is constructed from $\mathcal T$,
the data-processing inequality gives
\begin{equation}
    I(\bm{s}^*;\bar{\bm{s}})
    \le I(\bm{s}^*;\mathcal T)
    \le I(\bm{s}^*;\mathcal Z).
\label{eq:lower-information-data-processing}
\end{equation}
It is therefore sufficient to bound the information about
$\bm{s}^*$ contained in $\mathcal Z$.

The information in $\mathcal Z$ comes from measurement outcomes
at inputs sampled independently of the target.
Since these outcomes are obtained from independent preparations of
the same target circuit, their individual information contributions
provide an upper bound on the total.
This reduces the analysis to the information supplied by a single
measurement at its corresponding input.
Writing $\mathcal X_n=(\bx^{(1)},\cdots,\bx^{(n)})$ for the inputs
and $\mathcal Y_{n,m}=(y^{(i,j)})_{i,j}$ for the outcomes, we obtain
\begin{equation}
\begin{aligned}
    I(\bm{s}^*;\mathcal Z)
    &=I(\bm{s}^*;\mathcal Y_{n,m}\mid\mathcal X_n)\\
    &=H(\mathcal Y_{n,m}\mid\mathcal X_n)
      -H(\mathcal Y_{n,m}\mid\bm{s}^*,\mathcal X_n)\\
    &\le\sum_{i=1}^n\sum_{j=1}^m
      \left[H(y^{(i,j)}\mid\mathcal X_n)
      -H(y^{(i,j)}\mid\bm{s}^*,\mathcal X_n)\right]\\
    &=\sum_{i=1}^n\sum_{j=1}^m
      I(\bm{s}^*;y^{(i,j)}\mid\bx^{(i)}).
\end{aligned}
\label{eq:lower-transcript-information}
\end{equation}
Here, $H$ denotes entropy with natural logarithms.
The first equality uses the independence of $\mathcal X_n$ and $\bm{s}^*$, and the second is the entropy representation of conditional mutual information.
For the inequality, subadditivity bounds $H(\mathcal Y_{n,m}\mid\mathcal X_n)$ by the sum of the individual conditional entropies. In contrast, $H(\mathcal Y_{n,m}\mid\bm{s}^*,\mathcal X_n)$ equals that sum because the outcomes are independent given the
target and all inputs. The final equality omits the other inputs from the conditioning, as they are independent of $(\bm{s}^*,\bx^{(i)},y^{(i,j)})$.

The remaining task is to bound the information supplied by a single measurement at a given input.
The mutual information is the reduction in outcome entropy when the target sign vector is known, i.e.,
\begin{equation}
    I(\bm{s}^*;y^{(i,j)}\mid\bx^{(i)})
    =H(y^{(i,j)}\mid\bx^{(i)})-H(y^{(i,j)}\mid\bm{s}^*,\bx^{(i)}).
\label{eq:lower-single-shot-entropy-difference}
\end{equation}
An upper bound therefore follows by bounding these two entropies separately.
The first is at most $\log2$, since $y^{(i,j)}$ has only two
possible outcomes.
To bound the second, we examine their probabilities for each target.
Conditional on $\bm{s}^*$, the outcome has mean
$f_{\mathsf H_{\bm{s}^*}}(\bx)$, so
\begin{equation}
    \Prb(y^{(i,j)}=\pm B\mid\bm{s}^*,\bx^{(i)})
    =\frac{1\pm f_{\mathsf H_{\bm{s}^*}}(\bx^{(i)})/B}{2}.    
\end{equation}

Let $\mathrm{h}_{\mathrm b}(p)=-p\log p-(1-p)\log(1-p)$ denote binary entropy, with $0\log0=0$. By the definition of conditional entropy, we average over the possible values of $\bm{s}^*$. Since the target $\bm{s}^*$ is uniform over the $M$ candidate sign vectors $\{\bm{s}^{(q)}\}_{q=1}^M$ and independent of the input, we have
\begin{equation}
    H(y^{(i,j)}\mid\bm{s}^*,\bx^{(i)})
    =\frac1M\sum_{q=1}^M
       \mathrm{h}_{\mathrm b} \left(
       \frac{1+f_{\mathsf H_{\bm{s}^{(q)}}}(\bx^{(i)})/B}{2}\right).
\label{eq:lower-target-conditional-entropy}
\end{equation}
To lower-bound this conditional entropy, we examine the possible
values of the target functions in its summands.
These values keep the measurement probabilities close to $1/2$,
so each binary entropy remains close to the uniform-distribution
value $\log2$.

By \Cref{prop:lower-hard-boundedness}, the measurement probabilities appearing
in \Cref{eq:lower-target-conditional-entropy} satisfy
\[
\frac{1-u_\epsilon}{2} \leq \Prb(y^{(i,j)}=+B\mid\bm{s}^*,\bm{x}^{(i)}) \leq
\frac{1+u_\epsilon}{2},
\]
where $ u_\epsilon=\frac{\sqrt{8\cdot4^d\epsilon}}{B}\leq\frac12.$ Since $\mathrm{h}_{\mathrm b}(p)$ is symmetric about $p=1/2$ and decreases as $p$ moves away from $1/2$, each term in the conditional entropy is bounded below by $\mathrm{h}_{\mathrm b}((1+u_\epsilon)/2)$. As a result, we have
\begin{equation}
    H(y^{(i,j)}\mid\bm{s}^*,\bx^{(i)})
    \ge \mathrm{h}_{\mathrm b}((1+u_\epsilon)/2).    
\end{equation}

Substituting this lower bound and the upper bound $\log2$ for the first entropy into \Cref{eq:lower-single-shot-entropy-difference} yields
\begin{equation}
    I(\bm{s}^*;y^{(i,j)}\mid\bx^{(i)})
    \le\log2-\mathrm{h}_{\mathrm b}((1+u_\epsilon)/2).
\label{eq:lower-one-shot-information}
\end{equation}

To obtain an explicit upper bound, define $\psi(u)=\log2-\mathrm{h}_{\mathrm b}((1+u)/2)$.
Since $\psi(0)=\psi'(0)=0$ and $
\psi''(u)=\frac{1}{1-u^2}\leq\frac43$ with $0\leq u\leq\frac12$,
integrating twice gives
\begin{equation}
    \psi(u)=\log2-\mathrm{h}_{\mathrm b}((1+u)/2)
    =\int_0^u\frac{u-t}{1-t^2}\mathrm{d}t
    \le\frac{4}{3}\int_0^u(u-t) \mathrm{d}t
    =\frac{2}{3}u^2.
\label{eq:lower-binary-entropy-bound}
\end{equation}
Combining \Cref{eq:lower-one-shot-information,eq:lower-binary-entropy-bound}
thus bounds the information supplied by one measurement at any input, i.e.,
\begin{equation}
    I(\bm{s}^*;y^{(i,j)}\mid\bx^{(i)})
    \le\psi(u_{\epsilon})\le\frac{2}{3}u_\epsilon^2
    =\frac{16\cdot4^d\epsilon}{3B^2}.
\label{eq:lower-shot-information}
\end{equation}
Since this bound holds uniformly over all inputs $\bm{x}$, it also holds after averaging over $\bm{x}^{(i)}\sim\mathbb D$. Combining the single-shot bound with the conditional mutual information inequality in Eq.~\eqref{eq:lower-transcript-information} and the data-processing inequality in Eq.~\eqref{eq:lower-information-data-processing}, we finally obtain
\begin{equation}
    I(\bar{\bm{s}};\bm{s}^*)
    \le I(\bm{s}^*;\mathcal Z) \le\sum_{i=1}^n\sum_{j=1}^m
       I(\bm{s}^*;y^{(i,j)}\mid\bx^{(i)}) \le\frac{16\cdot4^d\epsilon}{3B^2} nm.
\end{equation}
This completes the proof.
\end{proof}

\subsection{Hamming-distance-based separation of target functions---proof of \Cref{lem:lower-separated-responses}}
\label{app:lower-response-separation-proof}
{

To prove \Cref{lem:lower-separated-responses}, we first prove the following lemma.

\begin{lemma}
    \label{lem: spectrum-property-full-range-overlap-mat}
    Following the notation in Lemma~\ref{append:lem:hard_function_class}. For $j,j'\in\{0,\cdots,\kappa-1\}$, define the $\kappa\times \kappa$ overlap matrix $A$ by 
    \begin{equation}\label{eq:matrix_A}
        A_{j,j'}=\mathbb{E}_{x\sim\operatorname{Unif}([-R/2,R/2])}[g_j(x)g_{j'}(x)],   
    \end{equation}
    where $g_j(x)=\frac{1}{\kappa^2}\left|
       \sum_{\ell=0}^{\kappa-1}
       e^{\imath\ell(2L\mathrm T x/\kappa-2\pi j/\kappa)}
    \right|^2$ denotes the function defined in Eq.~\eqref{eq:subclass}. Then the smallest eigenvalue of $A$ satisfies
    \begin{equation}
        \lambda_{\min}(A) \geq \frac{1}{4\kappa}.
    \end{equation}
\end{lemma}

\begin{proof}[Proof of \Cref{lem: spectrum-property-full-range-overlap-mat}]
Let $\bm g(x)=[g_0(x),\cdots,g_{\kappa-1}(x)]^\top$. The matrix $A$ can be written as
$A=\frac{1}{R}
\int_{-R/2}^{R/2}
\bm g(x)\bm g(x)^\top\mathrm{d}x
$. To bound its smallest eigenvalue, we introduce an auxiliary overlap matrix $\widetilde{A}$ defined over one complete period of $g_j(x)$. Specifically, let $\alpha=\pi\kappa/(2L\mathrm{T})$ and define
\begin{equation}
    \widetilde{A}_{j,j'}
    =
    \frac{1}{2\alpha}
    \int_{-\alpha}^{\alpha}
    g_j(x)g_{j'}(x)\mathrm{d}x.
\end{equation}
By the definition of $\kappa=2^{\lfloor\log_2(LR\mathrm{T}/\pi)\rfloor}$,we have $\frac{LR\mathrm{T}}{2\pi}<\kappa\leq\frac{LR\mathrm{T}}{\pi}$,
which implies $\frac12<\frac{2\alpha}{R}\leq1$. Hence, the interval $[-\alpha,\alpha]$ is contained in $[-R/2,R/2]$. Since $\bm{g}(x)\bm{g}(x)^\top$ is positive semidefinite for every $x$, restricting the integration to $[-\alpha,\alpha]$ gives
\begin{align}
    A \succeq
    \frac{1}{R}
    \int_{-\alpha}^{\alpha}
    \bm{g}(x)\bm{g}(x)^\top\mathrm{d}x=
    \frac{2\alpha}{R}\widetilde{A},
\end{align}
where $\succeq$ denotes the positive semidefinite ordering. As a result, we obtain 
\begin{equation}
    \lambda_{\min}(A) \geq \frac{2\alpha}{R} \lambda_{\min}(\widetilde{A}).
    \label{eq:lambda_min_A_tildeA}
\end{equation}
It therefore suffices to establish a lower bound on the smallest eigenvalue $\lambda_{\min}(\widetilde{A})$, which we derive below.
    
Using $2L\mathrm T/\kappa=\pi/\alpha$, we expand the squared term in $g_{j}(x)$ and group terms according to the index difference $\eta=\ell-\ell'$, obtaining
\begin{equation}
\begin{aligned}
    g_{j}(x) =\frac1{\kappa^2}\sum_{\ell,\ell'=0}^{\kappa-1}
       e^{\pi {\imath}(\ell-\ell')x/\alpha}
       e^{-2\pi {\imath} j(\ell-\ell')/\kappa}=\sum_{\eta=-(\kappa-1)}^{\kappa-1}
       c_\eta e^{\pi {\imath}\eta x/\alpha}
       e^{-2\pi {\imath} j\eta/\kappa},
\end{aligned}
\label{eq:lower-profile-Fourier}
\end{equation}
where the coefficient $c_\eta=\frac{\kappa-|\eta|}{\kappa^2}$ follows form the fact that, among all the $\kappa^2$ pairs of $\ell,\ell'\in \{0,\cdots, \kappa-1\}$,  exactly $\kappa-|\eta|$ pairs $(\ell,\ell')$ satisfying $\ell-\ell'=\eta$ .

Substituting this expansion into the definition of $\widetilde{A}_{j,j'}$ and using the fact that $g_{j}(x)$ is real-valued, we have
\begin{align}
\widetilde{A}_{j,j'}
&=\sum_{\eta,\eta'=-(\kappa-1)}^{\kappa-1}
c_\eta c_{\eta'}
e^{-2\pi {\imath}j\eta/\kappa}e^{2\pi {\imath}j'\eta'/\kappa} \cdot
\frac{1}{2\alpha}\int_{-\alpha}^{\alpha}
e^{\pi {\imath}(\eta-\eta')x/\alpha} \mathrm{d}x\\
&=\sum_{\eta=-(\kappa-1)}^{\kappa-1}
c_\eta^2e^{-2\pi {\imath}(j-j')\eta/\kappa},
\end{align}
where the first equality follows by expressing $g_{j'}(x)$ in its complex-conjugate form, the second equality employs the orthogonality of of complex exponentials over one complete period, namely, $\frac{1}{2\alpha}\int_{-\alpha}^{\alpha}
e^{\pi {\imath}(\eta-\eta')x/\alpha}=\delta_{\eta,\eta'}$.

Since $\widetilde{A}_{j,j'}$ depends only on $j-j'$ modulo $\kappa$, the matrix $\widetilde{A}$ is a circulant matrix where each row of the matrix $A$ is a cyclic shift of the preceding row. Following the standard diagonalization of circulant matrices \cite{gray2006toeplitz}, its eigenvectors form an orthonormal discrete Fourier basis $\{\bm{v}^{(q)}\}_{q=0}^{\kappa-1}$, whose $j$-th entry is given by $\bm{v}^{(q)}_j=\kappa^{-1/2}e^{-2\pi {\imath}qj/\kappa}$.
Applying $\widetilde{A}$ to the $q$-eigenvector yields
\begin{equation}    
\begin{aligned}
    \big[\widetilde{A}\bm{v}^{(q)}\big]_j
    =\frac1{\sqrt{\kappa}}
      \sum_{\eta=-(\kappa-1)}^{\kappa-1}
      c_\eta^2e^{-2\pi {\imath}j\eta/\kappa}
      \sum_{l'=0}^{\kappa-1}e^{2\pi {\imath}l'(\eta-q)/\kappa} =\kappa\sum_{\substack{|\eta|\le \kappa-1}}
       c_\eta^2 \bm{v}^{(q)}_j \cdot \mathbbm{1}\{\eta\equiv q({\rm mod}~ \kappa)\}.
\end{aligned}
\end{equation}
Here, the last equality follows from the discrete Fourier orthogonality relation, i.e., $\sum_{l'=0}^{\kappa-1}e^{2\pi {\imath}l'(\eta-q)/\kappa}=\kappa\cdot \mathbbm{1}\{\eta\equiv q({\rm mod}~ \kappa)\}$. Thus $\bm{v}^{(q)}$ is an eigenvector of $\widetilde{A}$, with the the corresponding eigenvalue $\lambda_q(\widetilde{A})=\kappa\sum_{\substack{|\eta|\le \kappa-1}} c_\eta^2 \bm{v}^{(q)}_j \cdot \mathbbm{1}\{\eta\equiv q({\rm mod}~ \kappa)\}$.
To this end, for $j=0$, only $\eta=0$ contributes to the summation, whereas for $1\le j<\kappa$, the contributing indices are $\eta=q$ and $\eta=q-\kappa$. Therefore, the eigenvalues of $A$ are given by
\begin{equation}
        \lambda_j(\widetilde{A})=
    \begin{cases}
       \kappa^{-1},&j=0,\\[2pt]
       \kappa^{-3}[(\kappa-j)^2+j^2],&1\le j<\kappa.
    \end{cases}
\end{equation}
Since $(\kappa-j)^2+j^2\ge \kappa^2/2$, we obtain $\lambda_{\text{min}}(\widetilde{A})\ge \min\{\frac{1}{\kappa},\frac{1}{2\kappa}\}\ge \frac{1}{2\kappa}$. Finally, combining this bound with Eq.~\eqref{eq:lambda_min_A_tildeA}, we conclude that
\begin{align}
    \lambda_{\min}(A) \geq \frac{2\alpha}{R} \lambda_{\min}(\widetilde A)\geq \frac{2\alpha}{R}\cdot\frac1{2\kappa} \geq \frac1{4\kappa},
\end{align}
where the last inequality follows from $2\alpha/R>1/2$. This completes the proof.
\end{proof}

We are now ready to present the proof of \Cref{lem:lower-separated-responses}

\begin{proof}[Proof of \Cref{lem:lower-separated-responses}]

For any two sign vectors $\bm{s},\bm{s}'\in\{-1,1\}^{\kappa^d}$, employing the definition of $\varrho\left(f_{\mathsf H_{\bm{s}}},f_{\mathsf H_{\bm{s}'}}\right)$, we have
\begin{align}
    \varrho\left(f_{\mathsf H_{\bm{s}}},f_{\mathsf H_{\bm{s}'}}\right)^2
    &=\mathbb E_{\bx\sim\mathbb D}
      \left|f_{\mathsf H_{\bm{s}}}(\bx)-f_{\mathsf H_{\bm{s}'}}(\bx)\right|^2 \nonumber  \\
    &=8\cdot4^d\epsilon\,
      \mathbb E_{\bx\sim\mathbb D}
      \left|\sum_{\bm{l}\in\mathcal I}
      (\bm{s}_{\bm{l}}-\bm{s}'_{\bm{l}})g_{\bm{l}}(\bx)\right|^2 \nonumber  \\
    &=8\cdot4^d\epsilon\sum_{\bm{l},\bm{l}'\in\mathcal I}
      (\bm{s}_{\bm{l}}-\bm{s}'_{\bm{l}})(\bm{s}_{\bm{l}'}-\bm{s}'_{\bm{l}'})
      \mathbb E_{\bx\sim\mathbb D}[g_{\bm{l}}(\bx)g_{\bm{l}'}(\bx)] \nonumber \\
    &=8\cdot4^d\epsilon\,(\bm{s}-\bm{s}')^T\mathcal{A}(\bm{s}-\bm{s}'),
    \label{eq:lower-separation-quadratic-form}
\end{align}
where the second equality follows the definition of $f_{\mathsf H_{\bm{s}}}(\bx)$ in Eq.~\eqref{eq:subclass}, $\mathcal{A}$ refers to the real symmetric overlap matrix with entries
$\mathcal{A}_{\bm{l},\bm{l}'}=\mathbb E_{\bx\sim\mathbb D}
[g_{\bm{l}}(\bx)g_{\bm{l}'}(\bx)]$. Applying the Rayleigh quotient bound \textcolor{red}{[ref]} to Eq.~\eqref{eq:lower-separation-quadratic-form}, we obtain
    \begin{align}
        \varrho^2\left(f_{\mathsf H_{\bm{s}}},
        f_{\mathsf H_{\bm{s}'}}\right) \geq
        8\cdot4^d\epsilon
        \lambda_{\min}(\mathcal A)
        \|\bm{s}-\bm{s}'\|_2^2 =
        32\cdot4^d\epsilon
        \lambda_{\min}(\mathcal{A})
        \mathrm{d}_{\mathrm H}(\bm{s},\bm{s}'),
        \label{eq:distance_eigenvalue}
    \end{align}
    where the last equality follows from $\|\bm{s}-\bm{s}'\|_2^2=4\mathrm{d}_{\mathrm H}(\bm{s},\bm{s}')$ for sign vectors $\bm{s},\bm{s}'\in\{-1,1\}^{\kappa^d}$. In this regard, establishing the desired lower bound on the separation between target functions reduces to bounding the smallest eigenvalue of $\mathcal{A}$. We achieve this by relating $\mathcal{A}$ to the overlap matrix $A$ with $A_{a,b}=\mathbb E_{x\sim\operatorname{Unif}([-R/2,R/2])}[g_a(x)g_b(x)]$ defined in Eq.~\eqref{eq:matrix_A}, as derived below.
    
    Recall that the function $g_{\bm{l}}(\bx)$ in Eq.~\eqref{eq:subclass} admits the tensor-product decomposition $g_{\bm{l}}(\bx)=\prod_{j=1}^d g_{\bm{l}_j}(\bx)$ with $g_{\bm{l}_j}(\bx)=\frac{1}{\kappa^2}\left|\sum_{\ell=0}^{\kappa-1}e^{\imath\ell(2L\mathrm{T} \bx_j/\kappa-2\pi \bm{l}_j/\kappa)}\right|^2$. Since the input distribution $\mathbb D=\operatorname{Unif}([-R/2,R/2]^d)$ factorizes into $d$ independent uniform distributions, the entries of $\mathcal A$ can be expressed as
    \begin{align}
        \mathcal A_{\bm{\ell},\bm{\ell'}}
        &=
        \mathbb E_{\bx\sim\mathbb D}
        \left[
        \prod_{j=1}^d
        g_{\bm{\ell}_j}(\bx_j)g_{\bm{\ell}'_j}(\bx_j)
        \right]\nonumber \\
        &=
        \prod_{j=1}^d
        \mathbb E_{\bx_j\sim\operatorname{Unif}([-R/2,R/2])}
        [g_{\bm{\ell}_j}(\bx_j)g_{\bm{\ell}'_j}(\bx_j)]\nonumber  \\
        &=
        \prod_{j=1}^d A_{\bm{\ell}_j,\bm{\ell}'_j}.
    \end{align}
    By the definition of the Kronecker product, the above factorization implies $\mathcal{A}=A^{\otimes d}$ where the multi-indices $\bm{\ell}$ and $\bm{\ell}'$ are ordered consistently with the tensor-product basis. Since $A$ is a real symmetric positive semidefinite matrix, the eigenvalues of $\mathcal{A}$ are given by all possible products of the eigenvalues of $A$. As a result, we have
    \begin{equation}\label{eq:eigen_tensor}
        \lambda_{\min}(\mathcal A) = [\lambda_{\min}(A)]^d.
    \end{equation} 

   In conjunction with Eq~\eqref{eq:distance_eigenvalue} and Eq.~\eqref{eq:eigen_tensor}, we have
   \begin{align}
       \varrho^2\left(f_{\mathsf H_{\bm{s}}},
    f_{\mathsf H_{\bm{s}'}}\right)& \geq
    32\cdot4^d\epsilon
    \lambda_{\min}(\mathcal{A})
    \mathrm{d}_{\mathrm H}(\bm{s},\bm{s}')=  32\cdot4^d\epsilon
    [\lambda_{\min}(\mathcal{A})]^d
    \mathrm{d}_{\mathrm H}(\bm{s},\bm{s}')
    \nonumber\\
    & \ge 32\cdot4^d\epsilon
    \left(\frac{1}{4\kappa}\right)^d
    \mathrm{d}_{\mathrm H}(\bm{s},\bm{s}')=\frac{32\epsilon}{\kappa^d}\mathrm{d}_{\mathrm H}(\bm{s},\bm{s}'),
   \end{align}
   where the last inequality follows the bound $\lambda_{\min}(A)\geq1/(4\kappa)$ established in Lemma~\ref{lem: spectrum-property-full-range-overlap-mat}. This completes the proof.
\end{proof}
}

\section{More numerical simulations}
\label{app:more-experiments}
In this section, we provide implementation details omitted from the main text and present additional numerical simulation results. Specifically, we elaborate on the surrogate-enhanced exploration of prethermal edge dynamics and the dynamical landscape of the two-dimensional anisotropic Ising model in SI.~\ref{subsec:simulation_prethermal} and SI.~\ref{subsec:2D_Ising}, respectively.

\subsection{More simulation results of enhanced exploration of prethermal edge dynamics}
\label{subsec:simulation_prethermal}
In this section, we supplement the numerical experiments on prethermal edge dynamics in SPT chains with physical background, implementation details, and additional numerical results demonstrating the efficiency and scalability of our dynamical surrogate. In \Cref{app:spt-physical-background}, we first introduce the physical mechanisms underlying prethermal edge protection and discuss the motivation for exploring the corresponding dynamical landscapes. We then describe the construction of the \DQS circuit from the SPT Hamiltonian and the numerical techniques employed to simulate its dynamics and generate the datasets in \Cref{app:spt-implementation-detail}. \Cref{subsubsec:surrogate_and_hyperpara} details the construction of our dynamical surrogate, including the practical truncation of the orthonormal trigonometric feature space, the hyperparameter settings, and the evaluation metric. The additional numerical results are then provided in \Cref{app:spt-numerical-results}, where we examine the predictive performance of the dynamical surrogate under various training sample and feature budgets and investigate its scalability with respect to system size. Finally, we show the derivation of the pertubative  protected edge operator in \Cref{app:spt-derivation}.

\subsubsection{Physical background of prethermal edge dynamics}
\label{app:spt-physical-background}

Exploring prethermal phenomena in interacting quantum many-body systems is of fundamental importance for understanding nonequilibrium quantum dynamics and developing strategies for preserving quantum information against thermalization. Of particular interest are prethermal edge dynamics in symmetry-protected topological (SPT) systems, where quantum information can be encoded in localized boundary degrees of freedom. While conventional topological protection is generally restricted to low-energy states, prethermalization provides a mechanism for stabilizing edge-encoded quantum information even in highly excited states. Recent theoretical and experimental studies have demonstrated that topological edge modes can retain their coherence over extended timescales despite the presence of bulk excitations and interactions~\cite{else2017prethermal,kemp2020symmetry,Jin2025}.

Following Ref.~\cite{Jin2025}, we consider a one-dimensional spin-$1/2$ chain with open boundary conditions governed by the Hamiltonian

\begin{equation}
    \mathsf{H}_{\mathsf{SPT}}
    =
    J_e\sum_{i=1}^{N/2-1}Z_{2i-1}X_{2i}Z_{2i+1}
    +J_o\sum_{i=1}^{N/2-1}Z_{2i}X_{2i+1}Z_{2i+2}
    +h_x\sum_{i=1}^{N}X_i
    +V_{xx}\sum_{i=1}^{N-1}X_iX_{i+1},
    \label{eq:app-spt-hamiltonian}
\end{equation}
where $N$ is the number of spins (assumed to be even), $J_e$ and $J_o$ denote the strengths of the three-body cluster interactions centered on even and odd sites, respectively, $h_x$ denotes the transverse field strength, and $V_{xx}$ denotes the nearest-neighbor interaction strength. Depending on the interplay among the Hamiltonian parameters $J_e$, $J_o$, $h_x$, and $V_{xx}$, this model exhibits distinct dynamical behaviors, ranging from rapid relaxation of edge-encoded quantum information to its long-lived preservation in the prethermal regime.

In the absence of perturbations ($h_x=V_{xx}=0$), the system hosts two localized edge qubits that are dynamically decoupled from the bulk. In particular, the left-edge logical observable $Z_1$ commutes with the unperturbed Hamiltonian, ensuring the preservation of the initially encoded logical information. Introducing nonzero $h_x$ or $V_{xx}$ generally breaks this exact decoupling, potentially leading to edge information relaxation. To probe prethermal edge dynamics, we focus on the expectation value
\begin{equation}
    \braket{Z_1(\bx,\mathrm{T})} =
    \operatorname{Tr}\left[
    \rho_0
    e^{\imath\mathsf{H}_{\mathsf{SPT}}(\bx)\mathrm{T}}
    Z_1
    e^{-\imath\mathsf{H}_{\mathsf{SPT}}(\bx)\mathrm{T}}
    \right],
    \label{eq:app-spt-edge-dynamics}
\end{equation}
where $\bx=(J_e,J_o,h_x,V_{xx})$ denotes the Hamiltonian parameter vector. For an initial state $\rho_0$ with $\operatorname{Tr}(\rho_0 Z_1)=1$, the persistence of $\braket{Z_1(\bx,\mathrm{T})}$ near $1$ over extended evolution times indicates long-lived edge protection, whereas its decay towards zero reflects the loss of the initially encoded logical information.

The dynamics of $\braket{Z_1(\bx,\mathrm{T})}$ strongly depend on the relative strengths of the four Hamiltonian parameters. In the weak-perturbation regime, where $|h_x|,|V_{xx}|\ll |J_e|,|J_o|$, two distinct physical mechanisms govern the relaxation of the left-edge mode. First, the transverse field $h_x$ induces transitions between the edge and bulk degrees of freedom, with a smaller ratio $|h_x/J_e|$ generally favoring the preservation of the initial edge polarization. Second, the interaction $V_{xx}$ enables the exchange of bulk excitations associated with the even and odd sublattices. In the homogeneous regime ($J_e=J_o$), these excitations have identical energy costs, allowing resonant exchanges that can lead to a rapid decay of $\braket{Z_1(\bx,\mathrm{T})}$. In contrast, dimerizing the cluster interactions ($J_e\neq J_o$) introduces an energy mismatch between the two types of excitations. When $|V_{xx}|\ll |J_e-J_o|$ and the coupling ratio is away from other relevant resonances, such exchanges are strongly suppressed, allowing $\braket{Z_1(\bx,\mathrm{T})}$ to remain close to its initial value over extended timescales despite the presence of mobile bulk excitations.

As a result, varying the Hamiltonian parameters can give rise to markedly different dynamical landscapes of $\braket{Z_1(\bx,\mathrm{T})}$, reflecting different degrees of prethermal edge protection. Systematically exploring these landscapes enables us to identify the parameter regimes supporting long-lived edge modes and investigate their stability against different perturbations.

\subsubsection{Implementation details of \DQS circuit and dataset construction}
\label{app:spt-implementation-detail}

\noindent \textbf{Implementation details of \DQS circuit.} To probe the prethermal edge dynamics of the one-dimensional SPT chain described in \Cref{eq:app-spt-hamiltonian}, we employ the first-order Trotterization to approximate the time-evolution operator $e^{-\imath\mathsf{H}_{\mathsf{SPT}}(\bx)\mathrm{T}}$. Specifically, following \Cref{eq:preliminary-first-order-step}, the corresponding \DQS circuit takes the form
\begin{equation}
U_{\mathsf{SPT}}(\bx,r)
=
\left[
U_e(J_e)
U_o(J_o)
U_X(h_x)
U_{XX}(V_{xx})
\right]^r,
\label{eq:app-spt-trotter-circuit}
\end{equation}
where $\bx=(J_e,J_o,h_x,V_{xx})$ and the four unitary blocks within each Trotter step are given by
\begin{align}
    U_e(J_e) &=
    \prod_{i=1}^{N/2-1}
    e^{-\imath J_e Z_{2i-1}X_{2i}Z_{2i+1}\mathrm{T}/r},\quad
    U_o(J_o)
    =
    \prod_{i=1}^{N/2-1}
    e^{-\imath J_o Z_{2i}X_{2i+1}Z_{2i+2}\mathrm{T}/r},
    \nonumber \\
    U_X(h_x)
    &=
    \prod_{i=1}^{N}
    e^{-\imath h_x X_i\mathrm{T}/r},\quad
    U_{XX}(V_{xx}) = \prod_{i=1}^{N-1}
    e^{-\imath V_{xx}X_iX_{i+1}\mathrm{T}/r}.
    \label{eq:app-spt-unitary-blocks}
\end{align}

Since the Pauli terms within each Hamiltonian component mutually commute, each unitary block admits an exact decomposition into elementary quantum gates without introducing additional Trotter errors. Notably, the resulting \DQS circuit comprises $3r(N-1)$ parameterized Pauli rotation gates, whose rotation angles are collectively determined by the four independent Hamiltonian parameters $\bx=(J_e,J_o,h_x,V_{xx})$. Throughout our numerical simulations, we fix the Trotter step size to $\Delta t=0.5$, yielding $r=\mathrm{T}/\Delta t$ Trotter steps for an evolution time $\mathrm{T}$.

\medskip

\noindent \textbf{Dataset construction.} To evaluate the predictive performance of our dynamical surrogate in exploring prethermal edge dynamics, we construct the training dataset with considering the initial state $\rho_0=(\ket{0}\bra{0})^{\otimes N}$. We independently and uniformly sample $n$ Hamiltonian parameter vectors $\{\bx^{(i)}\}_{i=1}^{n}$ from the four-dimensional parameter space

\begin{equation}
\mathcal{X}_{\mathsf{SPT}}
=
[0,0.9]^2\times[0,0.3]^2,
\end{equation}
where $J_e,J_o\in[0,0.9]$ and $h_x,V_{xx}\in[0,0.3]$. For each sampled parameter vector $\bx^{(i)}$, we simulate the corresponding \DQS circuit in \Cref{eq:app-spt-trotter-circuit} up to the evolution time $\mathrm{T}=15$ and record the expectation value of $Z_1$ after each Trotter step.
Specifically, for a given system size $N$ and evolution time $\mathrm{T}=t$ with $t\in\{1,\ldots,15\}$, the resulting dataset is denoted by
\begin{equation}
    \mathcal{T}
    =
    \left\{
    \left(\bx^{(i)},y_t^{(i)}\right)
    \right\}_{i=1}^{n},
    \label{eq:app-spt-dataset}
\end{equation}
where $y_{t}^{(i)}$ is the numerically estimated expectation value, i.e.
\begin{equation}
y_{t}^{(i)}
\approx
\operatorname{Tr}\left[
\rho_0
U_{\mathsf{SPT}}^{\dagger}
(\bx^{(i)},r_t)
Z_1
U_{\mathsf{SPT}}
(\bx^{(i)},r_t)
\right],
\qquad r_t=\frac{t}{\Delta t}.
\label{eq:app-spt-dataset-label}
\end{equation}

Here, we consider the system sizes $N\in\{20,30,40,50\}$. All numerical simulations are performed using matrix product states (MPS), with a maximum bond dimension of $512$ and a singular value decomposition (SVD) truncation cutoff of $10^{-7}$. Following this procedure, we construct $15$ datasets corresponding to varying $t\in [15]$, each containing $n=800$ training examples, for each system size $N$. These datasets are subsequently used to construct dynamical surrogates for predicting prethermal edge dynamics at different evolution times.

\subsubsection{Surrogate construction and Hyperparameter settings}
\label{subsubsec:surrogate_and_hyperpara}

\noindent\textbf{Surrogate construction.}
Recall from SI.~\ref{app:gram-spectrum-upper-bound} that constructing the dynamical surrogate $h$ amounts to estimating the coefficients $\widehat{\bm{\alpha}}$ associated with a given feature map $\bPsi(\bx)$ from the training dataset $\mathcal{T}=\{(\bx^{(i)},y^{(i)})\}_{i=1}^{n}$. The orthonormal trigonometric feature construction underlying \Cref{eq:main-predictive-surrogate} starts from the full trigonometric feature map comprising $1$, $\cos(2k\bx_j\mathrm{T}/r)$, and $\sin(2k\bx_j\mathrm{T}/r)$ for $k\in[Lr]$ in each input direction $j\in[d]$. In practice, however, we expect the contributions from frequencies near the upper limit $Lr$ to be negligible in the dynamics of the quantum system considered here. Retaining the full trigonometric feature map may therefore introduce substantial computational overhead in feature construction with little benefit to predictive accuracy. To reduce this overhead, we introduce a truncation parameter $K\leq Lr$ and construct the univariate orthonormal trigonometric features from the base trigonometric feature map
\begin{equation}
    \bphi(\bx_j)
    =
    \left[
        1,
        \left[
            \sqrt{2}\cos\left(2k\bx_j\frac{\mathrm{T}}{r}\right),
            \sqrt{2}\sin\left(2k\bx_j\frac{\mathrm{T}}{r}\right)
        \right]_{k\in[K]}
    \right]^\top.
    \label{app:eq-truncated-set}
\end{equation}
We then construct the multidimensional orthonormal trigonometric features and retain the $D$ features with the largest associated product eigenvalues to form the feature map $\bPsi(\bx)$.

To mitigate overfitting and promote sparsity in the estimated coefficients, we employ Lasso regression in our numerical simulations. Specifically, we parameterize the dynamical surrogate as $h(\bx)=\hat{b}+\braket{\bPsi(\bx),\widehat{\bm{\alpha}}}$, where $\hat{b}$ is an additional intercept accounting for the constant offset of the target function. The model coefficients are obtained by solving the following regularized least-squares problem
\begin{equation}
    (\hat{b},\widehat{\bm{\alpha}})
    =\argmin_{b,\bm{\alpha}}
    \left\{
    \frac{1}{2n}\sum_{i=1}^{n}
    \left[y^{(i)}-b-\bm{\alpha}^\top
    \bPsi(\bx^{(i)})\right]^2
    +\gamma \|\bm{\alpha}\|_1
    \right\},
    \label{eq:numerical-gram-lasso}
\end{equation}
where $\gamma$ is the regularization parameter.

\medskip
\noindent\textbf{Hyperparameter settings.}
For the following experiments, we fix the truncation parameter at $K=20$ for each $\bx_j$ and consider feature budgets $D\in\{10,50,100,200,400,600,800\}$.
For each prediction task under a given budget, the Lasso regularization parameter $\gamma$ is independently selected via five-fold cross-validation on the training set, from the candidate set
\begin{equation}
    \gamma\in\{
    0,10^{-6},3\times10^{-6},
    10^{-5},3\times10^{-5},
    10^{-4},3\times10^{-4},
    10^{-3},3\times10^{-3},
    10^{-2},3\times10^{-2},
    10^{-1},3\times10^{-1},
    1,3,10\}.
\end{equation}
We select the value minimizing the mean cross-validation squared error after clipping predictions to $[-1,1]$.

\medskip
\noindent\textbf{Evaluation metric.}
To evaluate the predictive accuracy of the surrogate, we compute the coefficient of determination ($R^2$) on a validation set $\mathcal{T}_{\mathrm{val}}=\{(\bx^{(i)},y^{(i)})\}_{i=1}^{n_{\mathrm{val}}}$, defined as
\begin{equation}
    R^2
    =1-\frac{\sum_{i=1}^{n_{\mathrm{val}}}
    (\widehat{y}^{(i)}-y^{(i)})^2}
    {\sum_{i=1}^{n_{\mathrm{val}}}
    (y^{(i)}-\overline{y})^2},
    \label{eq:numerical-evaluation-metrics}
\end{equation}
where $\widehat{y}^{(i)}$ denotes the surrogate prediction at $\bx^{(i)}$ and $\overline{y}=n_{\mathrm{val}}^{-1}\sum_{i=1}^{n_{\mathrm{val}}}y^{(i)}$ is the mean reference value. For nonconstant validation targets, $R^2=1$ indicates perfect prediction, $R^2=0$ indicates performance equivalent to predicting the mean reference value, and $R^2<0$ indicates worse performance than this constant predictor.

\subsubsection{Numerical simulation results}
\label{app:spt-numerical-results}
The numerical experiments in the main text demonstrate that our dynamical surrogate can accurately reconstruct the dynamical landscapes of prethermal edge dynamics in the SPT model. Here, we further investigate how its predictive accuracy varies with the system size and the number of training examples under different feature budgets. We also examine the dependence of the number of training examples required to achieve a prescribed predictive accuracy on the evolution time $\mathrm{T}$. To assess the practical applicability of our surrogate to quantum simulation experiments, we further investigate its predictive performance when the training labels are estimated from a finite number of measurement shots. Throughout these experiments, we quantify the predictive accuracy using the coefficient of determination ($R^2$) defined in \Cref{eq:numerical-evaluation-metrics}.
\begin{figure*}[htbp]
    \centering
    \includegraphics[width=\textwidth]{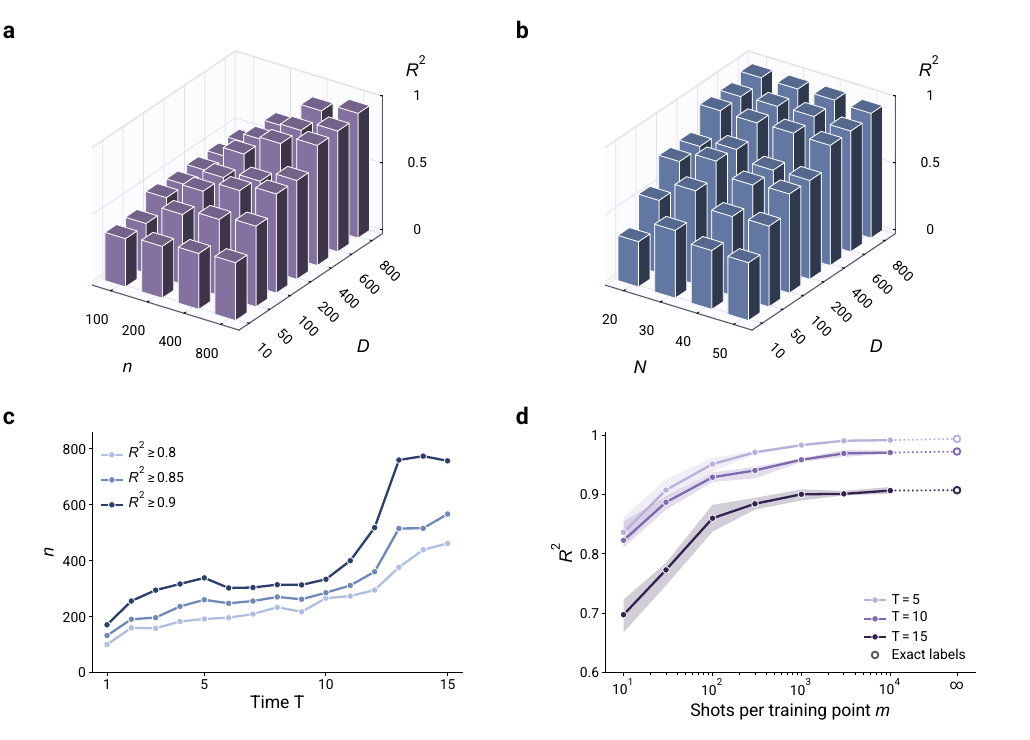}
    \caption{\textbf{Predictive performance and learning efficiency of the dynamical surrogate for prethermal edge dynamics in SPT chains.}
    \textbf{a.} Validation $R^2$ as a function of the number of training examples $n$ and retained orthonormal trigonometric features $D$ for a fixed system size of $N=50$.
    \textbf{b.} Validation $R^2$ as a function of the system size $N$ and the number of retained orthonormal trigonometric features $D$, with the number of training examples fixed at $n=800$.
    \textbf{c.} Number of training examples required to achieve different thresholds of validation $R^2$ as a function of the evolution time $t$, with $N=50$ and $D=800$.
    \textbf{d.} Validation $R^2$ as a function of the number of measurement shots $m$ per training example at different evolution times, with $N=50$, $D=800$, and $n=800$.
    Open circles indicate the corresponding performance obtained with exact training labels. In all panels, predictive accuracy is evaluated on $200$ independent validation examples with exact reference labels.}
    \label{fig:ex-SPT-experiment}
\end{figure*}

Supplementary~\Cref{fig:ex-SPT-experiment}\textbf{a} fixes the system size at $N=50$ and evaluates the predictive performance of the dynamical surrogates on $200$ independent validation examples while varying the number of training examples and retained orthonormal trigonometric features. For a fixed feature budget, the predictive accuracy improves with the number of training examples before gradually saturating, suggesting that the expressivity of the retained features eventually becomes the limiting factor. Conversely, increasing the feature budget at a fixed training sample size generally improves predictive accuracy without substantial deterioration, even when the number of features exceeds that of training examples. Together, these results illustrate how the feature and training sample budgets jointly govern the predictive accuracy of the dynamical surrogate, providing practical guidance on the resources required to accurately reconstruct the dynamical landscapes.

According to the analysis above, Supplementary~\Cref{fig:ex-SPT-experiment}\textbf{b} fixes the number of training examples at $800$ and evaluates the predictive performance of the dynamical surrogates on $200$ independent validation examples for different system sizes and feature budgets. The predictive accuracy improves with the number of orthonormal trigonometric features across all four system sizes, achieving $R^2\approx0.9$ with only $D=400$ features. Moreover, for $D\geq400$, the differences in $R^2$ across system sizes remain on the order of $0.01$. The strong predictive performance with relatively few features, together with its limited variation across system sizes, highlights the potential of the dynamical surrogate for exploring the dynamics of much larger quantum systems.

Having examined the predictive performance of our surrogate under different feature and training sample budgets, we now investigate how the number of training examples required to achieve a prescribed accuracy depends on the evolution time. In Supplementary \Cref{fig:ex-SPT-experiment}\textbf{c}, we fix the system size at $N=50$ and the feature budget at $D=800$, and report the number of training examples $n$ required to achieve different thresholds of validation $R^2$ at each evolution time. The required sample size generally increases with evolution
time across all accuracy thresholds, consistent with the qualitative time dependence suggested by our theoretical bound in \Cref{thm:main-gram-spectrum-learning}. Notably, for accuracy $R^2\geq0.85$, only approximately $200$--$400$ training examples are required throughout $t\in[1,10]$, and even at $t=15$, the required number remains around $600$. While our theoretical sample complexity bound exhibits a leading scaling of $\mathcal{O}(\mathrm{T}^4)$ for this four-parameter model, the empirical sample requirement grows much more slowly over the evolution times considered here. This modest empirical sample requirement further supports the practical efficiency of our surrogate for learning quantum dynamics at longer evolution times, beyond what might be anticipated from the theoretical upper bound alone.

Finally, we investigate the predictive performance of our surrogate when training labels are estimated from a finite number of measurement shots, as typically encountered in quantum simulation experiments. In Supplementary \Cref{fig:ex-SPT-experiment}\textbf{d}, we fix the system size at $N=50$, the feature budget at $D=800$, and the number of training examples at $n=800$, while estimating each training label from $m$ measurement shots and evaluating the predictive accuracy on $200$ independent validation examples with exact reference labels. As the number of shots increases, the predictive accuracy consistently improves and approaches that obtained with exact training labels across all three evolution times. Remarkably, with only $m=10^2$ shots per training example, the resulting $R^2$ scores are already within $0.05$ of their corresponding exact-label benchmarks. Moreover, the number of shots required to achieve comparable accuracy exhibits little dependence on the evolution time over the range considered. This weak dependence of the required shot budget on evolution time indicates that the total measurement cost is primarily governed by the number of training examples, providing further support for implementing our surrogate on quantum devices.

\subsubsection{Perturbative corrections to the edge operator}
\label{app:spt-derivation}

To understand the prethermal protection of the edge operator in Hamiltonian \ref{eq:app-spt-hamiltonian}, we employ the Jordan--Wigner transformation. By defining $\alpha_j = -(\prod_{k=1}^{j-1}X_k)Z_j$ and $\beta_j = (\prod_{k=1}^{j-1}X_k)Y_j$, we can express the original Hamiltonian in terms of these Majorana fermions as
\begin{equation}
    \mathsf{H}_{\mathsf{SPT}}
    =
    -iJ_e\sum_{i=1}^{N/2-1}\beta_{2i-1}\alpha_{2i+1}
    -iJ_o\sum_{i=1}^{N/2-1}\beta_{2i}\alpha_{2i+2}
    -ih_x\sum_{i=1}^{N}\alpha_i\beta_i
    -V_{xx}\sum_{i=1}^{N-1}\alpha_i\beta_i\alpha_{i+1}\beta_{i+1}.
\end{equation}
Arranging the Majorana modes $\{\alpha_j\}_{j=1}^{N}$ and $\{\beta_j\}_{j=1}^{N}$ into two parallel chains of length $N$, we see that the $J_e$ and $J_o$ terms couple $\beta_j$ to $\alpha_{j+2}$ for odd and even $j$, respectively. In particular, four edge Majorana modes ($\alpha_1$, $\alpha_2$, $\beta_{N-1}$, and $\beta_N$) remain unpaired by these couplings owing to the open boundary conditions. These edge modes therefore remain invariant under time evolution when $h_x=V_{xx}=0$, giving rise to two edge qubits that are dynamically decoupled from the bulk. Through the inverse Jordan--Wigner transformation, we obtain their logical Pauli operators as
\begin{equation}
    \begin{aligned}
        \widetilde{Z}_{\mathrm L}&=Z_1,
        &\widetilde{X}_{\mathrm L}&=X_1Z_2,\\
        \widetilde{Z}_{\mathrm R}&=Z_N,
        &\widetilde{X}_{\mathrm R}&=Z_{N-1}X_N.
    \end{aligned}
    \label{eq:app-spt-logical-operators}
\end{equation}

This exact decoupling breaks down in the presence of nonzero $h_x$ or $V_{xx}$. Nevertheless, in the weak-perturbation regime $|h_x|, |V_{xx}|\ll |J_e|, |J_o|$ and away from resonances, dressed edge modes that approximately commute with the Hamiltonian can be constructed perturbatively. To illustrate this construction, we decompose $\mathsf{H}_{\mathsf{SPT}}=\mathsf{H}_0+\mathsf{V}$, where $\mathsf{H}_0$ is the unperturbed Hamiltonian with $h_x=V_{xx}=0$ and $\mathsf{V}$ contains the remaining terms. Focusing on the left-edge logical operator $\widetilde{Z}_{\mathrm L}=-\alpha_1$, we seek to construct a dressed edge mode $\Psi_{\mathrm L}^{z}=\widetilde{Z}_{\mathrm L}+\delta\Psi_{\mathrm L}^{z}+\cdots$ that approximately commutes with $\mathsf{H}_{\mathsf{SPT}}$. Since $[\mathsf{H}_0,\widetilde{Z}_{\mathrm L}]=0$, expanding the commutator to first order in the perturbations yields
$[\mathsf{H}_{\mathsf{SPT}},\Psi_{\mathrm L}^{z}]
=
[\mathsf{H}_0,\delta\Psi_{\mathrm L}^{z}]
+[\mathsf{V},\widetilde{Z}_{\mathrm L}]
+\cdots$.
Requiring the first-order terms to vanish and using the 
anticommutation relations of Majorana operators, we obtain
\begin{equation}
    [\mathsf{H}_0,\delta\Psi_{\mathrm L}^{z}]
    =
    -[\mathsf{V},\widetilde{Z}_{\mathrm L}]
    =
    2ih_x\beta_1+2V_{xx}\beta_1\alpha_2\beta_2.
\end{equation}
Solving this equation yields the first-order dressed edge mode
\begin{equation}
    \Psi_{\mathrm L}^{z}
    =
    -\alpha_1
    -\frac{h_x}{J_e}\alpha_3
    +\frac{iV_{xx}}{J_e^2-J_o^2}
    \left(
        J_e\alpha_3\alpha_2\beta_2
        -J_o\beta_1\alpha_2\alpha_4
    \right)
    +\cdots.
\end{equation}
In the spin representation, this dressed edge mode reads
\begin{equation}
    \Psi_{\mathrm L}^{z}
    =
    Z_1
    +\frac{h_x}{J_e}X_1X_2Z_3
    +\frac{V_{xx}}{J_e^2-J_o^2}
    \left(
        J_eX_1Z_3
        +J_oY_1Y_2X_3Z_4
    \right)
    +\cdots.
    \label{eq:app-spt-dressed-edge-mode}
\end{equation}

\subsection{More simulation results for surrogate comparisons on 2D anisotropic Ising model}\label{subsec:2D_Ising}
In this section, we provide implementation details for the numerical experiments on the two-dimensional Ising model and present additional numerical results to further demonstrate the advantages of our dynamical surrogate. In \Cref{app:ising-details}, we first describe the construction of the \DQS circuit from the Ising Hamiltonian and the numerical techniques employed to simulate its dynamics and generate the datasets. We then detail the construction of the four classical surrogates compared in the main text in \Cref{app:ising-surrogate-details}. \Cref{app:ising-hyperparameter-setting} specifies the hyperparameter settings and selection procedures for each surrogate. Finally, we provide additional numerical results in \Cref{app:ising-numerical-results}, where we visualize the predictions of the four surrogates on selected parameter slices and examine the limitations of the competing surrogates by comparing their predictive performance on these slices with that on the validation set.

\subsubsection{Implementation details of \DQS circuit and dataset construction}
\label{app:ising-details}

\noindent \textbf{Implementation details of \DQS circuit.}
Recall that the two-dimensional anisotropic Ising model considered in our numerical experiments is defined on an $8\times 8$ square lattice with periodic boundary conditions, with the Hamiltonian
\begin{equation}
    \mathsf{H}_{\mathsf{Ising}}
    =
    -J_1\sum_{(u, v)\in \mathcal{E}_{h}}Z_uZ_v
    -J_2\sum_{(u, v)\in \mathcal{E}_{v}}Z_uZ_v
    +h_x\sum_{u\in V} X_u
    +h_z\sum_{u\in V} Z_u,
    \label{eq:app-ising-hamiltonian}
\end{equation}
where $V$ denotes the set of lattice sites, $\mathcal{E}_{h}$ and $\mathcal{E}_v$ denote the sets of nearest-neighbor lattice-site pairs along the horizontal and vertical directions, respectively, and $\bx=(J_1,J_2,h_x,h_z)$ collects the four tunable Hamiltonian parameters. Following Eq.~\eqref{eq:preliminary-first-order-step}, we employ the first-order Trotterization to approximate the time-evolution operator $e^{-\imath\mathsf{H}{\mathsf{Ising}}(\bx)\mathrm{T}}$, yielding the \DQS circuit
\begin{equation}
    U_{\mathsf{Ising}}(\bx,r) = \left[
    U_X(h_x) U_h(J_1) U_v(J_2) U_Z(h_z)
    \right]^r,
    \label{eq:app-ising-trotter-circuit}
\end{equation}
where the four unitary blocks within each Trotter step are given by
\begin{align}
    U_X(h_x) &= \prod_{u\in V} \mathrm{RX}_u\left(\frac{2h_x\mathrm{T}}{r}\right),\quad
    U_h(J_1) = \prod_{(u,v)\in\mathcal{E}_h} \mathrm{RZZ}_{u,v}\left(-\frac{2J_1\mathrm{T}}{r}\right),
    \nonumber \\
    U_v(J_2) &= \prod_{(u,v)\in\mathcal{E}_v} \mathrm{RZZ}_{u,v}\left(-\frac{2J_2\mathrm{T}}{r}\right),\quad U_Z(h_z)=\prod_{u\in V} \mathrm{RZ}_u\left(\frac{2h_z\mathrm{T}}{r}\right).
\label{eq:app-ising-unitary-blocks}
\end{align}
Here, $\mathrm{RP}(\theta)=e^{-\imath\theta P/2}$ denotes a Pauli rotation gate generated by the Pauli operator $P$, with the subscripts $(u,v)$ specifying the qubits on which it acts. The resulting \DQS circuit comprises $4Nr$ parameterized Pauli rotation gates. Throughout this experiment, we fix the evolution time to $\mathrm{T}=5$, and the number of Trotter steps to $r=20$.

\medskip
\noindent \textbf{Implementation details of data collection.} To construct classical surrogates for exploring the dynamical landscape of the two-dimensional anisotropic Ising model, we fix the initial state to $\rho_0=(\ket{+}\bra{+})^{\otimes 64}$ and consider the horizontal nearest-neighbor correlator $O=X_{(4,4)}X_{(4,5)}$ as the target observable. We independently and uniformly sample $2000$ Hamiltonian parameter vectors $\{\bx^{(i)}\}_{i=1}^{n}$ from the four-dimensional parameter space $\mathcal{X}_{\mathsf{Ising}}=[-0.3,0.3]^4$. For each sampled parameter vector $\bx^{(i)}$, we numerically simulate the corresponding \DQS circuit to estimate the observable expectation value

\begin{equation}
y^{(i)}
\approx
\operatorname{Tr}\left[
\rho_0
U_{\mathsf{Ising}}^{\dagger}(\bx^{(i)},r)
O
U_{\mathsf{Ising}}(\bx^{(i)},r)
\right].
\label{eq:app-ising-dataset-label}
\end{equation}

To reduce the computational cost of simulating the two-dimensional Ising dynamics, we exploit the locality of observable dynamics characterized by the Lieb--Robinson bound. Specifically, we restrict the simulation to a local region containing all lattice sites within a graph distance of four from the support of the target observable, i.e.,

\begin{equation}
\mathcal{C}_4
=
\left\{
u\in V:
\min_{v\in\operatorname{supp}(O)}
\mathrm{d}_G(u,v)\leq 4
\right\},
\label{eq:app-ising-local-region}
\end{equation}
where $\mathrm{d}_G$ denotes the shortest-path distance on the periodic square lattice. The resulting region comprises $46$ qubits and $81$ nearest-neighbor bonds. By retaining only the Hamiltonian terms supported entirely within $\mathcal{C}_4$, we obtain a reduced Trotter circuit for approximating the dynamics of the target observable.

To obtain the label $y^{(i)}$, we simulate the reduced Trotter circuit in the Heisenberg picture using projected entangled pair operators (PEPOs). Specifically, the target observable $O$ is initialized as a PEPO and evolved backward through the Trotter circuit. Each two-qubit gate is applied using a simple-update scheme with singular value decomposition (SVD) truncation, with a maximum PEPO bond dimension of $\chi_O=16$ and an SVD truncation cutoff of $10^{-13}$. The observable expectation value is subsequently estimated by contracting the physical indices of the evolved PEPO with the initial product state, followed by an MPS-based contraction of the resulting tensor network with a maximum bond dimension of $\chi_\psi=128$.

\subsubsection{Implementation details of classical surrogates}
\label{app:ising-surrogate-details}

In this section, we elaborate on the implementation of three representative classical surrogates adapted from prior studies, including the random Fourier surrogate $h_{\mathsf{rf}}$ \cite{sweke2025potential}, $\ell_2$-norm truncated Fourier surrogate $h_{\mathsf{tf}}$ \cite{huang2022provably}, and the truncated trigonometric surrogate $h_{\mathsf{tt}}$ \cite{liao2026predictive}. The construction of our dynamical surrogate follows the procedure described in SI.~\ref{subsubsec:surrogate_and_hyperpara}. For these three surrogates $h\in \{h_{\mathsf{rf}},h_{\mathsf{tf}},h_{\mathsf{tt}}\}$, they can be formulated as linear models of the form
\begin{equation}
    h(\bx)=\braket{\bPhi(\bx),\widehat{\bm{\alpha}}},
    \label{eq:numerical-baseline-surrogate}
\end{equation}
where $\bPhi(\bx)$ denotes the $D$-dimensional feature map, $\widehat{\bm{\alpha}}$ denotes the estimated coefficients. These surrogates primarily differ in the construction of their feature maps $\bPhi(\bx)\in \{\bPhi_{\mathsf{rf}}(\bx),\bPhi_{\mathsf{tf}}(\bx),\bPhi_{\mathsf{tt}}(\bx)\}$. Given a feature map $\bPhi(\bx)$ and a training dataset $\mathcal{T}=\{(\bx^{(i)},y^{(i)})\}_{i=1}^{n}$, we follow the conventions in prior studies to employ ridge regression to estimate the model coefficients by solving
\begin{equation}
\widehat{\bm{\alpha}}
    =\argmin_{\bm{\alpha}}
    \left\{
    \frac{1}{n}\sum_{i=1}^{n}
    \left[
    y^{(i)}-\bm{\alpha}^{\top}\bPhi(\bx^{(i)})
    \right]^2
    +\gamma\|\bm{\alpha}\|_2^2
    \right\},
    \label{eq:numerical-baseline-ridge}
\end{equation}
where $\gamma$ is the regularization parameter selected through five-fold cross-validation on the training dataset. In the following, we detail the construction of the feature map $\bPhi(\bx)\in \{\bPhi_{\mathsf{rf}}(\bx),\bPhi_{\mathsf{tf}}(\bx),\bPhi_{\mathsf{tt}}(\bx)\}$ for each surrogate.

\medskip
\noindent \textbf{Random Fourier feature $\bPhi_{\mathsf{rf}}$.}  The construction of Random Fourier feature $\Phi_{\mathsf{rf}}$ follows from sampling the frequency from the trigonometric basis function $\{\phi_{\bomega}(\bx)\}_{\bomega\in \Lambda}$ defined in Eq.~\eqref{eq:tri_basis_function} with $\Lambda:=\{-Lr,\ldots,Lr\}^{d}$. To achieve this, we independently sample $D$ frequency vectors $\{\bm{\ell}_l\}_{l=1}^{D}$ from $\Lambda$ according to a product binomial distribution, with each coordinate independently drawn as $\bm{\ell}_{lj}
\sim
\operatorname{Binomial}(2Lr,1/2)-Lr$ for $j\in[d].$ The resulting random Fourier feature map is given by
\begin{equation}
\bPhi_{\mathsf{rf}}(\bx)
=
\frac{1}{\sqrt{D}}
\left[
\cos\left(\frac{2\mathrm{T}}{r}\boldsymbol{\ell}_{l}\cdot\bx\right),
\sin\left(\frac{2\mathrm{T}}{r}\boldsymbol{\ell}_{l}\cdot\bx\right)
\right]_{l=1}^{D}.
\label{eq:numerical-random-fourier-feature}
\end{equation}

\medskip
\noindent \textbf{$\ell_2$-norm truncated Fourier feature $\bPhi_{\mathsf{tf}}$.} The construction of $\bPhi_{\mathsf{tf}}$ also follows retaining the low-frequency basis function from  $\{\phi_{\bomega}(\bx)\}_{\bomega\in \Lambda}$. In particular, we retain all integer frequency vectors whose $\ell_2$ norms do not exceed a prescribed cutoff $\ell_{\max}$, yielding the truncated frequency set
$
\Xi_\Lambda
=
\left\{
\boldsymbol{\ell}\in \Lambda:
\|\boldsymbol{\ell}\|_2\leq\ell_{\max}
\right\}$.
The corresponding truncated Fourier feature map is given by
\begin{equation}
\bPhi_{\mathsf{tf}}(\bx)
=
\left[
\sqrt{2}\cos\left(\frac{2\mathrm{T}}{r}\boldsymbol{\ell}\cdot\bx\right),
\sqrt{2}\sin\left(\frac{2\mathrm{T}}{r}\boldsymbol{\ell}\cdot\bx\right)
\right]_{\boldsymbol{\ell}\in\Xi_\Lambda}.
\label{eq:numerical-l2-fourier-feature}
\end{equation}
The cutoff $\ell_{\max}$ controls the number of retained Fourier features and, consequently, the dimension of the feature map.

\medskip
\noindent \textbf{Truncated trigonometric feature $\bPhi_{\mathsf{tt}}$.} Instead of directly employing Fourier features, this surrogate constructs its feature map from products of sine and cosine functions. Specifically, for the first-order Trotter circuit, we consider the trigonometric functions $
\phi(\bx;\boldsymbol{s},\boldsymbol{c})
=
\prod_{j=1}^{d}
\sin^{\bm{s}_j}\left(\frac{2\bx_j\mathrm{T}}{r}\right)
\cos^{\bm{c}_j}\left(\frac{2\bx_j\mathrm{T}}{r}\right)$,
where the exponent vectors $\boldsymbol{s}$ and $\boldsymbol{c}$ belong to the index set $
\Lambda:
=
\left\{
(\boldsymbol{s},\boldsymbol{c})
\in\mathbb{N}^{d}\times\mathbb{N}^{d}:
\bm{s}_j+\bm{c}_j\leq Lr,\ \forall j\in[d]
\right\}$. To identify $D$ frequency from $\Lambda$, we restrict the total trigonometric degree to a prescribed cutoff $p$, yielding the truncated index set $
\Lambda'
=
\left\{
(\boldsymbol{s},\boldsymbol{c})\in\Lambda:
1\leq\sum_{j=1}^{d}(\bm{s}_j+\bm{c}_j)\leq p
\right\}$.
By uniformly sampling $D$ distinct exponent pairs $\{(\boldsymbol{s}^{(l)},\boldsymbol{c}^{(l)})\}_{l=1}^{D}$ without replacement from $\Lambda'$, The resulting truncated trigonometric feature map is given by
\begin{equation}
\bPhi_{\mathsf{tt}}(\bx)
=
\frac{1}{\sqrt{D}}
\left[
\phi
(\bx;\boldsymbol{s}^{(l)},\boldsymbol{c}^{(l)})
\right]_{l=1}^{D}.
\label{eq:numerical-trigonometric-feature}
\end{equation}

\subsubsection{Hyperparameter settings}
\label{app:ising-hyperparameter-setting}

\noindent\textbf{Hyperparameters for dynamical surrogate.}
Following the same truncation strategy as in \Cref{app:eq-truncated-set}, we allow the number of trigonometric components to vary across input directions. Specifically, for each input direction $j\in[4]$, we choose the base trigonometric feature map as
\begin{equation}
    \bphi(x_j)
    =
    \left[
        1,
        \left[
            \sqrt{2}\cos\left(2kx_j\frac{\mathrm{T}}{r}\right),
            \sqrt{2}\sin\left(2kx_j\frac{\mathrm{T}}{r}\right)
        \right]_{k\in[L_j]}
    \right]^\top.
\end{equation}
We consider both isotropic and anisotropic choices of the truncation parameters $\boldsymbol L=(L_1,L_2,L_3,L_4)$. For the isotropic choices, we set $\boldsymbol L=(L,L,L,L)$ with $L\in\{12,16,20,24,28,32,40,48,64\}$. For the anisotropic choices, we consider
\begin{equation}
    \boldsymbol L\in\{
    (16,16,24,24),(24,24,16,16),
    (20,20,32,32),
    (32,32,20,20),(24,24,40,40),
    (40,40,24,24)\},
\end{equation}
where the input directions are ordered as $(J_1,J_2,h_x,h_z)$. For each choice of $\boldsymbol L$, we construct the corresponding orthonormal trigonometric features and retain the top $D$ features in descending order of their associated product eigenvalues.

For each prediction task under a given budget, we employ Lasso regression to obtain the optimal surrogate in the resulting orthonormal trigonometric feature space. The truncation parameters $\boldsymbol L$ and the Lasso regularization parameter $\gamma$ are jointly selected via five-fold cross-validation on the training set. The regularization parameter for Lasso regularization is selected from
\begin{equation}
    \gamma\in\{
    3\times10^{-5},10^{-4},2\times10^{-4},
    3\times10^{-4},5\times10^{-4},7\times10^{-4},
    10^{-3},3\times10^{-3},10^{-2},3\times10^{-2}\}.
\end{equation}

\noindent\textbf{Hyperparameters for random Fourier surrogate.}
Following the construction procedure described above, we set $Lr=64r=1280$ and independently sample each frequency coordinate from $\operatorname{Binomial}(2560,1/2)-1280$. For each prediction task, we consider three random feature
realizations. The regularization parameter for the Ridge regression is selected from 
\begin{equation}
    \gamma\in\{
    10^{-8},10^{-7},10^{-6},10^{-5},10^{-4},10^{-3},
    10^{-2},10^{-1},1,10,10^2,10^3\}.
    \label{app:ridge-hyperparameter}
\end{equation}

\medskip
\noindent\textbf{Hyperparameters for $\ell_2$-norm truncated Fourier surrogate.}
Following the construction procedure described above, for a given feature budget $D$, we select the smallest frequency cutoff $\ell_{\max}$ such that $|\Xi_\Lambda|\geq D$. Frequency vectors with equal $\ell_2$ norms are ordered lexicographically, and only the first $D$ frequency vectors are retained to match the prescribed budget. The regularization parameter for the Ridge regression is selected as in \Cref{app:ridge-hyperparameter}. 

\noindent\textbf{Hyperparameters for truncated trigonometric surrogate.}
Following the construction procedure described above, we consider total-degree cutoffs $p\in\{1,\ldots,20\}$ that provide at least $D$ candidate features, from which $D$ features are uniformly sampled without replacement. The regularization parameter for the Ridge regression is selected as in \Cref{app:ridge-hyperparameter}. 

\subsubsection{Numerical simulation results}
\label{app:ising-numerical-results}

The numerical experiments in the main text demonstrate the power of our dynamical surrogate through the accurate reconstruction of dynamical landscapes across different parameter slices of the two-dimensional Ising model and its superior predictive accuracy over existing surrogates under various training sample and feature budgets. Here, we complement these comparative studies by presenting the predictions of all four surrogates on the same parameter slices and examining how their predictive accuracy on these slices compares with that on the independent validation set, further highlighting the advantages of the dynamical surrogate in reconstructing dynamical landscapes.

\begin{figure*}[htbp]
    \centering
    \includegraphics[width=\textwidth]{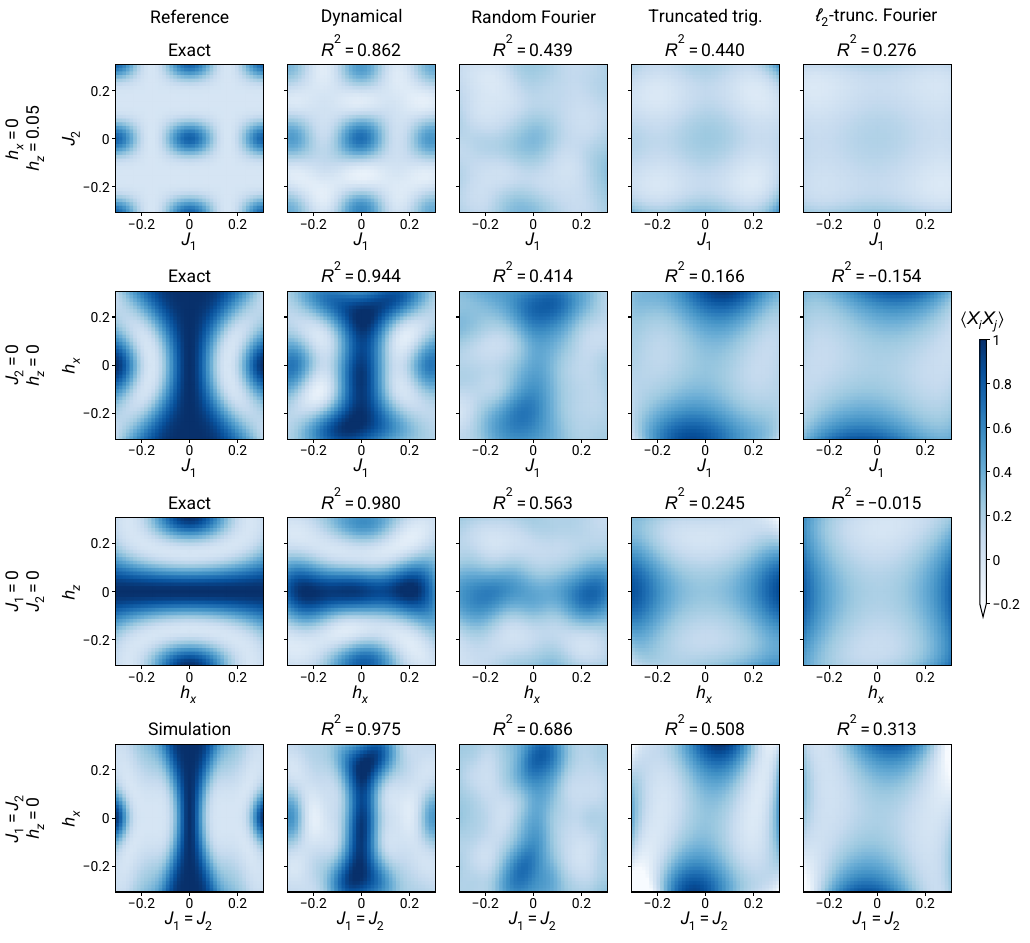}
    \caption{\textbf{Dynamical landscapes of the 2D Ising model predicted by different surrogates.}
    Each row corresponds to a parameter slice investigated in the main text, with exact or independent numerical results shown in the first column. All four surrogates are trained on the same $800$ training examples and selected based on their predictive accuracy on $400$ validation examples. The $R^2$ score above each prediction quantifies its agreement with the corresponding reference landscape.}
    \label{fig:ex-ising-experiment-1}
\end{figure*}

Following the comparative studies in the main text, we select the best-performing surrogate from each of the four surrogate families trained on the same $800$ training examples, based on their predictive accuracy on a fixed set of $400$ validation examples. The selected dynamical, random Fourier, truncated trigonometric, and $\ell_2$-truncated Fourier surrogates achieve $R^2$ scores of $0.889$, $0.593$, $0.470$, and $0.438$, respectively. As shown in Supplementary~\Cref{fig:ex-ising-experiment-1}, the other three surrogates struggle to reproduce the dynamical landscapes across all four parameter slices, exhibiting substantially lower predictive accuracy than the dynamical surrogate. In particular, they fail to capture the periodic arrangement of peaks in the $(J_1,J_2)$ parameter plane and poorly reproduce the amplitudes and connectivity of the regions with large correlation values in the remaining slices. Moreover, their predictive accuracy on certain parameter slices is considerably lower than that evaluated on the validation set. For instance, the truncated trigonometric and $\ell_2$-truncated Fourier surrogates achieve only $R^2=0.166$ and $R^2=-0.154$, respectively, on the $(J_1,h_x)$ parameter plane with $J_2=h_z=0$, compared with their validation scores of $0.470$ and $0.438$.

\begin{figure*}[htbp]
    \centering
    \includegraphics[width=\textwidth]{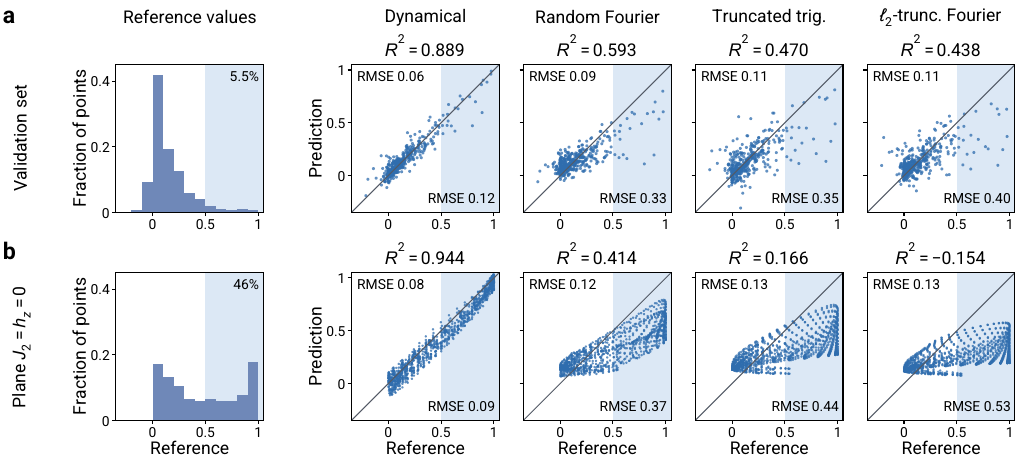}
    \caption{\textbf{Predictive performance of different surrogates under different distributions of reference correlation values.}
    \textbf{a.} Distribution of reference values in the validation set and the corresponding predictions of the four surrogates.
    \textbf{b.} Results for the parameter slice $J_2=h_z=0$. The shaded regions indicate reference correlation values in $[0.5,1]$, with their fractions reported in the histograms. For each surrogate, we report the overall $R^2$ score and the root mean squared errors (RMSEs) within and outside the shaded regions. The diagonal lines indicate perfect agreement between predictions and reference values.}
    \label{fig:ex-ising-experiment-2}
\end{figure*}

To understand the origin of this discrepancy, we compare the distributions of the reference correlation values $\langle X_{(4,4)}X_{(4,5)}\rangle$ on the validation set and on the parameter slice $J_2=h_z=0$. As shown in Supplementary \Cref{fig:ex-ising-experiment-2}\textbf{a}, the correlation values in the validation set are concentrated at small values, with only $5.5\%$ exceeding $0.5$. Accordingly, all four surrogates exhibit higher predictive accuracy in the region dominated by small correlation values. In contrast, as shown in Supplementary \Cref{fig:ex-ising-experiment-2}\textbf{b}, $46\%$ of the reference values on the parameter slice lie within $[0.5,1]$. While the dynamical surrogate maintains high predictive accuracy across the entire range of correlation values, the other three surrogates systematically underestimate large correlation values, resulting in RMSEs of $0.37$, $0.44$, and $0.53$ in this interval, compared with only $0.09$ for the dynamical surrogate. These observations suggest that the dynamical surrogate captures the underlying parameter dependence of the quantum dynamics beyond the dominant distribution of the sampled observable values, whereas the competing surrogates tend to favor predictions within the more frequently sampled range. 

Together, these results highlight that good predictive performance on validation data drawn from the same distribution as the training data does not necessarily translate into accurate predictions on parameter slices of physical interest. The ability of the dynamical surrogate to maintain high predictive  accuracy across such slices further demonstrates its power in capturing the underlying dynamical landscapes beyond what is adequately reflected by the sampled data distribution.